\documentclass[a4paper,10pt,twocolumn]{article}
\usepackage[T1]{fontenc}
\usepackage[utf8]{inputenc}
\usepackage{amsmath,amssymb,bm,slashed}
\usepackage{graphicx,booktabs,xcolor,siunitx}
\usepackage[numbers,sort&compress]{natbib}
\usepackage[margin=1.8cm,columnsep=0.6cm]{geometry}
\usepackage[colorlinks=true,linkcolor=blue!50!black,citecolor=blue,urlcolor=blue]{hyperref}
\usepackage{orcidlink}
\newcommand{\HG}{Ref.~\cite{HerreroGarcia:2017xdq}}
\newcommand{\Br}{\mathrm{Br}}
\newcommand{\tb}{\tan\beta}
\newcommand{\nS}{{\mathcal S}}

\newcommand{\cba}{c_{\beta-\alpha}}
\newcommand{\sba}{s_{\beta-\alpha}}
\newenvironment{acknowledgements}{\section*{Acknowledgements}}{}
\newenvironment{dataavailability}{\section*{Data availability}}{}
\newcommand{\doi}[1]{\href{https://doi.org/#1}{doi:\nolinkurl{#1}}}

\begin{document}
\sloppy\allowdisplaybreaks
\title{Charged-lepton flavour violation and high-scale consistency in the Zee model}
\author{Amine Alida\,\orcidlink{0009-0006-7508-559X}\thanks{amine.alida@cern.ch (corresponding author)}\quad and\quad Mohamed Gouighri\,\orcidlink{0000-0002-9551-0251}\thanks{mohamed.gouighri@cern.ch}\\[4pt]\small Laboratory of Material and Subatomic Physics, Faculty of Sciences,\\\small Ibn Tofail University, Kenitra, Morocco}
\date{}

\maketitle
\begin{abstract}
We study charged-lepton flavour violation (LFV) and the high-scale behaviour of the scalar potential in the Zee model with a restricted lepton-Yukawa texture. In a scan based on NuFIT~7 oscillation data and $\sum m_\nu\le0.12$~eV we impose the flavour, electroweak-precision and collider constraints. For each viable parameter point we determine the scale up to which the scalar sector satisfies perturbativity, tree-level unitarity and boundedness from below under one-loop evolution. In both neutrino mass orderings we find points within the projected sensitivities of MEG~II to $\mu\to e\gamma$ and of Mu3e Phase~II to $\mu\to3e$ for which this scale reaches $10^{19}$~GeV, for all eighteen choices of matching prescription and inputs. Some of the normal-ordering points also satisfy $\sum m_\nu<0.0642$~eV. The scale is most sensitive to the matched value of the Higgs self-coupling $\lambda_1$. The LFV channels test different couplings. Large rates of $\mu\to e\gamma$ occur for a small trilinear scalar coupling, since the neutrino masses then require large antisymmetric Yukawa couplings. At these points the dipole and non-dipole photon amplitudes of the charged scalars interfere destructively in $\mu$--$e$ conversion, and few of them are within reach of Mu2e. Conversion rates above the projected Mu2e limit come mainly from neutral-scalar loops with a large $e\tau$ Yukawa coupling, which also enhances $\tau\to e\gamma$. Around one benchmark point, a change of two quartic couplings at fixed scalar spectrum and Yukawa couplings moves the scale from $10^{6.2}$ to at least $10^{19}$~GeV and leaves all LFV rates unchanged at the order considered. The LFV rates alone therefore do not determine the scale up to which the scalar sector is consistent.
\end{abstract}

\section{Introduction}\label{sec:intro}
The Standard Model (SM), whose particle content was completed by the discovery of the Higgs boson~\cite{ATLAS:2012yve,CMS:2012qbp}, predicts massless neutrinos, whereas neutrino oscillations show that neutrinos have mass. Zee~\cite{Zee:1980ai} proposed a minimal mechanism that generates the masses radiatively. The SM is extended by a second Higgs doublet and a charged $SU(2)_L$-singlet scalar, and Majorana neutrino masses arise at one loop through the mixing of the singly charged states, without right-handed neutrinos. The singlet couples to the lepton doublets through an antisymmetric matrix $f$.

The flavour structure of the model is already constrained by oscillation data. In the Zee--Wolfenstein limit~\cite{Wolfenstein:1980sf}, only one doublet couples to charged leptons and the neutrino mass matrix is proportional to $[f,m_E^2]$. More generally, if the second Yukawa matrix is diagonal in the charged-lepton mass basis, all diagonal entries of the one-loop neutrino mass matrix vanish (Eq.~\eqref{eq:mnu}). Oscillation data exclude this texture~\cite{He:2003ih,HerreroGarcia:2017xdq,Cai:2017jrq}. The off-diagonal Yukawa couplings required by the data induce flavour-changing neutral-scalar interactions at tree level. Charged-lepton flavour violation (LFV) can therefore probe both the singlet and the doublet couplings.

The neutrino masses also link LFV to the scalar sector. The mixing of the charged states is proportional to the trilinear coupling $\mu$ of the two Higgs doublets and the singlet. For given charged-scalar masses and doublet Yukawa couplings, a smaller $\mu$ requires a larger $f$ to reproduce the neutrino masses, which enhances the charged-scalar contribution to $\mu\to e\gamma$. The trilinear coupling enters the threshold corrections to the scalar quartics as well. In this work we study up to which scale the scalar sector can satisfy perturbativity, tree-level unitarity and boundedness from below if LFV is within reach of the upcoming searches.

MEG~II sets an upper limit $\Br(\mu\to e\gamma)<1.5\times10^{-13}$ at $90\%$ confidence level~\cite{MEGII:2025gzr}. We use $6\times10^{-14}$ as the projected MEG~II sensitivity~\cite{MEGII:2023performance}, $10^{-16}$ as the Mu3e Phase~II benchmark for $\Br(\mu\to3e)$~\cite{Mu3e:2013proposal,Cattaneo:2019meg,Mu3e:2020gyw}, and $8.4\times10^{-17}$ as the projected Mu2e limit on $\mu$--$e$ conversion in aluminium~\cite{Girotti:2026mu2e}, which COMET will also search for~\cite{Mu2e:2022ggl,COMET:2015}. The limits on $\tau\to\mu\gamma$ and $\tau\to e\gamma$ used here come from Belle~\cite{Uno:2021lal} and BaBar~\cite{BaBar:2009hkt}, respectively. Belle~II constrains $\tau\to3\mu$~\cite{BelleII:2024tau3mu} and will extend these searches. CMS and ATLAS constrain the lepton-flavour-violating decays of the $125$~GeV Higgs boson~\cite{CMS:2021rsq,ATLAS:2023mvd}. Reviews are given in Refs.~\cite{Calibbi:2017uvl,Snowmass:2022clfv,EPPSU:2025}.

We adopt the lepton-Yukawa texture and scalar conventions of Herrero-Garc\'ia et al.~\cite{HerreroGarcia:2017xdq}, whose numerical scan found LFV rates within experimental reach and a preference for normal ordering. He and Majee~\cite{He:2011hs} had studied the radiative and three-lepton decays with a similar texture; keeping only the neutrino-mass terms proportional to $m_\tau$, they found solutions for inverted ordering only. Other approaches to the Yukawa sector include a flavour-dependent $Z_4$ symmetry~\cite{Babu:2013pma}, analytic solutions of the neutrino-mass relation~\cite{Machado:2017flo,Chen:2025yuk} and a generalised Casas--Ibarra parametrisation~\cite{HerreroGarcia:2025ci}. The model has also been studied in connection with the deviations reported in the magnetic moments of the electron and the muon~\cite{Barman:2021xeq}, and in the muon moment and the $W$ mass~\cite{Chowdhury:2022moc,Primulando:2022vig,Heeck:2023soj}. In view of the 2025 SM prediction for $(g-2)_\mu$~\cite{Aliberti:2025beg} and the CMS measurement of $m_W$~\cite{CMS:2024nhn}, we do not require the model to explain the muon moment or the $W$ mass.

Kanemura et al.~\cite{Kanemura:2000bq} studied the upper scale of validity of the scalar sector, and Ref.~\cite{Chao:2012xt} the vacuum stability of the related Zee--Babu model. Schmidt and Vandeleur~\cite{Schmidt:2025run} derived one-loop matching conditions and calculated the quantum corrections to the neutrino-mass parameters at four benchmark points. Here we determine the consistency scale $\Lambda_{\rm c}$, at which the scalar sector first violates perturbativity, tree-level unitarity or boundedness from below, for each point passing the neutrino, flavour, electroweak and collider constraints. We use NuFIT~7~\cite{Esteban:2026nufit7,NuFIT70} and impose $\sum m_\nu\le0.12$~eV. We quote results separately for the tighter cosmological bounds of $0.072$~eV~\cite{DESI:2024vi} and $0.0642$~eV~\cite{Elbers:2025vlz}. In $\Lambda$CDM the present cosmological data disfavour inverted ordering~\cite{DESI:2025zgx,Elbers:2025vlz}.

Two features of the calculation are particularly relevant to the interpretation of an LFV signal. The charged-scalar loop that enhances $\mu\to e\gamma$ also contributes to $\mu$--$e$ conversion, but its dipole and non-dipole terms interfere destructively in the conversion amplitude. Moreover, several quartics enter the renormalisation-group equations without entering the LFV amplitudes at the order considered. By varying these quartics at fixed spectrum we can isolate the information on $\Lambda_{\rm c}$ that is inaccessible to LFV measurements.

Sections~\ref{sec:model} and~\ref{sec:constraints} specify the model and the experimental constraints. We define $\Lambda_{\rm c}$ in Sec.~\ref{sec:rg} and describe the scan in Sec.~\ref{sec:scan}. Section~\ref{sec:res} presents the results, including the sensitivity to matching and to corrections to the neutrino mass matrix. We conclude in Sec.~\ref{sec:concl}.

\section{The Zee model}\label{sec:model}
\subsection{Scalar sector}
In the Higgs basis the scalar fields are $H_1=(G^+,(v+\phi_1+iG^0)/\sqrt2)$, $H_2=(H^+,(\phi_2+iA)/\sqrt2)$ and the charged singlet $h^+$, where only $H_1$ has a vacuum expectation value, $v=246.22$~GeV. We follow the conventions of Ref.~\cite{HerreroGarcia:2017xdq} and write the scalar potential as
\begin{align}
V &= \mu_1^2|H_1|^2+\mu_2^2|H_2|^2-(\mu_3^2 H_2^\dagger H_1+\text{h.c.})\nonumber\\
&\quad+\tfrac12\lambda_1|H_1|^4+\tfrac12\lambda_2|H_2|^4+\lambda_3|H_1|^2|H_2|^2\nonumber\\
&\quad+\lambda_4|H_1^\dagger H_2|^2+\big[\tfrac12\lambda_5(H_1^\dagger H_2)^2\nonumber\\
&\quad+(\lambda_6|H_1|^2+\lambda_7|H_2|^2)H_1^\dagger H_2+\text{h.c.}\big]\nonumber\\
&\quad+\mu_h^2|h^+|^2+\lambda_h|h^+|^4+\lambda_8|h^+|^2|H_1|^2\nonumber\\
&\quad+\lambda_9|h^+|^2|H_2|^2+\big[\lambda_{10}|h^+|^2H_1^\dagger H_2+\text{h.c.}\big]\nonumber\\
&\quad+\big(\mu\,\epsilon\,H_1H_2h^-+\text{h.c.}\big),
\label{eq:V}
\end{align}
where $\epsilon$ is the $SU(2)_L$ antisymmetric tensor with $\epsilon^{12}=+1$, and the factor $\tfrac12$ in the square brackets multiplies the $\lambda_5$ term only. The input coefficients are real in the chosen basis, so the potential is CP conserving at the input scale; the running quartics are complex (Sec.~\ref{sec:rg}). The tadpole conditions give $\mu_1^2=-\lambda_1v^2/2$ and $\mu_3^2=\lambda_6v^2/2$. The physical spectrum consists of two CP-even states $h$ and $H$, a CP-odd state $A$, and two charged states $h_1^+$ and $h_2^+$. With $M_{H^+}^2=\mu_2^2+\tfrac12\lambda_3v^2$ the diagonal charged entry of the doublet, the CP-odd mass and the heavy diagonal entry of the CP-even matrix are
\begin{equation}
m_A^2=M_{H^+}^2+\tfrac12(\lambda_4-\lambda_5)v^2,\qquad M_{22}=m_A^2+\lambda_5v^2.
\end{equation}
The CP-even states mix through
\begin{equation}
\mathcal M^2_{\rm even}=\begin{pmatrix}\lambda_1v^2&\lambda_6v^2\\ \lambda_6v^2&M_{22}\end{pmatrix},\qquad
\frac{\cba}{\sba}=-\frac{\lambda_6v^2}{M_{22}-m_h^2}.
\label{eq:cba}
\end{equation}
The mass eigenstates $h$ and $H$ are obtained by diagonalising $\mathcal M^2_{\rm even}$, and the lighter one, $h$, is identified with the observed Higgs boson. The angles $\alpha$ and $\beta$ are those of the two-doublet model in the generic basis, with the sign conventions of \HG{}, and $\cba=\cos(\beta-\alpha)$ measures the departure from alignment. The observed Higgs mass $m_h$ then fixes $\lambda_1v^2=m_h^2\sba^2+m_H^2\cba^2$. We take $m_h=125.13$~GeV, the average of the Particle Data Group 2026 (uncertainty $0.11$~GeV)~\cite{ParticleDataGroup:2026}, as a fixed input. Eq.~\eqref{eq:cba} implies the exact relations
\begin{equation}
\begin{gathered}\sba\,\cba=-\frac{\lambda_6v^2}{m_H^2-m_h^2},\\ m_H^2-m_A^2=\lambda_5v^2+\cba^2\,(m_H^2-m_h^2).\end{gathered}
\label{eq:splitting}
\end{equation}
The mixing angle is thus set by $\lambda_6$ and by the mass difference $m_H^2-m_h^2$, and the splitting of the neutral heavy states by $\lambda_5$, up to a term of second order in the mixing.

The two charged states are mixtures of $H^+$ and $h^+$ through the trilinear coupling $\mu$,
\begin{align}
\mathcal M^2_{\pm}&=\begin{pmatrix}M_{H^+}^2&-\mu v/\sqrt2\\ -\mu v/\sqrt2&M_{33}^2\end{pmatrix},\nonumber\\
\sin2\varphi&=\frac{\sqrt2\,\mu v}{m^2_{h_2^+}-m^2_{h_1^+}},\nonumber\\
m^2_{h_{1,2}^+}&=\tfrac12\Big[M_{H^+}^2+M_{33}^2\mp\sqrt{(M_{H^+}^2-M_{33}^2)^2+2\mu^2v^2}\Big],
\label{eq:charged}
\end{align}
with $M_{33}^2=\mu_h^2+\tfrac12\lambda_8v^2$ (the factor $\tfrac12$ follows from Eq.~\eqref{eq:V} and is missing in \HG{}, where $\lambda_8$ is set to zero), $h_1^+=\cos\varphi\,H^++\sin\varphi\,h^+$ and $h_2^+=-\sin\varphi\,H^++\cos\varphi\,h^+$, and $0\le\varphi\le\pi/2$ for $\mu\ge0$. We parametrise the trilinear coupling as $\mu=\sqrt2\,u\,M_{H^+}M_{33}/v$ with $0\le u<1$, which guarantees $m^2_{h_1^+}>0$ for positive diagonal entries. We use $M_{H^+}$, $M_{33}$, $u$ and the quartics $\lambda_{3,4,5,6}$ as free parameters. The quartic couplings $\lambda_2,\lambda_7,\lambda_9,\lambda_{10}$ and $\lambda_h$ do not enter the tree-level scalar mass matrices. At fixed $M_{H^+}$ and $M_{33}$, variations of $\lambda_3$ and $\lambda_8$ are compensated by $\mu_2^2$ and $\mu_h^2$, respectively. At fixed $\lambda_3$, six quartics are therefore free at a given spectrum. Three of them, $\lambda_7$, $\lambda_8$ and $\lambda_{10}$, enter the charged-scalar trilinear couplings, and through them the effective $h\gamma\gamma$ coupling and the Barr--Zee loops (Sec.~\ref{sec:constraints}). All six enter the RG evolution (Sec.~\ref{sec:rg}).

\subsection{Yukawa sector}
In the generic basis the leptonic Yukawa Lagrangian is
\begin{equation}
-\mathcal L_Y=\bar L\,(\hat Y_1\Phi_1+\hat Y_2\Phi_2)\,e_R+\overline{\tilde L}\,f\,L\,h^++\text{h.c.},
\end{equation}
with $f$ antisymmetric (the normalisation of \HG{}, in which the singlet term of the Lagrangian carries a factor $f$) and $\tb=v_2/v_1$. In the charged-lepton mass basis, $\hat Y_1$ is eliminated by $m_E=v(c_\beta \hat Y_1+s_\beta \hat Y_2)/\sqrt2$, and the second Higgs-basis doublet couples through
\begin{equation}
D=-\sqrt2\,\tb\,\frac{m_E}{v}+\frac{\hat Y_2}{\cos\beta},
\end{equation}
where $\hat Y_{1,2}$ are the generic-basis matrices in the conventional left--right ordering and $Y_{1,2}=\hat Y_{1,2}^\dagger$ are the matrices in the index convention of \HG{} that enter Eq.~\eqref{eq:mnu} and Table~\ref{tab:pars}. The couplings $\Lambda^\nS$ below are written in the left--right ordering. Writing $-\mathcal L\supset\bar e_L\Lambda^\nS e_R\,\nS+\text{h.c.}$ for $\nS=h,H,A$,
\begin{equation}
\begin{gathered}\Lambda^h=\sba\frac{m_E}{v}+\cba\frac{D}{\sqrt2},\\
\Lambda^H=\cba\frac{m_E}{v}-\sba\frac{D}{\sqrt2},\qquad
\Lambda^A=\frac{iD}{\sqrt2},\end{gathered}
\label{eq:lambdas}
\end{equation}
so that the off-diagonal entries of $D$ generate tree-level flavour-changing neutral couplings. The angle $\beta$ enters only the Yukawa sector. The $\tau$ Yukawa coupling does not fix $\tb$, since $Y_2^{\tau\tau}$ is free. Instead, $\tb$ is defined through the quark sector, in which quarks couple to $\Phi_1$ only ($Y_{u2}=Y_{d2}=0$ in \HG{}). This is the type-I structure with the roles of $\Phi_1$ and $\Phi_2$ interchanged, so that the quark couplings scale with $\tb$ instead of $\cot\beta$. It selects the basis and does not impose natural flavour conservation on the leptons. The top quark then couples to $H_2$ in the Higgs basis with $\rho_t=-y_t\tb$, and to $h$, $H$ and $A$ with the factors $\kappa_h=\sba-\tb\,\cba$, $\kappa_H=\cba+\tb\,\sba$ and $\kappa_A=\tb$ (times $\gamma_5$) in units of the SM Yukawa coupling; $\rho_t$ enters the RG evolution of Sec.~\ref{sec:rg}.
\begin{table*}[t]\centering\footnotesize
\caption{The $11+8+6=25$ parameters, their ranges and how they are obtained in the scan (Sec.~\ref{sec:scan}). The Yukawa limits apply to the real and imaginary parts separately. The last two rows are the six quartics that can vary at a fixed spectrum and fixed $\lambda_3$.}\label{tab:pars}
\begin{tabular}{lll}\toprule
Parameter & Range & Determination\\\midrule
$|Y_2^{e\tau}|$ & $10^{-7}$--$0.1$ & sampled, logarithmic, random sign\\
$f_{e\tau},\,f_{\mu\tau}$ (real) & $|f_{e\tau}|,|f_{\mu\tau}|\le0.1$ & reconstructed from the neutrino data\\
$Y_2^{\tau\tau},Y_2^{\tau\mu},Y_2^{\tau e},Y_2^{\mu\tau}$ (complex) & $|\mathrm{Re}|,|\mathrm{Im}|\le0.1$ & reconstructed from the neutrino data\\\midrule
$\tb$ & $0.1$--$10$ & sampled, logarithmic\\
$M_{H^+}$ & $100$--$5000$~GeV & sampled, logarithmic\\
$M_{33}/M_{H^+}$ & $1/3$--$3$, with $M_{33}\ge100$~GeV & sampled, logarithmic\\
$u$ (trilinear, Eq.~\eqref{eq:charged}) & $0$--$0.999$ & sampled, uniform\\
$\lambda_4$ & $-1.5$--$1.5$ & sampled, uniform\\
$|\lambda_5|$ & $10^{-5}$--$0.5$ & sampled, logarithmic, random sign\\
$|\lambda_6|$ & $10^{-6}$--$0.3$ & sampled, logarithmic, random sign\\
$\lambda_3$ & $-0.5$--$1.5$ & optimised\\\midrule
$\lambda_2,\lambda_h$ & $0$--$2$ & optimised\\
$\lambda_7,\lambda_8,\lambda_9,\lambda_{10}$ & $-2$--$2$ & optimised\\\bottomrule
\end{tabular}\end{table*}

\subsection{Neutrino masses}
The one-loop Majorana mass matrix, at leading order in $m_\ell^2/m_{h_i^+}^2$, is (see \HG{})
\begin{align}
M_\nu={}&\frac{\sin2\varphi\,\tb}{8\sqrt2\,\pi^2 v}\ln\frac{m^2_{h_2^+}}{m^2_{h_1^+}}\Big[f\,m_E^2+m_E^2f^T\nonumber\\
&-\frac{v}{\sqrt2\,s_\beta}\big(f\,m_E\,Y_2+Y_2^T\,m_E\,f^T\big)\Big],
\label{eq:mnu}
\end{align}
and is diagonalised as $M_\nu=U^*\mathrm{diag}(m_1,m_2,m_3)U^\dagger$, where $U$ is the PMNS matrix since $m_E$ is diagonal. The effective masses are $m_{\beta\beta}=|(M_\nu)_{ee}|$ and $m_\beta^2=\sum_i|U_{ei}|^2m_i^2$. The matrix is linear in $f$, and depends on $Y_2$ and $\tb$ only through $Y_2/s_\beta$ and $f\tb$. At fixed scalar masses and mixing, a change of $\tb$ can therefore be absorbed in $f\propto1/\tb$ and $Y_2\propto s_\beta$, while the off-diagonal entries of $D$ grow with $\tb$.

The prefactor of Eq.~\eqref{eq:mnu} links the neutrino masses to the trilinear coupling. With $\sin2\varphi$ from Eq.~\eqref{eq:charged}, the mass matrix becomes
\begin{align}
M_\nu={}&\frac{\mu\,\tb}{8\pi^2}\,\frac{\ln(m^2_{h_2^+}/m^2_{h_1^+})}{m^2_{h_2^+}-m^2_{h_1^+}}\Big[f\,m_E^2+m_E^2f^T\nonumber\\
&-\frac{v}{\sqrt2\,s_\beta}\big(f\,m_E\,Y_2+Y_2^T\,m_E\,f^T\big)\Big].
\label{eq:fmu}
\end{align}
At fixed charged-scalar masses, $\tb$ and $Y_2$, a given neutrino mass matrix therefore requires $f\propto1/\mu$. A small $\mu$ thus implies large antisymmetric couplings, and with them a large contribution of the charged scalars to $\mu\to e\gamma$.

\subsection{Lepton-Yukawa texture and parameters}\label{sec:texture}
We restrict the Yukawa sector to the texture of \HG{}, with $f_{e\mu}=0$, $Y_2^{ee,e\mu,\mu e,\mu\mu}=0$, and $f$ and $Y_2^{e\tau}$ real. The non-vanishing entries are $f_{e\tau}$, $f_{\mu\tau}$, $Y_2^{e\tau}$ and the complex entries $Y_2^{\tau\tau}$, $Y_2^{\tau\mu}$, $Y_2^{\tau e}$ and $Y_2^{\mu\tau}$, giving $11$ real parameters. The reality of $f_{e\tau}$, $f_{\mu\tau}$ and $Y_2^{e\tau}$ is a choice of the phases $\theta_a$ of the three lepton flavours (with the right-handed fields rephased to keep $m_E$ real), $\theta_e+\theta_\tau=-\arg f_{e\tau}$, $\theta_\mu+\theta_\tau=-\arg f_{\mu\tau}$ and $\theta_\tau-\theta_e=-\arg Y_2^{e\tau}$.

The texture zeros are imposed on the low-energy Yukawa couplings that enter the LFV amplitudes. In the evaluation of the consistency scale these couplings (the diagonal lepton couplings of $H_1$, the matrix $D$ and $f$) are taken as boundary values at the matching scale $Q_0$ of Sec.~\ref{sec:matching}, without running between the electroweak scale and $Q_0$. They are then evolved with the one-loop Yukawa system of Sec.~\ref{sec:rge}, which does not preserve the zeros. The same convention defines the finite part of the Higgs penguins (Sec.~\ref{sec:higgspenguin}).

\section{Phenomenological constraints}\label{sec:constraints}
We confront the model with neutrino data, charged-lepton flavour violation, flavour-conserving lepton observables, electroweak precision data, flavour constraints on the quark couplings of the charged scalars, and Higgs and heavy-scalar searches. Table~\ref{tab:inputs} lists the main limits, and Sec.~\ref{sec:stat} the selection.
\begin{table*}[t]\centering\footnotesize
\caption{Main experimental inputs. Upper limits are imposed at the quoted confidence level. The $S,T,U$ values are from the PDG fit with $U$ free, with correlation coefficients $(0.91,-0.66,-0.88)$ for $(ST,SU,TU)$. Belle~II has reported a weaker limit, $\Br(\tau\to\mu\gamma)<9.5\times10^{-8}$~\cite{BelleII:2026tmg}.}\label{tab:inputs}
\begin{tabular}{llc}\toprule
Observable & Limit / value & Ref.\\\midrule
$\Br(\mu\to e\gamma)$ & $<\num{1.5e-13}$ (90\% CL, MEG~II) & \cite{MEGII:2025gzr}\\
$\Br(\tau\to\mu\gamma)$ & $<\num{4.2e-8}$ (90\% CL, Belle) & \cite{Uno:2021lal}\\
$\Br(\tau\to e\gamma)$ & $<\num{3.3e-8}$ (90\% CL, BaBar) & \cite{BaBar:2009hkt}\\
$\Br(\tau\to3\mu)$ & $<\num{1.9e-8}$ (90\% CL, Belle~II) & \cite{BelleII:2024tau3mu}\\
$\Br(\tau^-\to e^-\mu^+\mu^-)$ & $<\num{2.4e-8}$ (90\% CL, Belle~II) & \cite{BelleII:2025tau3l}\\
$\Br(\mu\to3e)$ & $<\num{1.0e-12}$ (90\% CL, SINDRUM) & \cite{SINDRUM:1987nra}\\
$\mu$Au$\,\to e$Au conversion rate & $<\num{7e-13}$ (90\% CL, SINDRUM~II) & \cite{SINDRUMII:2006dvw}\\
$\Br(h\to\mu\tau)$ & $<0.15\%$ (CMS), $<0.18\%$ (ATLAS), 95\% CL & \cite{CMS:2021rsq,ATLAS:2023mvd}\\
$\Br(h\to e\tau)$ & $<0.20\%$ (ATLAS), 95\% CL & \cite{ATLAS:2023mvd}\\
$|d_e|$ & $<4.1\times10^{-30}\;e\,$cm (HfF$^+$) & \cite{Roussy:2022cmp}\\
$|d_\mu|$ & $<1.8\times10^{-19}\;e\,$cm (95\% CL) & \cite{ParticleDataGroup:2026}\\
$|\Delta a_e|$ & $<2\times10^{-12}$ (screening value, new physics only) & \cite{Fan:2022eto,Parker:2018vye,Morel:2020dww}\\
$\Delta a_\mu=a_\mu^{\rm exp}-a_\mu^{\rm SM}$ & $(38\pm63)\times10^{-11}$ & \cite{Aliberti:2025beg,Muong-2:2025xyk}\\
$\sum m_\nu$, $m_\beta$ & $\le0.12$~eV (cut), classes $0.0642$, $0.072$~eV; $<0.45$~eV & \cite{Planck:2018vyg,Elbers:2025vlz,DESI:2024vi,KATRIN:2024cdt}\\
$S,\,T,\,U$ & $0.018\pm0.095$, $0.04\pm0.12$, $-0.013\pm0.086$ & \cite{ParticleDataGroup:2026}\\
$g_\tau/g_\mu$, $g_\tau/g_e$ & $1.0016(14)$, $1.0018(14)$, correlation $+0.67$ & \cite{HFLAV:2024ctg}\\
$\Br(B\to X_s\gamma)\times10^4$, $E_\gamma>1.6$~GeV & $3.49\pm0.19$ (SM theory $0.14$) & \cite{HFLAV:2024ctg,Misiak:2026xsg}\\
$\Delta m_{B_s}/\Delta m_{B_s}^{\rm SM}$, $R_{B\to\tau\nu}$ & windows $[0.897,1.110]$, $[0.695,2.029]$ (hard cuts, Sec.~\ref{sec:higgs}) & --\\\bottomrule
\end{tabular}

\end{table*}

\subsection{Neutrino masses and mixing}\label{sec:nu}
Neutrino masses are computed from Eq.~\eqref{eq:mnu}. The oscillation parameters are taken from the NuFIT~7.0 global fit~\cite{Esteban:2026nufit7,NuFIT70}, with the $\chi^2$ tables that include the tabulated atmospheric data of Super-Kamiokande, IceCube and KM3NeT/ORCA. The public tables are one-, two- and three-dimensional projections of the likelihood, which we combine by inclusion--exclusion,
\begin{align}
\chi^2_\nu={}&\Delta\chi^2_{\rm 3D}+\big[\Delta\chi^2_{13,23}-\Delta\chi^2_{23}\big]+\Delta\chi^2_{12,\Delta m^2_{21}}\nonumber\\&+\big[\Delta\chi^2_{13,12}-\Delta\chi^2_{13}-\Delta\chi^2_{12}\big].
\label{eq:chi2nu}
\end{align}
Here $\Delta\chi^2_{\rm 3D}(\sin^2\theta_{23},\Delta m^2_{3\ell},\delta)$ is the three-dimensional table, and $\Delta\chi^2_{ab}$ and $\Delta\chi^2_a$ are the two- and one-dimensional ones. All are interpolated linearly, with $\log_{10}\Delta m^2_{21}$ as the variable of the solar table. The remaining correlations, such as those of $\theta_{12}$ with $\Delta m^2_{3\ell}$ and $\delta$, are not included. The tables are relative to the global minimum, which lies in normal ordering, so every inverted-ordering projection contains the ordering offset of $14.23$. We subtract it from the lower-dimensional terms, so that it is counted once. This offset comes mostly from the atmospheric tables; without atmospheric data it is $2.1$~\cite{Esteban:2026nufit7}. It does not affect our selection, which is made relative to the minimum of each ordering (Sec.~\ref{sec:stat}).

The absolute mass scale is constrained by KATRIN, $m_\beta<0.45$~eV (90\% CL)~\cite{KATRIN:2024cdt}, and by cosmology. We impose $\sum m_\nu\le0.12$~eV, motivated by Planck plus BAO~\cite{Planck:2018vyg}. Tighter cosmological limits depend on the model and on the data combination. DESI-DR2 with Planck and ACT gives $\sum m_\nu<0.0642$~eV (95\%) for $\Lambda$CDM and three degenerate states~\cite{Elbers:2025vlz}, and an earlier combination gives $0.072$~eV~\cite{DESI:2024vi}. We do not cut on these two values but use them to classify the points. Inverted ordering requires $\sum m_\nu\gtrsim0.098$~eV. It can therefore satisfy the cut but neither of the tighter limits. The effective mass $m_{\beta\beta}$ is at most $51$~meV at the reported parameter points, below the upper end of the range $28$--$122$~meV that KamLAND-Zen reports for $^{136}$Xe~\cite{KamLANDZen:2024}. It is not used as a cut, since the limit depends on the nuclear matrix element.

\subsection{Charged-lepton flavour violation}\label{sec:clfv}
\paragraph{Radiative decays.} With the amplitude $T=e\,\epsilon^*_\mu\,\bar u_j\,m_i\,i\sigma^{\mu\nu}q_\nu\,(A_LP_L+A_RP_R)\,u_i$~\cite{Omura:2015nja},
\begin{equation}
\Br(\ell_i\to\ell_j\gamma)=\Br(\ell_i\to\ell_j\nu\bar\nu)\,\frac{48\pi^3\alpha}{G_F^2}\big(|A_L|^2+|A_R|^2\big),
\label{eq:br}
\end{equation}
where the leptonic branching ratio is one for $\mu\to e\gamma$. We include chirality flips on the external legs ($m_i$, $m_j$) and on the internal line ($m_k$), in three classes of diagrams.

(i) The exchange of $\nS=h,H,A$ with a charged lepton $k$ in the loop. For $m_\nS\gg m_k$,
\begin{align}
A_L^\nS&=\frac{1}{16\pi^2m_\nS^2}\sum_k\Big[\frac{m_k}{m_i}\Lambda^{\nS*}_{kj}\Lambda^{\nS*}_{ik}\Big(\ln\frac{m_\nS^2}{m_k^2}-\frac32\Big)\nonumber\\&\quad+\frac16\Lambda^{\nS*}_{kj}\Lambda^\nS_{ki}+\frac{m_j}{6\,m_i}\Lambda^{\nS}_{jk}\Lambda^{\nS*}_{ik}\Big],
\label{eq:dipole}
\end{align}
and
\begin{equation}
\label{eq:dipoleR}
\begin{split}A_R^\nS={}&\frac{1}{16\pi^2m_\nS^2}\sum_k\Big[\frac{m_k}{m_i}\Lambda^{\nS}_{jk}\Lambda^{\nS}_{ki}\Big(\ln\frac{m_\nS^2}{m_k^2}-\frac32\Big)\\&+\frac16\Lambda^{\nS}_{jk}\Lambda^{\nS*}_{ik}+\frac{m_j}{6\,m_i}\Lambda^{\nS*}_{kj}\Lambda^{\nS}_{ki}\Big],
\end{split}
\end{equation}
with $\Lambda^\nS$ from Eq.~\eqref{eq:lambdas}. This generalises Ref.~\cite{Omura:2015nja} to arbitrary internal leptons and finite $m_j$. The numerical results use the exact one-loop integrals; the expansion above agrees with them to $1.6\%$ for $\mu\to e\gamma$ and $0.23\%$ for $\tau\to\ell\gamma$ over a scan of the $H$ and $A$ masses.

(ii) The exchange of the charged scalars with a massless neutrino,
\begin{equation}\begin{split}
A_L^{(+)}=-\frac{1}{192\pi^2}\Big[(D^\dagger D)_{ji}K_D+\frac{m_j}{m_i}(4f^\dagger f)_{ji}K_f\Big],\\ K_D=\frac{c_\varphi^2}{m^2_{h_1^+}}+\frac{s_\varphi^2}{m^2_{h_2^+}},\quad K_f=\frac{s_\varphi^2}{m^2_{h_1^+}}+\frac{c_\varphi^2}{m^2_{h_2^+}},
\end{split}\end{equation}
and $A_R^{(+)}=-\big[(m_j/m_i)(D^\dagger D)_{ji}K_D+(4f^\dagger f)_{ji}K_f\big]/(192\pi^2)$ (see Ref.~\cite{Omura:2015nja} for the charged-doublet limit at $m_j=0$).

(iii) The two-loop Barr--Zee diagrams of Ref.~\cite{Omura:2015nja}, with $t$, $b$ and $\tau$ loops attached through $\nS\gamma\gamma$ and $\nS Z\gamma$ vertices, a $W$ loop ($\sba$ for $h$, $\cba$ for $H$), and a loop of the two charged scalars with the trilinear couplings of Sec.~\ref{sec:higgs}, through the function $F^{(2)}$ of Ref.~\cite{Ilisie:2015tra}. We add the $H^\pm W^\mp\gamma$ diagrams of Ref.~\cite{Ilisie:2015tra}, mapped onto the off-diagonal Zee couplings through the flavour structure of the dipole operator $\bar\ell_{Lj}\sigma^{\mu\nu}F_{\mu\nu}D_{ji}\ell_{Ri}$. In the diagonal limit and at exact alignment, $\Delta a_\mu$ from all diagrams agrees with GM2Calc~2~\cite{Athron:2021gm2calc2} to $10\%$ for charged-scalar masses of $90$--$1000$~GeV. With the opposite sign of the $H^\pm W^\mp\gamma$ set it would be at most $0.36$ of that value. This comparison does not test the off-diagonal entries. We therefore multiply this set by a factor $\xi$ and require every limit on the radiative decays to hold for $\xi=0,\pm1$. The rate is a convex quadratic function of $\xi$, so this covers all $\xi\in[-1,1]$. For $\tau\to\ell\gamma$, the figures of Sec.~\ref{sec:res} show the largest rate over this range.

All diagrams of class (iii) are proportional to $\Lambda_{e\mu}$ or $D_{e\mu}$, which vanish in this texture for $\mu\to e\gamma$. This decay is therefore given by the one-loop terms alone, while $\tau\to\ell\gamma$ receives all three classes.

\paragraph{Three-body decays of the $\tau$.} Tree-level exchange of the neutral scalars gives $\ell_i\to3\ell_j$. With $v^\nS_R(ab)=\Lambda^\nS_{ab}$, $v^\nS_L(ab)=\Lambda^{\nS*}_{ba}$ and $C_{XY}=\sum_\nS v^\nS_X(ji)\,v^\nS_Y(jj)/m_\nS^2$,
\begin{equation}
\begin{split}\Br(\ell_i\to3\ell_j)={}&\frac{\Br(\ell_i\to\ell_j\nu\bar\nu)}{32\,G_F^2}\Big(\tfrac12|C_{LL}|^2+\tfrac12|C_{RR}|^2\\&+|C_{LR}|^2+|C_{RL}|^2\Big)\end{split}
\label{eq:l3}
\end{equation}
for massless final states. For $\tau^-\to e^-\mu^+\mu^-$ the two negatively charged leptons are distinguishable and both factors $\tfrac12$ are replaced by one. The numerical rates add the box diagrams and the photon dipole to the tree-level amplitude and integrate the squared amplitude over the three-body phase space with finite lepton masses. The dipole dominates at nearly all reported parameter points: the rates follow $\Br(\tau\to3\mu)\simeq2.3\times10^{-3}\,\Br(\tau\to\mu\gamma)$ and $\Br(\tau^-\to e^-\mu^+\mu^-)\simeq2.1\times10^{-3}\,\Br(\tau\to e\gamma)$, because the tree-level exchange is suppressed by the muon Yukawa coupling. They stay below $0.3\%$ of the limits in Table~\ref{tab:inputs}.

\paragraph{$\mu\to3e$ and $\mu$--$e$ conversion.} Both vanish at tree level in this texture, since $D_{e\mu}=D_{\mu e}=0$. We compute the one-loop amplitudes in the effective Lagrangian of Kuno and Okada~\cite{Kuno:1999jp}: the photon dipole, the non-dipole photon penguin (the monopole, or charge-radius, form factor, called the photon monopole below), the $Z$ penguin with neutral and charged scalars, the box diagrams with neutral and with charged scalars, including the singlet, and the Higgs penguins described below. All loop functions are taken at zero momentum. Those of the photon and $Z$ penguins and of the boxes are finite. The rate of $\mu\to3e$ is the numerical Dalitz integral of the squared amplitude, with the antisymmetrisation of the two identical electrons and the photon pole of the dipole retained. The dipole alone reproduces $\Br(\mu\to3e)=\tfrac{\alpha}{3\pi}[\ln(m_\mu^2/m_e^2)-\tfrac{11}{4}]\Br(\mu\to e\gamma)$.

The conversion rate (CR), normalised to the muon capture rate, is assembled from the dipole, vector and scalar overlap integrals of Ref.~\cite{Kitano:2002mt} for gold and aluminium. We apply the SINDRUM bound on $\mu\to3e$~\cite{SINDRUM:1987nra} and the SINDRUM~II bound on conversion in gold~\cite{SINDRUMII:2006dvw}, and give the rate in aluminium for comparison with Mu2e. In the charged-scalar loop the photon dipole and monopole interfere destructively. Appendix~\ref{app:conv} derives their relative sign, and Sec.~\ref{sec:native} compares it with an independent code and with published results.

\paragraph{Higgs decays.} The decays $h\to\ell_i^\pm\ell_j^\mp$ have
\begin{equation}
\begin{gathered}\Gamma(h\to\ell_i^\pm\ell_j^\mp)=\frac{m_h}{8\pi}\big(|\Lambda^h_{ij}|^2+|\Lambda^h_{ji}|^2\big),\\ \Br_{ij}=\frac{\Gamma(h\to\ell_i^\pm\ell_j^\mp)}{\Gamma_h^{\rm SM}+\sum_{a<b}\Gamma(h\to\ell_a^\pm\ell_b^\mp)},\end{gathered}
\label{eq:hlfv}
\end{equation}
where $m_h=125.13$~GeV~\cite{ParticleDataGroup:2026} and the sum in the denominator runs over the three lepton-flavour-violating widths. The limits are $\Br(h\to\mu\tau)<0.15\%$ (CMS~\cite{CMS:2021rsq}), $<0.18\%$ (ATLAS~\cite{ATLAS:2023mvd}) and $\Br(h\to e\tau)<0.20\%$ (ATLAS~\cite{ATLAS:2023mvd}), at 95\% CL.

\paragraph{Higgs penguins.}\label{sec:higgspenguin}
The $e\mu$ and $\mu e$ couplings of $h$, $H$ and $A$ vanish at tree level but are induced at one loop. We compute the induced couplings $\delta\Lambda^\nS$ at zero momentum transfer and to first order in the external lepton masses. The diagram with $\nS$ attached to the internal lepton line contributes
\begin{equation}
\begin{split}\delta\Lambda^\nS_{ij}\supset{}&-\frac{1}{16\pi^2}\sum_{\nS',k,n}\Lambda^{\nS'}_{in}\Big[\big(B_0+m_k^2C_0\big)(\Lambda^{\nS\dagger})_{nk}\\&+m_nm_k\,C_0\,\Lambda^\nS_{nk}\Big]\Lambda^{\nS'}_{kj},\end{split}
\label{eq:penguin}
\end{equation}
where $B_0(0;m_n^2,m_{\nS'}^2)$ and $C_0$, with the masses $m_{\nS'}$, $m_n$ and $m_k$, are the scalar two- and three-point functions at zero momentum. The other contributions are the diagrams with $\nS$ attached to an internal neutral or charged scalar and the flavour-changing self-energies of the external leptons. Vertex diagrams with gauge or Goldstone bosons drop out for massless neutrinos, because these bosons couple diagonally in flavour and $D_{e\mu}=D_{\mu e}=0$. The divergences are subtracted in the $\overline{\rm MS}$ scheme at $Q_0$, the scale at which the texture zeros are imposed. The dependence on this scale cancels against the one-loop running of $D_{e\mu}$ and $D_{\mu e}$, which we verified numerically at the ten benchmark points.

The exchange of $h$ and $H$ then couples the lepton current to the scalar density of the nucleons with the coefficient
\begin{equation}
\frac{f_Nm_N}{v}\sum_{\nS=h,H}\frac{\kappa_\nS}{m_\nS^2}\,\delta\Lambda^\nS,\qquad f_N=\frac29+\frac79\sum_{q=u,d,s}f_q,
\end{equation}
where $f_q$ are the scalar couplings of the light quarks and the constant term accounts for the heavy quarks~\cite{Crivellin:2014cta}. We use $f_N=0.30$ for protons and neutrons. The coupling of $A$ to quarks is pseudoscalar and does not contribute to coherent conversion.

The Higgs penguins turn out to be negligible. They change the conversion rate in aluminium by at most $3\%$ at any reported parameter point, and by at most $0.006\%$ at the points above the projected Mu2e limit. At the points within the projected MEG~II sensitivity, where the dipole and the monopole nearly cancel, the change is at most $0.12\%$ in aluminium and $1.2\%$ in gold. The change of $\Br(\mu\to3e)$ is below $10^{-7}$ of its value. Doubling or halving $Q_0$ in the loop functions changes the conversion rates by less than $10^{-5}$ of their values. The effect is small because the largest products of couplings enter only with the muon mass.

The amplitudes do not contain the remaining Goldstone and gauge-boson loops, which are suppressed by $m_\ell/v$, nor boxes with quarks.

\subsection{Parametric structure of the LFV rates}\label{sec:structure}
\paragraph{$\mu\to e\gamma$.} Two contributions compete. The first is the charged-scalar loop with the antisymmetric couplings, $A_R^{(+)}\propto f_{e\tau}f_{\mu\tau}K_f$. By Eq.~\eqref{eq:fmu} it grows as $1/\mu^2$ at fixed scalar masses, $\tb$ and $Y_2$, and it dominates at the points with the largest rates (Sec.~\ref{sec:lfvres}).

The second is the loop of $H$ and $A$. Its largest logarithm comes with an internal chirality flip on the $\tau$ line, proportional to $m_\tau D_{\tau e}D_{\mu\tau}$. The contributions of $H$ and $A$ to this term have opposite signs and nearly cancel for a small mass splitting. The terms with an external chirality flip have the same sign for $H$ and $A$ and grow with $|Y_2^{e\tau}|$.

\paragraph{Dependence on the quartic couplings.} At a fixed physical spectrum and fixed $\lambda_3$, variations of $\lambda_2$, $\lambda_9$ and $\lambda_h$ leave all LFV amplitudes considered here unchanged. The quartics $\lambda_7$, $\lambda_8$ and $\lambda_{10}$ enter the charged-scalar trilinear couplings and can change the Barr--Zee terms of $\tau\to\ell\gamma$, the Higgs penguins and the $h\to\gamma\gamma$ rate. All six change the RG evolution.

\subsection{Flavour-conserving lepton observables}
\paragraph{Dipole moments.} The diagonal amplitudes give $\Delta a_\ell=m_\ell^2\,\mathrm{Re}\,(A_L+A_R)$ and $d_\ell=\tfrac12\,e\,m_\ell\,\mathrm{Im}\,(A_R-A_L)$, with the SM Higgs contribution subtracted. For the electric dipole moments we use the HfF$^+$ limit on $d_e$~\cite{Roussy:2022cmp} and $|d_\mu|<1.8\times10^{-19}\;e\,$cm~\cite{ParticleDataGroup:2026}. For the electron magnetic moment we require $|\Delta a_e|<2\times10^{-12}$ for the new-physics contribution. This exceeds the difference of $1.4\times10^{-12}$ between the SM predictions for the measured moment~\cite{Fan:2022eto} that follows from the two most precise values of the fine-structure constant~\cite{Parker:2018vye,Morel:2020dww}. At the reported parameter points $|\Delta a_e|\le2.4\times10^{-16}$ and $|d_\mu|\le3.0\times10^{-28}\;e\,$cm, far below both limits. The muon residual $\Delta a_\mu$ is taken against the SM value of Ref.~\cite{Aliberti:2025beg}. The normalisation of the Barr--Zee kernels is anchored to the published top-loop value $d_e/e=9.0\times10^{-27}$~cm per unit scalar electron coupling and pseudoscalar top coupling of $h$, normalised as in Ref.~\cite{Brod:2013cka}, which our calculation reproduces to $4\%$.

\paragraph{Lepton universality.} If only the singlet coupling is kept, charged-scalar exchange changes the rate of $\ell_b\to\ell_a\nu\bar\nu$ by an effective factor $g_{ab}^2$, with $g_{ab}=\sqrt{1+\epsilon|f_{ab}|^2}$, $\epsilon=\frac{\sqrt2}{G_F}(s_\varphi^2/m_{h_1^+}^2+c_\varphi^2/m_{h_2^+}^2)$ (\HG{}). These ratios are compared with the square roots of the measured rate ratios normalised to their SM values. Only two of the three ratios are independent, so we use $g_\tau/g_\mu$ and $g_\tau/g_e$ with correlation $+0.67$ and uncertainties $0.0014$~\cite{HFLAV:2024ctg}. At the reported parameter points the singlet term shifts them by up to $1.4\times10^{-3}$ and $2.5\times10^{-3}$, respectively, comparable to the uncertainties, so universality constrains the largest $f$. The doublet exchange through $D$ interferes with the SM amplitude at finite lepton mass. For the $\chi^2$ we therefore do not use this approximation. We evaluate the full tree-level rate with finite lepton masses, which contains the vector and scalar four-fermion couplings and their interference, the term of the Michel parameter $\eta$~\cite{Kuno:1999jp}. The lepton-number-violating channel is also included. The sign of the interference was checked against an independent spinor-trace evaluation with numerical Dalitz integration.

\paragraph{Electroweak precision data.} The oblique parameters follow the multi-doublet expressions of Grimus et al.~\cite{Grimus:2007if,Grimus:2008nb} with the charged-scalar mixing, and are compared with the PDG~2026 fit with $U$ free~\cite{ParticleDataGroup:2026}. The charged--charged contribution to $T$ is $-2\,w_1w_2F(m_{h_1^+}^2,m_{h_2^+}^2)/(16\pi^2\alpha v^2)$ with $w_1=c_\varphi^2$, $w_2=s_\varphi^2$ and $F(a,b)=\tfrac{a+b}{2}-\tfrac{ab}{a-b}\ln\tfrac ab$. This is four times the coefficient printed in Eq.~(A.1) of \HG{}, whose footnote~13 notes the same factor. We verified $S$, $T$ and $S+U$ against an independent calculation from the real-field gauge couplings of all scalars, which agrees to $10^{-8}$ at five generic points with $c_{\beta-\alpha}\le0.3$; the gauge and Goldstone loops proportional to $c_{\beta-\alpha}^2$ are not part of this comparison.

\subsection{Higgs, charged-scalar and flavour constraints}\label{sec:higgs}
\paragraph{Diphoton rate and trilinear couplings.} The charged scalars enter the $h\to\gamma\gamma$ partial-width ratio through
\begin{equation}
\begin{split}R_{\gamma\gamma}={}&|\mathcal A_{\gamma\gamma}|^2/|\mathcal A_{\gamma\gamma}^{\rm SM}|^2,\\ \mathcal A_{\gamma\gamma}^{\rm SM}={}&A_1(\tau_W)+\tfrac43A_{1/2}(\tau_t),\\ \mathcal A_{\gamma\gamma}={}&\sba A_1(\tau_W)+\tfrac43\kappa_hA_{1/2}(\tau_t)\\&+\sum_i\frac{g_{hh_i^+h_i^-}v^2}{2m^2_{h_i^+}}A_0(\tau_{h_i^+}),\end{split}
\end{equation}
with $\tau_X=4m_X^2/m_h^2$ and $A_j(\tau_X)=A_j^{\rm D}(1/\tau_X)$, where $A_j^{\rm D}$ are the loop functions of Refs.~\cite{Djouadi:2005gj,Djouadi:2005gi}, $g_{hh_1^+h_1^-}=c_\varphi^2\delta_{HH}+s_\varphi^2\delta_{hh}+2s_\varphi c_\varphi\delta_{Hh}$, $g_{hh_2^+h_2^-}=s_\varphi^2\delta_{HH}+c_\varphi^2\delta_{hh}-2s_\varphi c_\varphi\delta_{Hh}$, $\delta_{HH}=\sba\lambda_3+\cba\lambda_7$, $\delta_{hh}=\sba\lambda_8+\cba\lambda_{10}$ and $\delta_{Hh}=-\sba\mu/(\sqrt2v)$. The couplings of $H$ follow from $\sba\to\cba$ and $\cba\to-\sba$. The resulting photon coupling enters the HiggsSignals test below, and the measured rate thereby restricts $\lambda_3$, $\lambda_8$ and the trilinear coupling $\mu$.

\paragraph{Quark couplings of the charged scalars and $B\to X_s\gamma$.} The quark sector is type-I-like, so that $h_i^+$ couples to $t\bar b$ with strength $\sqrt2m_t\tb\,U_{iD}/v$, where $U_{1D}=\cos\varphi$, $U_{2D}=-\sin\varphi$ and $w_i=U_{iD}^2$. The new-physics shifts of the Wilson coefficients are $\Delta C_{7,8}=\tb^2\sum_iw_i[F^{(1)}_{7,8}(y_i)/3-F^{(2)}_{7,8}(y_i)]$, with $y_i=m_t^2/m_{h_i^+}^2$, the $\overline{\rm MS}$ mass $m_t(m_t)=163$~GeV and the leading-order functions of Ref.~\cite{Ciuchini:1997xe} at $\mu_0=160$~GeV. The branching ratio for $E_\gamma>1.6$~GeV is $\Br\times10^4=3.54-8.51\,\Delta C_7-2.16\,\Delta C_8$ (Eq.~(4) of Ref.~\cite{Misiak:2026xsg}), linear in the shifts. We require agreement with the measured average~\cite{HFLAV:2024ctg} within $2\sigma$, combining the experimental uncertainty with the SM theory uncertainty of Ref.~\cite{Misiak:2026xsg} in quadrature, which gives $3.02\le\Br\times10^4\le3.96$.

\paragraph{$B_s$ mixing.} The mass difference $\Delta m_{B_s}$ is computed at leading order from the $W$--$W$, $W$--$h_i^+$ and $h_i^+$--$h_j^+$ boxes with the top quark, in the normalisation of Refs.~\cite{Abbott:1979dt,Urban:1997gw} and with $m_t(m_t)=163$~GeV, $\Delta m_{B_s}/\Delta m_{B_s}^{\rm SM}=(S_{WW}+S_{WH}+S_{HH})/S_{WW}$. Our $S_{WH}$ includes the factor two of the mixed $W$--$h^+$ boxes, which Eq.~(A.1) of Ref.~\cite{Cheng:2014ova} writes as $2S_{WH}$, and is summed over the two charged mass eigenstates with weights $\cos^2\varphi$ and $\sin^2\varphi$. For a single charged doublet it reproduces, within the $2\%$ precision of the quoted coefficients, the type-I result $1+0.2\,t^2+0.035\,t^4$ of that reference at $m_{H^\pm}=500$~GeV, where $t=\cot\beta$ in its notation and $t=\tb$ in our quark convention. With the measurement $(17.766\pm0.006)~\mathrm{ps}^{-1}$~\cite{ParticleDataGroup:2026} and the SM prediction $18.4^{+0.7}_{-1.2}~\mathrm{ps}^{-1}$~\cite{DiLuzio:2019jyq}, the ratio is accepted for $0.897\le\Delta m_{B_s}/\Delta m_{B_s}^{\rm SM}\le1.110$, the $2\sigma$ range of the prediction. The reported parameter points reach the upper edge of this window, but keep a distance of $0.20$ from the edges of the $B\to X_s\gamma$ window, so $\Delta m_{B_s}$ is the stronger of the two limits on $\tb$.

\paragraph{$B\to\tau\nu$.} The two charged scalars couple to the quarks with $\tb$ and to the leptons through the $\tau$ column of $D$. The ratio $R_{B\to\tau\nu}$ to the SM sums their doublet exchange, which interferes with the SM amplitude, and a lepton-number-violating singlet term through $2f$, which does not interfere and vanishes without mixing. The measured branching ratio is $(1.12\pm0.19)\times10^{-4}$~\cite{ParticleDataGroup:2026}, and $\Br_{\rm SM}=G_F^2m_Bm_\tau^2(1-m_\tau^2/m_B^2)^2f_B^2|V_{ub}|^2\tau_B/(8\pi)$ with $f_B=190.0\pm1.3$~MeV~\cite{FLAG:2024oxs}. Since the exclusive and inclusive determinations of $|V_{ub}|$ disagree, we take the envelope $[3.43,4.06]\times10^{-3}$ of both~\cite{HFLAV:2024ctg}. A point is accepted if some $|V_{ub}|$ in the envelope, with $f_B$ varied by $\pm1\sigma$, gives $R_{B\to\tau\nu}\Br_{\rm SM}$ within $2\sigma$ of the measurement, which is $0.695\le R_{B\to\tau\nu}\le2.029$. At the reported parameter points $|R_{B\to\tau\nu}-1|\le10^{-5}$.

\paragraph{HiggsTools and scalar decays.} The Higgs signal strengths and the searches for additional scalars are tested with HiggsTools~1.3.0~\cite{Bahl:2022igd}: HiggsSignals~\cite{Bechtle:2020uwn} (dataset v1.1) for the $125$~GeV state and HiggsBounds~\cite{Bechtle:2020pkv} for $H$, $A$ and both charged scalars. The charged scalars are produced in $pp\to tbh_i^+$ and $t\to bh_i^+$, and their decays include the off-shell $t^*b$ mode below the $tb$ threshold. The decays of $H$ and $A$ include their flavour-violating modes, $A\to Zh$, $H\leftrightarrow ZA$ and $H,A\to h_i^\pm W^\mp$, and those into two scalars follow from the tree-level potential. The production of $H$ and $A$ in gluon fusion is the HiggsTools effective-coupling prediction. We require $\chi^2_{\rm HS}-\chi^2_{\rm HS,SM}\le3.84$, with $\chi^2_{\rm HS,SM}=152.05$ for $159$ observables. Table~\ref{tab:collcov} lists the channels covered by these tests.

\begin{table*}[t]\centering\footnotesize
\caption{Scope of the collider tests applied to each parameter point.}\label{tab:collcov}
\begin{tabular}{p{0.34\textwidth}p{0.58\textwidth}}\toprule
Channel & Treatment\\\midrule
$h$ signal strengths & HiggsSignals with $\kappa_{t,b,c,s}$, $\kappa_{Z,W}$, $\kappa_{\tau,\mu}$ from the Yukawa matrices, and $\kappa_{\gamma\gamma}$ with both charged-scalar loops; $\Gamma_h$ includes $h\to\ell\ell'$\\
$H$, $A$ searches & HiggsBounds with production from the effective couplings; LFV widths $\ell\ell'$ supplied; photon widths without charged-scalar loops\\
$A\to Zh,ZH$; $H\to ZA$ & included as chain decays\\
$H,A\to h_i^\pm W^\mp$ & included as chain decays\\
$h_2^+\to h_1^+Z$ & included\\
$H\to hh$ & included; resonant $hh$ searches applied by HiggsBounds\\
$H\to AA,h_i^+h_j^-$; $h_2^+\to h_1^+h,H$ & added to the total widths (no dedicated search channel)\\
$h_i^\pm\to\ell\nu$, $tb$, $t^*b$, light quarks & included; $pp\to tbh_i^+$, $t\to bh_i^+$\\
$pp\to h_i^+h_i^-$ & Drell--Yan test against slepton searches (Sec.~\ref{sec:higgs}), for each state separately; no dedicated charged-Higgs-pair search\\
$pp\to h_1^+h_2^-$ & not tested\\
Three-body and off-shell decays of the new scalars (other than $t^*b$) & not included; the $VV^*$ modes of the $125$~GeV state and of $H$ enter through the effective-coupling widths of HiggsTools\\
Other production modes & only those that HiggsTools derives from the effective couplings\\\bottomrule
\end{tabular}

\end{table*}

\paragraph{Drell--Yan production of charged scalars.} A charged scalar with a large branching ratio to $e\nu$ or $\mu\nu$ is constrained by searches for sleptons~\cite{Alcaide:2019kdq,Babu:2019mfe}. We confront $pp\to h_i^+h_i^-$ with the recast of Ref.~\cite{Das:2025dy}, which treats the charged scalar like a right-handed slepton, using the $13$~TeV NLO+NLL slepton cross sections of Ref.~\cite{Fuks:2013lya} interpolated in the doublet fraction. For a state decaying to both $e\nu$ and $\mu\nu$ we use the leptonic weight $B_\mu^2+0.85\,B_e^2$, whose factor reproduces the upper edges of the electron and muon exclusions ($425$ and $450$~GeV for the right-handed selectron and smuon~\cite{ATLAS:2019lff,Das:2025dy}); mixed-flavour final states are neglected. A $\tau\nu$-dominated state is excluded between $100$ and $350$~GeV if $B_\tau^2>0.5$, which extrapolates the exclusion that Ref.~\cite{Das:2025dy} quotes for a purely $\tau\nu$ state. At a $50\%$ branching ratio that reference finds no exclusion. The weight $0.85$, the interpolation in the doublet fraction, the $B_\tau^2>0.5$ rule (that is, $B_\tau>0.71$) and the treatment above $500$~GeV are approximations of this work. The recast does not extend above $500$~GeV: a state above $500$~GeV with summed leptonic branching ratio of at most $5\%$ is recorded as \emph{untested} and does not reject the point, and one with a larger ratio leaves the point unresolved, so that it is rejected.

\subsection{Selection}\label{sec:stat}
The measured quantities enter a $\chi^2$,
\begin{equation}
\begin{split}\chi^2_{\rm acc}={}&\chi^2_\nu+(\mathbf R-\mathbf R^{\rm exp})^{T}C_R^{-1}(\mathbf R-\mathbf R^{\rm exp})\\&+\chi^2_{STU}+\Big(\frac{\Delta a_\mu-\Delta a_\mu^{\rm exp}}{\sigma_{a_\mu}}\Big)^2,\end{split}
\label{eq:chi2}
\end{equation}
with the NuFIT term of Eq.~\eqref{eq:chi2nu}, the two independent universality ratios $\mathbf R$ with covariance $C_R$, the correlated oblique term and the muon $g-2$ residual. The upper limits are hard cuts at the quoted confidence level: the LFV rates of Sec.~\ref{sec:clfv}, $d_e$, $d_\mu$, $\Delta a_e$, $\Br(h\to\ell\tau)$, $m_\beta$ and $\sum m_\nu\le0.12$~eV. The windows of $B\to X_s\gamma$, $\Delta m_{B_s}$ and $B\to\tau\nu$, HiggsSignals, HiggsBounds, the Drell--Yan test and the vacuum test (Sec.~\ref{sec:vac}) are also hard cuts, and all scalar masses must exceed $100$~GeV. We also require $M_{22}-m_h^2>10^{-3}v^2$, so that $h$ is the lighter CP-even state. Near alignment this means that $m_H$ exceeds $m_h$ by at least $0.24$~GeV.

A reported parameter point satisfies all cuts, has a consistency scale of at least $10^{12}$~GeV (Sec.~\ref{sec:rg}), and fulfils
\begin{equation}
\Delta\chi^2_{\rm acc}=\chi^2_{\rm acc}-\chi^2_{\min}\le10,
\label{eq:dchi2}
\end{equation}
where $\chi^2_{\min}$ is the smallest value found in the scan for the same ordering, $2.47$ for normal and $16.69$ for inverted ordering. The two minima differ by $14.22$, almost exactly the NuFIT ordering offset of $14.23$, so the other terms of Eq.~\eqref{eq:chi2} do not distinguish the orderings. The value $10$ defines the sample and is not a confidence level, since the true minimum may lie slightly lower than the smallest value found.

\section{High-scale behaviour of the scalar sector}\label{sec:rg}
The low-energy parameters of Sec.~\ref{sec:model} define the quartic couplings at a matching scale. We ask up to which scale they can be evolved with the renormalisation-group equations while the scalar sector remains perturbative, satisfies tree-level perturbative unitarity and is bounded from below. We call the lowest scale at which one of these conditions fails the \emph{consistency scale} $\Lambda_{\rm c}$ of a point. It corresponds to the cutoff scale of the scalar sector in the terminology of Ref.~\cite{Kanemura:2000bq}. Above it our perturbative description of the model no longer holds; this need not coincide with the scale of new physics. The condition that the electroweak vacuum be the lowest minimum is tested at the input scale only (Sec.~\ref{sec:vac}).

\subsection{Renormalisation-group equations}\label{sec:rge}
We evolve the gauge couplings, the Yukawa couplings and the eleven quartics $\lambda_{1,\dots,10},\lambda_h$ of Eq.~\eqref{eq:V} with the one-loop equations of Machacek and Vaughn~\cite{Machacek:1983tz,Machacek:1983fi,Machacek:1984zw}, with $t=\ln Q$ ($\mu$ is reserved for the trilinear coupling). The complete system contains the top and bottom couplings to both Higgs-basis doublets, the lepton couplings of $H_1$, the full matrix $D$ and $f$, and allows for complex quartics. It starts from the boundary values of Sec.~\ref{sec:texture} and determines the consistency scale. The evolution of $D$ does not preserve the texture zeros, so $D_{e\mu}$ and $D_{\mu e}$ are generated above the matching scale; the low-energy rates of Sec.~\ref{sec:clfv} refer to the couplings at the matching scale, where the zeros hold.

If only the top Yukawa couplings are kept, the equations of the quartics take the form
\begin{equation}
\begin{split}16\pi^2\frac{d\lambda_i}{dt}={}&\sum_{jk}A_{ijk}\lambda_j\lambda_k\\&+\sum_j\big(y_t^2B^{t}_{ij}(r)+g_1^2B^{1}_{ij}+g_2^2B^{2}_{ij}\big)\lambda_j\\&+C^{11}_ig_1^4+C^{12}_ig_1^2g_2^2+C^{22}_ig_2^4+C^t_i(r)\,y_t^4,\end{split}
\label{eq:beta}
\end{equation}
with the coefficients listed in Appendix~\ref{app:rge}, which agree with an independent derivation with PyR@TE~3~\cite{Sartore:2020gou}. The top coupling to $H_2$ is $\rho_t=r\,y_t$, where $r=-\tb$ at the matching scale, since the quarks couple to $\Phi_1$ only. The coefficients $B^t_{ij}(r)$ and $C^t_i(r)$ collect the terms quadratic and quartic in the top Yukawa couplings. At one loop $y_t$ and $\rho_t$ have the same multiplicative factor, so $r$ does not run. The gauge couplings run with $b=(22/3,-3,-7)$ and
\begin{equation}
16\pi^2\frac{dy_t}{dt}=y_t\Big[\tfrac92y_t^2(1+r^2)-8g_3^2-\tfrac94g_2^2-\tfrac{17}{12}g_1^2\Big].
\end{equation}
We use this top-only system where many evolutions are needed: in the optimisation of the scan (Sec.~\ref{sec:stagec}) and in the tests of Sec.~\ref{sec:higherorders}. It reproduces the consistency scale of the complete system to $0.03$ decades or better at every reported parameter point (median $0.001$).

The dimensionful trilinear coupling $\mu$ does not enter the $\beta$ functions of the quartics. It affects the consistency scale through the matching, whose corrections contain powers of $\mu/m_{h_1^+}$, and through the conditions on the vacuum and on the applicability of the matching (Secs.~\ref{sec:vac} and~\ref{sec:matching}). At the reported parameter points the median correction to $\lambda_4$ in the central prescription grows from $0.006$ for $\epsilon_{\rm loop}<0.001$ to $0.035$ for $\epsilon_{\rm loop}>0.02$, with $\epsilon_{\rm loop}\propto\mu^2/m_{h_1^+}^2$ defined in Eq.~\eqref{eq:epsloop}, and that to $\lambda_1$ from $0.038$ to $0.056$.

\subsection{Boundedness from below}\label{sec:bfb}
\HG{} describes its conditions for boundedness from below as necessary and sufficient. For $\lambda_6\neq0$, however, its inequality $2|\lambda_6+\lambda_7|<\frac{\lambda_1+\lambda_2}{2}+\lambda_3+\lambda_4+\lambda_5$ is not sufficient (for general conditions with $\lambda_{6,7}\neq0$ see Refs.~\cite{Maniatis:2006fs,Ivanov:2006yq}). Along $H_2=\zeta H_1$, $h^+=0$ the quartic form in units of $|H_1|^4$ is $\frac{\lambda_1}{2}+2\lambda_6\zeta+(\lambda_3+\lambda_4+\lambda_5)\zeta^2+2\lambda_7\zeta^3+\frac{\lambda_2}{2}\zeta^4$. For $\lambda_1=0.26$, $\lambda_2=3.54$, $\lambda_6=0.8$ and all other quartics except $\lambda_h$ zero the inequality holds ($1.6<1.9$), while the form equals $-0.34$ at $\zeta=-0.3$, for any $\lambda_h>0$.

We therefore replace the condition by an exact reduction followed by a numerical minimisation. With $x=|H_1|^2$, $y=|H_2|^2$, $z=H_1^\dagger H_2$ ($|z|^2\le xy$) and $s=|h^+|^2$, the quartic potential is $V_4=V_4^{(12)}(x,y,z)+B\,s+\lambda_hs^2$, where $V_4^{(12)}$ involves only the two doublets and $B=\lambda_8x+\lambda_9y+2\,\mathrm{Re}(\lambda_{10}z)$. For $\lambda_h>0$ the minimum over $s\ge0$ gives
\begin{equation}
V_{\rm red}=V_4^{(12)}-\frac{\min(0,B)^2}{4\lambda_h}.
\label{eq:vred}
\end{equation}
For $\lambda_h<0$ the potential is unbounded along the singlet direction. For $\lambda_h>0$ it is bounded in every direction if and only if $V_{\rm red}\ge0$ on the compact set $x=a$, $y=1-a$, $z=\sqrt{a(1-a)}\,\rho\,e^{i\phi}$ with $a,\rho\in[0,1]$, on which we minimise. For real quartics the minimum over $z$ is known in closed form, and only $a=\sin^2\theta$ is scanned, on a grid of $65$ values of $\theta$. At fixed $\rho$ and $\phi$, and for every fixed $s$ that can minimise the potential, the second derivative of the quartic form with respect to $\theta$ is bounded by $16\sum_{i\le7}|\lambda_i|+2(|\lambda_8|+|\lambda_9|+|\lambda_{10}|)^2/\lambda_h$, which limits how far $V_{\rm red}$ can fall between two grid points. Intervals in which a smaller minimum is not excluded are halved, until the minimum is known to $10^{-9}$ or is shown to exceed $10^{-3}$. The search stops early if a value below $-10^{-3}$ is found, since the potential is then unbounded.

The phases of the lepton Yukawa couplings induce small imaginary parts of $\lambda_5$, $\lambda_6$, $\lambda_7$ and $\lambda_{10}$ along the evolution. We do not minimise over them but use an analytic bound on their effect: $B$ is lowered by $|\mathrm{Im}\,\lambda_{10}|$ and $V_{\rm red}$ by $\tfrac12|\mathrm{Im}\,\lambda_5|+|\mathrm{Im}\,\lambda_6|+|\mathrm{Im}\,\lambda_7|$, which can only make the test stricter. We compared the result with a direct minimisation of $V_{\rm red}$ over $a$, $\rho$ and $\phi$ for $1000$ random sets of quartics, half of them with imaginary parts of up to $10^{-4}$, with the minimum shifted to several values between $-10^{-4}$ and $10^{-4}$. For real quartics the two agree to $10^{-9}$, and for complex quartics our value never lies above the direct one.

We require $\lambda_h>0$ and $\min V_{\rm red}>\epsilon_{\rm bfb}=10^{-6}$. Along the evolution, the condition is lost at the first scale where $\min V_{\rm red}$ falls below $\epsilon_{\rm bfb}$. If $\min V_{\rm red}$ only touches the band $|\min V_{\rm red}|\le\epsilon_{\rm bfb}$ there, the outcome is marginal and the point is not reported.

\subsection{Perturbative unitarity and perturbativity}\label{sec:unitarity}
For the ten canonically normalised real scalar fields $\phi_a$, the $s$-wave amplitudes of the $55$ two-particle states $|ab\rangle$ ($a\le b$) at high energy are
\begin{equation}
\begin{gathered}\mathcal M_{(ab),(cd)}=-N_{ab}N_{cd}\,\frac{\partial^4V_4}{\partial\phi_a\partial\phi_b\partial\phi_c\partial\phi_d},\\ N_{ab}=\begin{cases}1/\sqrt2&a=b\\1&a\neq b\end{cases},\end{gathered}
\label{eq:unit}
\end{equation}
with $a_0=\mathcal M/(16\pi)$. We require $|\mathrm{Re}\,a_0|<1/2$ at tree level for every eigenvalue, that is $|\Xi_i|<8\pi$, where $\Xi_i$ denote the eigenvalues of this real symmetric matrix. For $\lambda_6=\lambda_7=0$ the doublet block reproduces the two-doublet eigenvalues of Ref.~\cite{Ginzburg:2005dt}, and the isolated singlet block gives $-4\lambda_h$, $-2\lambda_h$ and $-2\lambda_h$. For real quartics the matrix splits into blocks of definite hypercharge, isospin and CP, which we test separately. Imaginary parts connect different blocks. Their contribution to the matrix has a norm of at most $5\sum_i|\mathrm{Im}\,\lambda_i|$, with $i=5,6,7,10$, which we subtract from the limit $8\pi$. We compared the test with the eigenvalues of the full matrix for $60$ random sets of quartics, half of them complex. The largest eigenvalues agree for real quartics, and no complex set above the limit is accepted. At the reported parameter points the terms with imaginary parts change the consistency scale by at most $2\times10^{-5}$ decades. We also require $|\lambda_i|<4\pi$ for all quartics and that the Yukawa couplings, for matrices their norms, stay below $\sqrt{4\pi}$.

This criterion holds at energies far above all masses and does not constrain the dimensionful $\mu$. For the loop expansion in $\mu$ we require
\begin{equation}
\epsilon_{\rm loop}=\frac{\mu^2}{16\pi^2m_{h_1^+}^2}\le0.03,
\label{eq:epsloop}
\end{equation}
with $m_{h_1^+}$ the lighter charged-scalar mass. This implies $\mu^2/(16\pi m_{h_1^+}^2)\le0.1$ for the corresponding scattering amplitude and $\mu^4/(16\pi^2m_{h_1^+}^4)\le0.15$ for the induced quartic coupling.

\subsection{The electroweak vacuum}\label{sec:vac}
The cubic coupling $\mu$ allows charge-breaking minima that lie below the electroweak one~\cite{Barroso:2005hc,Babu:2019mfe}. With $\mu_1^2=-\lambda_1v^2/2$, $\mu_2^2=M_{H^+}^2-\lambda_3v^2/2$, $\mu_3^2=\lambda_6v^2/2$ and $\mu_h^2=M_{33}^2-\lambda_8v^2/2$, we search the tree-level potential over all ten real field components, including the charge-breaking directions, for minima deeper than $V_{\rm EW}=-\lambda_1v^4/8$. The search uses $121$ starting points, $81$ along the field directions and $40$ random. A point is accepted if no deeper minimum is found and at least half of the minimisations converge. The search is made at the input scale with the tree-level potential and does not address metastability. As a check we repeated it with $3000$ further random starting points at $642$ reported parameter points, $600$ of them chosen at random and the others being the points within the projected MEG~II sensitivity that reach $10^{19}$~GeV. No deeper minimum was found.

\subsection{Boundary conditions and matching}\label{sec:matching}
\paragraph{Tree-level boundary.} The tree-level boundary identifies the $\overline{\rm MS}$ quartics at $Q_0=\max(m_t,m_H,m_A,m_{h_1^+},m_{h_2^+})$, with $m_t=172.5$~GeV, with the tree-level expressions of Sec.~\ref{sec:model}. The SM $\overline{\rm MS}$ couplings at $m_t$~\cite{Buttazzo:2013uya} are run to $Q_0$ with the one-loop SM equations. We use the central values of Ref.~\cite{Buttazzo:2013uya}, which refer to a pole mass of $173.34$~GeV. For $172.5$~GeV $y_t$ would be $0.5\%$ smaller, well within the $\pm2\%$ variation below. All new states are active above $Q_0$ and none below it, which is a threshold approximation.

\paragraph{Applicability domain.} This single-scale boundary assumes that the new states are not widely separated and that the trilinear coupling is perturbative. We therefore evaluate the consistency scale only for points with $\max(m)/\min(m)\le3$ over $m_H$, $m_A$, $m_{h_1^+}$ and $m_{h_2^+}$ and with $\epsilon_{\rm loop}\le0.03$ (Eq.~\eqref{eq:epsloop}). Points outside this domain are not excluded by our analysis; they are not evaluated.

\paragraph{One-loop matching.} The spectrum and mixing of the input point are read as physical. The parameters $(\mu_1^2,\mu_2^2,\mu_3^2,\mu_h^2,\mu;\lambda_1,\lambda_4,\lambda_5,\lambda_6)$ are determined such that the one-loop effective potential ($\overline{\rm MS}$, Landau gauge, with the ten real scalars and the $W$, $Z$ and top loops) satisfies the tadpole conditions at $v=246.22$~GeV and reproduces this spectrum and mixing. The quartics $\lambda_{2,3,7,8,9,10,h}$ are $\overline{\rm MS}$ inputs. Photon, bottom and lighter-fermion loops are neglected in the matching. We use two prescriptions for the self-energies.

In the effective-potential prescription (EP) they are taken at zero momentum, as second derivatives of the one-loop effective potential. The Goldstone logarithm is regulated, $\ln|x|\to\ln\sqrt{x^2+X_0^2}$ with $X_0=m_h^2$. Changing $X_0$ by a factor of four in either direction moves the consistency scale by at most $0.11$ decades at $400$ reported parameter points, which include the $100$ points closest to $10^{12}$~GeV, and typically by less than $0.02$.

In the pole-symmetric prescription (PS), our central choice, they are evaluated at the physical masses with the one-loop self-energies of Ref.~\cite{Martin:2003qz}. The momentum of the off-diagonal elements is a convention. We take $p^2=m_h^2$ for every pair that contains the observed Higgs boson and the mean of the two squared masses otherwise. The reason is the element between $h$ and $H$, where a kinetic mixing can be mistaken for a correction to the potential. The top loop gives $\Pi_{hH}(p^2)\propto y_t\rho_t(\ldots)p^2$, so a momentum of order $m_H^2$ would shift the inferred $\lambda_6$ by an amount that grows with $m_H$, although the physical mixing $\cba$ is held fixed.

\paragraph{Boundary choices.} The three boundaries, tree level, EP and PS, are each evaluated with six sets of inputs: the default, the matching scale doubled to $2Q_0$, and shifts of $\pm2\%$ in $y_t$ and $\pm3\%$ in $g_3$ at $m_t$. Every matched boundary is matched afresh at its own scale with its own SM couplings. This gives eighteen boundary choices. The scale is not varied downwards, because the evolution assumes that all new states are active.

\paragraph{Consistency scale.} For each boundary choice $a$ the evolution stops at the first scale $\Lambda_{\rm c}^{(a)}$ where the potential is no longer bounded from below, an eigenvalue of Eq.~\eqref{eq:unit} exceeds $8\pi$, a quartic exceeds $4\pi$ or a Yukawa coupling exceeds $\sqrt{4\pi}$. If no condition fails, it stops at $10^{19}$~GeV, just below the Planck scale of $1.2\times10^{19}$~GeV, where gravity can no longer be neglected. The consistency scale of a point is the minimum over the eighteen choices,
\begin{equation}
\Lambda_{\rm c}=\min_{a=1,\ldots,18}\Lambda_{\rm c}^{(a)},
\label{eq:lamc}
\end{equation}
so $\Lambda_{\rm c}=10^{19}$~GeV is a lower limit. A point is reported only if all eighteen choices give a scale. If a condition already fails at the matching scale, the matching does not converge, or the outcome is marginal for any choice, the point is discarded.

\subsection{Sensitivity to higher orders}\label{sec:higherorders}
We test how the consistency scale depends on terms beyond our one-loop treatment in two ways. Both use the top-only system and are applied to every reported parameter point and all eighteen boundary choices. In these tests, a marginal evolution is assigned the scale at which it ends, and one whose integration fails counts as having no scale.

\paragraph{Two-loop running.} The two-loop terms of the $\beta$ functions of the gauge couplings, $y_t$, $\rho_t$ and the quartics were generated with PyR@TE~3. The boundary values are those of the one-loop matching, so this tests the running and not the threshold corrections at two loops.

\paragraph{Shifts of the matched quartics.} We shift the four quartics that the one-loop matching fixes, $\lambda_1$, $\lambda_4$, $\lambda_5$ and $\lambda_6$. Let $\delta_i^{(a)}$ be the magnitude of the one-loop matching correction of $\lambda_i$ for the boundary choice $a$; for the tree-level boundary we use the largest value among the six EP choices of the same point. The shifts are
\begin{equation}
\lambda_i^{(a)}\to\lambda_i^{(a)}+n\,\delta_i^{(a)},\qquad n\in\{-2,-1,+1,+2\},
\label{eq:shift}
\end{equation}
applied to one coupling at a time and to all four together with the same $n$. These shifts test the sensitivity to the boundary values. They are not an estimate of the theoretical uncertainty, which would require the two-loop matching. A point \emph{survives} a shift if its scale, again the minimum over the eighteen choices, stays at or above $10^{12}$~GeV. We abbreviate the shifts as $\pm1\delta$ and $\pm2\delta$.

\section{Numerical analysis}\label{sec:scan}
We search the parameter space of Table~\ref{tab:pars} for points that satisfy the constraints of Sec.~\ref{sec:constraints} and have a consistency scale of at least $10^{12}$~GeV. Each input parameter set fixes the scalar masses and mixings and the neutrino observables, from which the Yukawa couplings are reconstructed. Points that pass the low-energy constraints are kept, their remaining quartic couplings are optimised at a fixed spectrum, and the complete set of constraints and the consistency scale are then evaluated.

\subsection{Sampling and neutrino reconstruction}\label{sec:proposals}
\paragraph{Sampling.} The scalar inputs $\tb$, $M_{H^+}$, $M_{33}$, $u$, $\lambda_4$, $\lambda_5$ and $\lambda_6$ are drawn from the ranges of Table~\ref{tab:pars}. The three mixing angles, the two mass splittings and the Dirac phase are drawn from the NuFIT likelihood, $\exp(-\Delta\chi^2_\nu/2)$ with $\chi^2_\nu$ of Eq.~\eqref{eq:chi2nu}, for $\Delta\chi^2_\nu\le12$ above the minimum of the ordering. The Majorana phases are uniform. The coupling $Y_2^{e\tau}$ is drawn from the range of Table~\ref{tab:pars}. The lightest neutrino mass is drawn with equal probability uniformly from zero or logarithmically from $10^{-5}$~eV, up to $0.030$~eV for normal and $0.015$~eV for inverted ordering, which covers nearly all of the range allowed by $\sum m_\nu\le0.12$~eV. Depending on the mass splittings, the sum at these upper ends is $0.119$--$0.120$~eV for normal and $0.117$--$0.120$~eV for inverted ordering. The narrow region between these values and the cut is not sampled. We generate $2.5\times10^6$ input parameter sets for each ordering, in $500$ independent parts. The random seed of each part is derived from its number, so the sampled input parameters can be reproduced exactly. The scan used an earlier version of the optimiser, so a new scan with the public code can give different optimised quartics at some points. At the reported parameter points the public code reproduces the values given here.

\paragraph{Reconstruction.} At a fixed scalar sector, the mass matrix $M_\nu=U^*\mathrm{diag}(m_i)U^\dagger$ is inverted exactly for the Yukawa couplings of the texture. The $\mu\mu$, $e\mu$ and $ee$ elements of Eq.~\eqref{eq:mnu} require
\begin{equation}
(M_\nu)_{\mu\mu}\,r_f^2-2(M_\nu)_{e\mu}\,r_f+(M_\nu)_{ee}=0,\qquad r_f=\frac{f_{e\tau}}{f_{\mu\tau}}.
\label{eq:roots}
\end{equation}
The two roots give two sets of Yukawa couplings with the same scalar sector and the same neutrino mass matrix. For a given root, the mass matrix and the sampled value of $Y_2^{e\tau}$ fix the other ten real Yukawa parameters in closed form. Each input parameter set therefore gives two \emph{parameter points}, one for each root. Their LFV rates can differ strongly: where both are reported, $\Br(\mu\to e\gamma)$ differs by a median factor of about six. We use the freedom to rephase the lepton fields to make $f_{e\tau}$, $f_{\mu\tau}$ and $Y_2^{e\tau}$ real.

The $11$ real Yukawa parameters exceed the nine neutrino observables (three masses, three angles and three phases). At a fixed scalar sector, the couplings that reproduce given observables therefore form a two-dimensional family for each root. One direction is $Y_2^{e\tau}$, which we sample. The other corresponds to rephasings of the mass matrix before the inversion, and is fixed by using the standard parametrisation of $U$. The reconstruction rests on cancellations between the two terms of Eq.~\eqref{eq:mnu}, which Appendix~\ref{app:bm} discusses.

\subsection{Selection and optimisation}\label{sec:presel}
\paragraph{Preliminary selection.}\label{sec:gate}
Every reconstructed point is tested against the domain of Table~\ref{tab:pars}, the applicability domain of the matching (Sec.~\ref{sec:matching}) and the low-energy constraints of Sec.~\ref{sec:constraints}, before any evolution. At this stage the limits on the LFV rates are loosened by a factor of three, because the optimised quartics enter $\tau\to\ell\gamma$. The bound on $\chi^2_{\rm acc}$ is $16$ for normal and $30$ for inverted ordering, looser than the final selection.

\paragraph{Optimisation of the scalar potential.}\label{sec:stagec}
For the points that remain, the seven quartics $\lambda_2$, $\lambda_3$, $\lambda_7$, $\lambda_8$, $\lambda_9$, $\lambda_{10}$ and $\lambda_h$ are chosen to maximise the consistency scale. The quantity maximised is the lowest scale over the eighteen boundary choices, computed with the top-only equations. It also includes the scales obtained after shifting each matched quartic by $\pm1\delta$ (Eq.~\eqref{eq:shift}) for the boundary choices that limit the scale most often. Without this margin the optimisation tends to end at points where a small downward shift of $\lambda_1$ already violates boundedness from below. We require $0.91\le R_{\gamma\gamma}\le1.2$ and that no deeper minimum of the potential is found. The maximisation uses differential evolution~\cite{Storn:1997uea} with a population of $42$ over $25$ generations. To save time, the first five generations are ranked with two tests only, both with the tree-level boundary and $g_3\times0.97$: $\lambda_1$ shifted by $-1\delta$ and $\lambda_6$ by $+1\delta$. A spectrum for which every trial is still inconsistent at the matching scale is then dropped. During the optimisation the size $\delta_i$ of a shift is taken from the EP prescription at $2Q_0$ for all boundary choices. The final evaluation below uses the full definitions of Sec.~\ref{sec:higherorders}. The search is not guaranteed to find the global maximum, so the scale obtained is a lower bound on the highest scale possible for the given spectrum.

\paragraph{Full evaluation.}\label{sec:valid}
At the optimised quartics, all constraints of Sec.~\ref{sec:constraints} are evaluated without relaxation, including HiggsTools and the vacuum search. The consistency scale is computed with the complete one-loop system for all eighteen boundary choices (Eq.~\eqref{eq:lamc}). The equations are integrated with an adaptive fifth-order Runge--Kutta method with a relative step error of $10^{-6}$. The conditions of Sec.~\ref{sec:rg} are tested at four scales within each step, and the first violation is located by bisection.

\paragraph{Reported sample.}\label{sec:report}
Table~\ref{tab:counts} gives the number of points after each step. The largest reductions before the optimisation come from the applicability domain of the matching, $\chi^2_{\rm acc}$, $\Delta m_{B_s}$ and $B\to X_s\gamma$. Among the constraints applied after it, HiggsBounds removes the most points. The selection $\Delta\chi^2_{\rm acc}\le10$ of Eq.~\eqref{eq:dchi2} leaves $240\,458$ reported parameter points from $133\,992$ input parameter sets.

\begin{table}[t]\centering\footnotesize
\caption{Input parameter sets and parameter points after each step of the scan. Each set gives two points.}\label{tab:counts}
\begin{tabular}{lrr}\toprule
 & Normal & Inverted\\\midrule
Input parameter sets & $2\,500\,000$ & $2\,500\,000$\\
Parameter points & $5\,000\,000$ & $5\,000\,000$\\
Valid spectrum and reconstruction & $4\,576\,780$ & $4\,577\,668$\\
Preliminary selection & $437\,919$ & $418\,077$\\
$\Lambda_{\rm c}\ge10^{12}$~GeV & $175\,300$ & $165\,979$\\
All constraints & $135\,928$ & $128\,870$\\
$\Delta\chi^2_{\rm acc}\le10$ (reported) & $123\,974$ & $116\,484$\\\midrule
Input parameter sets, reported & $68\,377$ & $65\,615$\\\bottomrule
\end{tabular}
\end{table}

\subsection{Coverage of the scan}\label{sec:coverage}
The numbers of points in this work depend on the sampling distributions and on the optimisation, so they do not measure how common viable points are in the parameter space. We tested the effect of the random seeds by dividing the scan into five groups of $100$ parts each, according to the number of the part modulo five. The number of reported points varies by about $1\%$ between the groups, and the number within the projected MEG~II sensitivity lies between $320$ and $402$. The largest conversion rates come from single points and vary by a factor of about four. In each of the five groups we find, for both orderings, points within MEG~II reach that remain consistent up to $10^{19}$~GeV and points above the projected Mu2e limit. Each group also contains points within MEG~II reach with $\sum m_\nu<0.0642$~eV and a consistency scale above $10^{16}$~GeV.

Some edges of the sample are choices and not physical limits. The lower end $\tb=0.1$ and the upper end $|Y_2|\le0.1$ define the domain that we study, and $660$ reported points lie within $10\%$ of the largest sampled value $|\lambda_5|=0.5$. The upper end of $\tb$ is instead a property of the points found. Although we sample up to $\tb=10$, every point found with $\Lambda_{\rm c}\ge10^{12}$~GeV has $\tb<0.72$. The coupling of the top quark to $H_2$, $\rho_t=-y_t\tb$, grows with $\tb$ and lowers the consistency scale: among the reported points with $\tb>0.6$ the highest scale is $10^{13.8}$~GeV. The limits from $\Delta m_{B_s}$ and $B\to X_s\gamma$ also remove large $\tb$, most effectively for light charged scalars. The absence of points elsewhere does not exclude a region, since the optimisation is not exhaustive and one of the two continuous Yukawa directions is not explored.

\section{Results and discussion}\label{sec:res}
\subsection{Viable parameter space and cosmological constraints}\label{sec:pilot}
Viable parameter points exist for both neutrino mass orderings. Table~\ref{tab:intersect} lists the size of the reported sample and of the subsets discussed below, with the largest LFV rates in each. The consistency scales range from the lower limit of the selection, $10^{12}$~GeV, to the end of the evolution at $10^{19}$~GeV, which $1208$ points reach. The charged-scalar masses span $m_{h_1^+}=100$--$2551$~GeV and $m_{h_2^+}=135$--$5535$~GeV, and $m_H$ and $m_A$ extend to $2.75$~TeV.

\begin{table*}[!t]
\caption{Reported parameter points by selection: numbers of points and of input parameter sets, largest rates, and numbers of points at or above the projected sensitivities of MEG~II ($\mu\to e\gamma$, $6\times10^{-14}$), Mu3e Phase~II ($\mu\to3e$, $10^{-16}$), Mu2e (aluminium, $8.4\times10^{-17}$) and Belle~II ($\tau\to e\gamma$, $9.0\times10^{-9}$, for $\xi=1$). The shifts are defined in Eq.~\eqref{eq:shift}.}\label{tab:intersect}
\centering\footnotesize\setlength{\tabcolsep}{4pt}
\begin{tabular}{lrrccc rrrr}
\toprule
 & & & \multicolumn{3}{c}{Largest rate} & \multicolumn{4}{c}{Points within reach of}\\
Selection & Points & Sets & $\mu\to e\gamma$ & $\mu\to3e$ & $\mu$Al$\,\to e$Al & MEG~II & Mu3e & Mu2e & Belle~II\\
\midrule
All reported & $240\,458$ & $133\,992$ & $1.5\times10^{-13}$ & $3.2\times10^{-14}$ & $2.7\times10^{-13}$ & 1744 & 5426 & 3039 & 2199\\
Inverted ordering & $116\,484$ & $65\,615$ & $1.5\times10^{-13}$ & $3.2\times10^{-14}$ & $2.7\times10^{-13}$ & 1058 & 3554 & 2393 & 1048\\
Normal ordering & $123\,974$ & $68\,377$ & $1.5\times10^{-13}$ & $1.3\times10^{-15}$ & $1.2\times10^{-14}$ & 686 & 1872 & 646 & 1151\\
$\Delta\chi^2_{\rm acc}\le3.84$ & $63\,397$ & $35\,217$ & $1.5\times10^{-13}$ & $1.9\times10^{-14}$ & $1.6\times10^{-13}$ & 489 & 1507 & 807 & 595\\\midrule
$\sum m_\nu<0.072$~eV (normal) & $71\,765$ & $39\,637$ & $1.5\times10^{-13}$ & $8.2\times10^{-16}$ & $5.5\times10^{-15}$ & 288 & 752 & 230 & 674\\
$\sum m_\nu<0.0642$~eV (normal) & $56\,663$ & $31\,292$ & $1.5\times10^{-13}$ & $8.2\times10^{-16}$ & $5.5\times10^{-15}$ & 227 & 584 & 169 & 552\\\midrule
$\Lambda_{\rm c}\ge10^{14}$~GeV & $119\,358$ & $73\,210$ & $1.5\times10^{-13}$ & $3.2\times10^{-14}$ & $2.7\times10^{-13}$ & 1161 & 3505 & 1454 & 588\\
$\Lambda_{\rm c}\ge10^{16}$~GeV & $33\,246$ & $23\,767$ & $1.5\times10^{-13}$ & $4.2\times10^{-15}$ & $3.6\times10^{-14}$ & 533 & 1407 & 229 & 42\\
$\Lambda_{\rm c}=10^{19}$~GeV & $1208$ & $1070$ & $1.4\times10^{-13}$ & $8.0\times10^{-16}$ & $1.6\times10^{-16}$ & 42 & 95 & 1 & 0\\
$\sum m_\nu<0.0642$~eV, $\Lambda_{\rm c}\ge10^{16}$~GeV & $7850$ & $5553$ & $1.5\times10^{-13}$ & $8.0\times10^{-16}$ & $4.0\times10^{-16}$ & 86 & 181 & 16 & 12\\\midrule
Survive each single $\pm1\delta$ & $191\,506$ & $109\,477$ & $1.5\times10^{-13}$ & $3.2\times10^{-14}$ & $2.7\times10^{-13}$ & 1571 & 4876 & 2509 & 1499\\
Survive each single $\pm1\delta$ and $\pm2\delta$ & $5540$ & $5121$ & $1.5\times10^{-13}$ & $1.1\times10^{-15}$ & $1.0\times10^{-14}$ & 105 & 294 & 27 & 7\\
\bottomrule
\end{tabular}
\end{table*}

The two mass orderings populate different ranges of $\sum m_\nu$. Inverted-ordering points have $\sum m_\nu=0.098$--$0.119$~eV. They satisfy the cut of $0.12$~eV but are in tension with the DESI and CMB bound in $\Lambda$CDM~\cite{Elbers:2025vlz}, so the inverted-ordering results require that this bound be relaxed, for instance in extended cosmologies. The oscillation data also prefer normal ordering, by $\Delta\chi^2=14.2$ with the atmospheric tables used here and by $2.1$ without atmospheric data~\cite{Esteban:2026nufit7}. We select the points of each ordering relative to its own minimum and show both. For normal ordering $\sum m_\nu$ starts at $0.058$~eV, and points with $\sum m_\nu<0.0642$~eV reach the projected sensitivity of MEG~II also for consistency scales above $10^{16}$~GeV (Table~\ref{tab:intersect}). The effective masses are $m_{\beta\beta}=17$--$51$~meV and $m_\beta=48$--$52$~meV for inverted ordering, and $m_{\beta\beta}<31$~meV and $m_\beta=9$--$31$~meV for normal ordering.

\subsection{Sensitivity to higher-order corrections}\label{sec:matchsens}
\paragraph{Two-loop running.} With the two-loop $\beta$ functions of Sec.~\ref{sec:higherorders}, the consistency scale does not decrease at any reported parameter point. It increases by a median of $0.61$ decades, and by $0.48$--$0.76$ decades for $90\%$ of the points. The lowest two-loop scale is $10^{12.4}$~GeV.

\begin{figure*}[!t]
\centering\includegraphics[width=\textwidth]{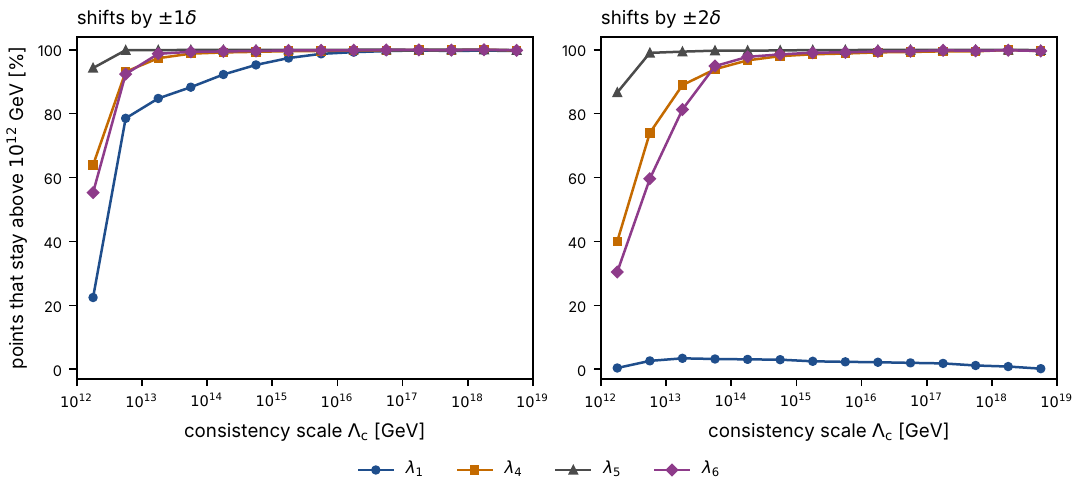}
\caption{Fraction of the reported parameter points that remain consistent up to $10^{12}$~GeV for both signs of a shift of one matched quartic by $1\delta$ (left) or $2\delta$ (right), against the unshifted consistency scale.}\label{fig:shift}
\end{figure*}

\paragraph{Shifts of the matched quartics.} Table~\ref{tab:shift} gives the number of points whose scale falls below $10^{12}$~GeV when a matched quartic is shifted, and Fig.~\ref{fig:shift} shows the fraction that survives as a function of the unshifted scale. For shifts by $\pm1\delta$, $191\,506$ of the $240\,458$ points survive every single test. Of these, $16\,940$ points ($8.8\%$) fall below $10^{12}$~GeV when all four quartics are shifted together by $+1\delta$ or $-1\delta$. The points that fail lie mostly close to the lower limit of the selection. Above $10^{14}$~GeV at least $92\%$ of the points in each bin of Fig.~\ref{fig:shift} survive the shift of any one coupling by $\pm1\delta$.

\begin{table}[!htb]
\centering\footnotesize
\caption{Number of the $240\,458$ reported parameter points whose consistency scale falls below $10^{12}$~GeV when the matched quartics are shifted (Eq.~\eqref{eq:shift}).}\label{tab:shift}
\begin{tabular}{lrrrr}
\toprule
Shifted & $+1\delta$ & $+2\delta$ & $-1\delta$ & $-2\delta$ \\
\midrule
$\lambda_1$ & $25\,271$ & $64\,281$ & $24\,949$ & $233\,361$ \\
$\lambda_4$ & $11\,674$ & $24\,824$ & $3485$ & $9586$ \\
$\lambda_5$ & $698$ & $1929$ & $1293$ & $3359$ \\
$\lambda_6$ & $7083$ & $24\,950$ & $14\,376$ & $36\,491$ \\
all four & $41\,828$ & $105\,627$ & $31\,625$ & $220\,859$ \\
\bottomrule
\end{tabular}
\end{table}

The coupling $\lambda_1$ matters most, for two reasons. Its value is tied to the Higgs mass, $\lambda_1\simeq m_h^2/v^2\simeq0.26$, and the matching correction has a median size of $18\%$ of it. In addition, the top-quark loops first drive $\lambda_1$ down, as in the SM, so that it is smallest between about $10^{5}$ and $10^{7}$~GeV at the ten benchmark points of Sec.~\ref{sec:bp}. A downward shift can make the potential unbounded there, and $95\%$ of the points that fail for $\lambda_1-1\delta$ do so below about $10^{6}$~GeV. An upward shift acts differently. It brings the loss of unitarity to a somewhat lower scale, and $95\%$ of the points that fail for $\lambda_1+2\delta$ remain consistent up to at least $10^{11}$~GeV.

Only $3\%$ of the points survive $\lambda_1-2\delta$. This small fraction reflects our optimisation, which asks for a margin of $1\delta$ (Sec.~\ref{sec:stagec}) and otherwise maximises the scale, so most points end close to that margin. The points that survive every single shift up to $\pm2\delta$ nevertheless include $105$ within the projected MEG~II sensitivity, from both orderings.

The $42$ points within this sensitivity that reach $10^{19}$~GeV, $15$ with normal and $27$ with inverted ordering, show the same pattern. Five of them, all with normal ordering, also satisfy $\sum m_\nu<0.0642$~eV. At $41$ of the $42$ points the scale stays above $10^{17.6}$~GeV for every single shift by $\pm1\delta$, and at $7$ of these it remains at $10^{19}$~GeV. None survives $\lambda_1-2\delta$. Such points therefore persist under every single shift by $\pm1\delta$, but the scale of an individual point can drop strongly if the next order lowers $\lambda_1$ by more.

\begin{figure*}[!t]
\centering\includegraphics[width=\textwidth]{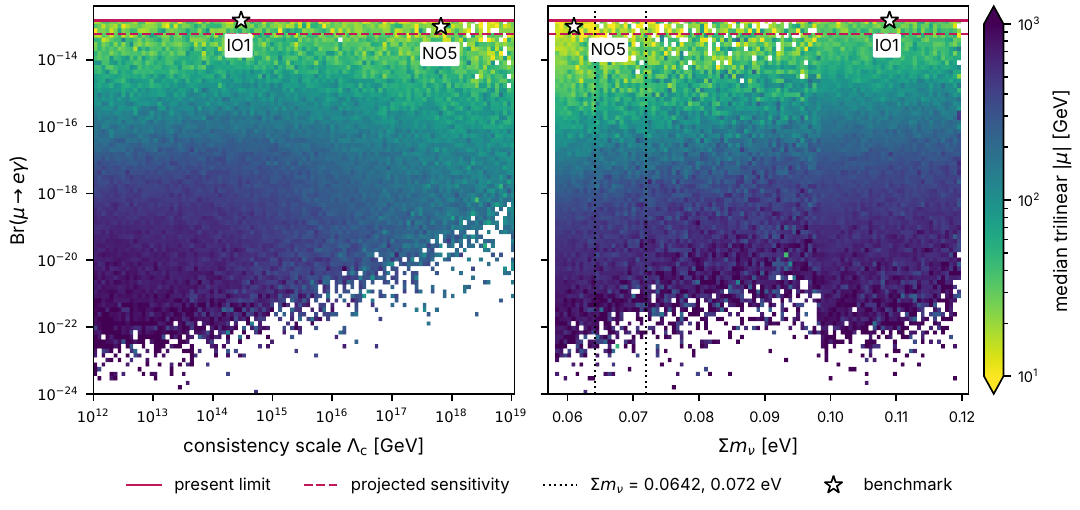}
\caption{$\Br(\mu\to e\gamma)$ of the reported parameter points against the consistency scale (left) and the sum of the neutrino masses (right). The colour gives the median of $|\mu|$ in each cell; white cells contain no point. The benchmark points are those of Sec.~\ref{sec:bp}.}\label{fig:muegLc}
\end{figure*}

\paragraph{Corrections to the neutrino mass matrix.} The Yukawa couplings are reconstructed from the leading-order mass matrix, Eq.~\eqref{eq:mnu}, whose terms nearly cancel (App.~\ref{app:bm}). Higher-order corrections of the kind estimated in Ref.~\cite{Schmidt:2025run} could therefore matter. For each point within the projected sensitivity of MEG~II or above that of Mu2e, we multiply each of the seven independent terms in the bracket of Eq.~\eqref{eq:mnu} (those with $m_\mu^2$, $m_\tau^2$ and the five entries of $Y_2$) by $1+\epsilon$. The numbers $\epsilon$ are drawn independently and uniformly up to a maximal size of $1\%$, $5\%$ or $10\%$. Table~\ref{tab:refit} uses one set of random numbers for each point and size. The couplings are then reconstructed again from the same neutrino observables, at fixed scalar sector and $Y_2^{e\tau}$. The ratio $f_{e\tau}/f_{\mu\tau}$ does not change, since the observables fix it through Eq.~\eqref{eq:roots}. The overall size of $f$ and the other entries of $Y_2$ do.

\begin{table}[!htb]
\centering\footnotesize\setlength{\tabcolsep}{3pt}
\caption{Effect of random corrections, up to the given size, to each term of the neutrino mass matrix: fraction of the $1744$ MEG~II and $3039$ Mu2e points that remain within reach, fraction that is also allowed by all constraints, and range of the new rate divided by the original one.}\label{tab:refit}
\begin{tabular}{lrrcrrc}
\toprule
 & \multicolumn{3}{c}{MEG~II, $\mu\to e\gamma$} & \multicolumn{3}{c}{Mu2e, $\mu$Al$\,\to e$Al}\\
Size & remain & allowed & ratio & remain & allowed & ratio\\
\midrule
$1\%$ & $98.5\%$ & $97.8\%$ & $0.96$--$1.04$ & $99.8\%$ & $99.7\%$ & $0.96$--$1.05$\\
$5\%$ & $94.7\%$ & $88.4\%$ & $0.82$--$1.23$ & $98.4\%$ & $98.0\%$ & $0.80$--$1.22$\\
$10\%$ & $88.7\%$ & $77.6\%$ & $0.68$--$1.52$ & $97.2\%$ & $96.7\%$ & $0.66$--$1.57$\\
\bottomrule
\end{tabular}
\end{table}

All constraints of the reported sample are then applied again, including $\Delta\chi^2_{\rm acc}\le10$ and $\Lambda_{\rm c}\ge10^{12}$~GeV. The neutrino observables are unchanged by construction, and the spectrum, the vacuum, the oblique parameters, $\Delta m_{B_s}$, $B\to X_s\gamma$ and $h\to\gamma\gamma$ do not depend on the lepton couplings. The LFV rates, lepton universality, the dipole moments, $B\to\tau\nu$, the slepton recast, the HiggsTools tests and the consistency scale are evaluated anew.

Table~\ref{tab:refit} shows that the rates change by amounts comparable to the corrections or a few times larger, not by the much larger factors that the cancellation might suggest. Nearly all points near the MEG~II sensitivity that fail a constraint exceed the present limit on $\mu\to e\gamma$, and none fails $\Delta\chi^2_{\rm acc}\le10$ alone. The consistency scale changes by at most $0.003$ decades. For the $42$ points that reach $10^{19}$~GeV within the MEG~II sensitivity we repeated the test with $50$ sets of random numbers. On average $37\pm2$ of them keep both properties and remain allowed for corrections of up to $5\%$, and $32\pm2$ for up to $10\%$, where the error is the standard deviation between the sets. Points of both orderings remain in every set. The test covers corrections that rescale the leading-order terms. It does not calculate them, and it does not include terms with a different flavour structure.

\subsection{High-scale consistency and lepton flavour violation}\label{sec:lfvres}
\paragraph{$\mu\to e\gamma$ and the trilinear coupling.} The rate of $\mu\to e\gamma$ extends up to the present limit for every consistency scale up to $10^{19}$~GeV (Fig.~\ref{fig:muegLc}). Large rates come from the charged-scalar loop with the couplings $f$. At every point within the projected MEG~II sensitivity, this contribution alone reproduces the rate to $2\%$, and the $H$ and $A$ loops alone would give at most $4\%$ of it. By Eq.~\eqref{eq:fmu}, a small trilinear coupling $\mu$ then favours a large rate, since the neutrino masses require $f\propto1/\mu$. The colour in Fig.~\ref{fig:muegLc} shows this: the median $\mu$ is $25$~GeV within the MEG~II reach, compared with $292$~GeV in the whole sample.

\begin{figure*}[!t]
\centering\includegraphics[width=\textwidth]{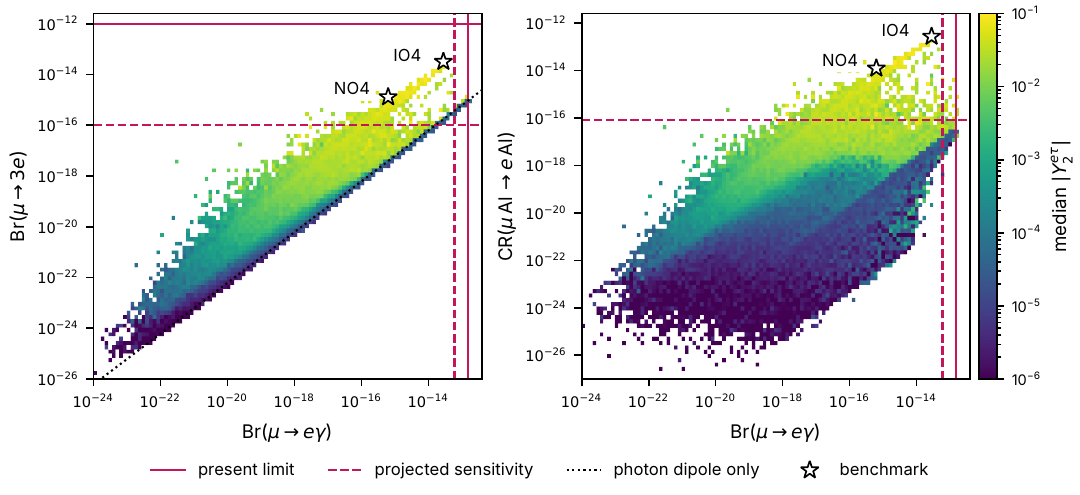}
\caption{$\Br(\mu\to3e)$ (left) and the $\mu$--$e$ conversion rate in aluminium (right) against $\Br(\mu\to e\gamma)$ for the reported parameter points. The colour gives the median of $|Y_2^{e\tau}|$ in each cell.}\label{fig:mu3e}
\end{figure*}

A small $\mu$ also goes with a high consistency scale, as expected from the matching corrections, which grow with $\mu$ (Sec.~\ref{sec:rge}). The two effects combine, so that the lower edge of the populated region in Fig.~\ref{fig:muegLc} rises with the scale. The median rate increases from $10^{-18.1}$ for $\Lambda_{\rm c}<10^{13}$~GeV to $10^{-16.3}$ for $\Lambda_{\rm c}>10^{18}$~GeV. Part of this increase comes from the lighter scalars at high scales, but it persists within restricted mass intervals. In four intervals of $m_{h_1^+}$ of $150$~GeV each, between $100$ and $700$~GeV, the median rate for $\Lambda_{\rm c}\ge10^{16}$~GeV exceeds that for $\Lambda_{\rm c}<10^{13}$~GeV by factors between $5$ and $46$. The direction of the effect follows from Eq.~\eqref{eq:fmu}, whereas the median values depend on the sampling.

\begin{figure*}[!t]
\centering\includegraphics[width=\textwidth]{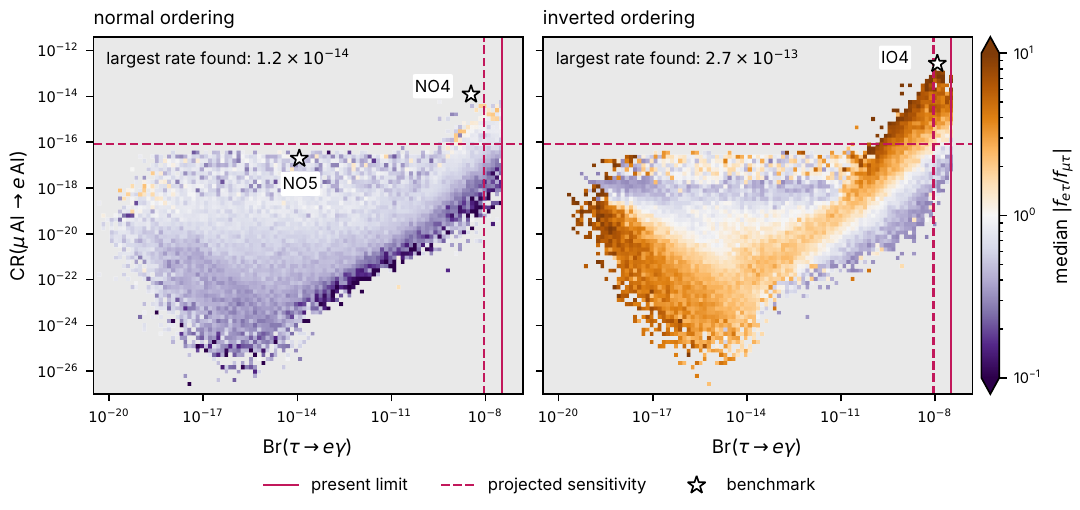}
\caption{Conversion rate in aluminium against $\Br(\tau\to e\gamma)$ for normal (left) and inverted (right) ordering. The colour gives the median of $|f_{e\tau}/f_{\mu\tau}|$ in each cell, with white at equal couplings. $\Br(\tau\to e\gamma)$ is the largest value for $|\xi|\le1$ (Sec.~\ref{sec:clfv}).}\label{fig:conv}
\end{figure*}

\paragraph{$\mu\to3e$.} If the photon dipole dominates, $\Br(\mu\to3e)\simeq6.1\times10^{-3}\,\Br(\mu\to e\gamma)$~\cite{Kuno:1999jp}, the dotted line in the left panel of Fig.~\ref{fig:mu3e}. Every point within the projected MEG~II sensitivity then also lies above the Mu3e Phase~II benchmark of $10^{-16}$, and Mu3e reaches $3682$ further points. Most of them follow the dipole line. For $|Y_2^{e\tau}|$ of a few times $10^{-2}$, however, the photon monopole of the $H$ and $A$ loops exceeds the dipole, and $\Br(\mu\to3e)$ reaches $3.2\times10^{-14}$, above the value of $\Br(\mu\to e\gamma)$ at the same point.

\paragraph{$\mu$--$e$ conversion.} The conversion rates are shown in Fig.~\ref{fig:mu3e} (right) and, for each mass ordering, in Fig.~\ref{fig:conv}. Conversion and $\mu\to e\gamma$ test different couplings. At the $1744$ points within the projected MEG~II sensitivity, the photon dipole alone would give a conversion rate of $2.7\times10^{-3}\,\Br(\mu\to e\gamma)$ in aluminium, above the projected Mu2e limit. The monopole of the same charged-scalar loop interferes destructively and lowers the rate to a median of $2.0\times10^{-4}\,\Br(\mu\to e\gamma)$, so only $15$ of these points exceed this limit. This suppression depends on the relative sign of dipole and monopole, which Sec.~\ref{sec:native} tests.

\begin{figure*}[!t]
\centering\includegraphics[width=\textwidth]{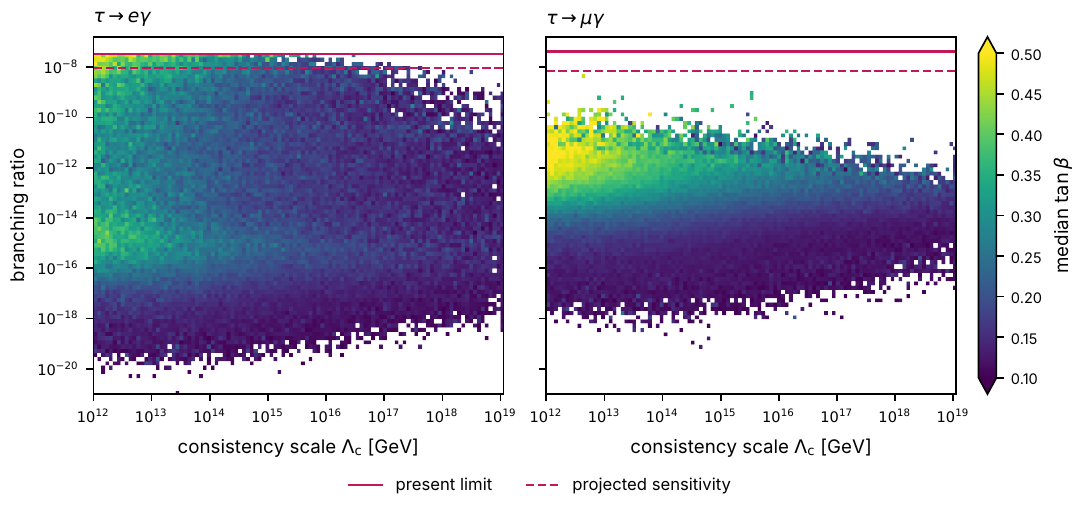}
\caption{$\Br(\tau\to e\gamma)$ (left) and $\Br(\tau\to\mu\gamma)$ (right) of the reported parameter points, the largest values for $|\xi|\le1$, against the consistency scale. The colour gives the median of $\tb$ in each cell.}\label{fig:lfvscale}
\end{figure*}

The $3039$ points above the projected Mu2e limit instead have large $|Y_2^{e\tau}|$, with a median of $0.04$, and their rate comes mainly from the photon monopole of the $H$ and $A$ loops, which is proportional to $Y_2^{e\tau}Y_2^{\mu\tau}$. Of these, $2314$ are out of reach of both MEG~II and Mu3e.

\begin{table}[!htb]
\centering\footnotesize\setlength{\tabcolsep}{2.6pt}
\caption{Reported parameter points within reach of Belle~II in $\tau\to e\gamma$, for three weights $\xi$ of the $H^\pm W^\mp\gamma$ diagrams (Sec.~\ref{sec:clfv}). The largest rate is that of the whole sample, the highest scale that of the counted points.}\label{tab:belle}
\begin{tabular}{rrrrrcc}
\toprule
 & & & \multicolumn{2}{c}{also within} & largest & highest\\
$\xi$ & Normal & Inverted & MEG~II & Mu2e & rate & $\Lambda_{\rm c}$ [GeV]\\
\midrule
$1$ & $1151$ & $1048$ & $6$ & $928$ & $3.3\times10^{-8}$ & $10^{17.6}$\\
$0$ & $209$ & $188$ & $1$ & $215$ & $1.7\times10^{-8}$ & $10^{16.5}$\\
$-1$ & $0$ & $0$ & $0$ & $0$ & $6.7\times10^{-9}$ & --\\
\bottomrule
\end{tabular}
\end{table}

The rate depends on the mass ordering. The $\tau\tau$ element of Eq.~\eqref{eq:mnu} contains the combination $f_{e\tau}m_eY_2^{e\tau}+f_{\mu\tau}m_\mu Y_2^{\mu\tau}$. For large $|Y_2^{e\tau}|$ its two terms must nearly cancel to keep the neutrino masses small, which gives
\begin{equation}
|Y_2^{\mu\tau}|\simeq\frac{m_e}{m_\mu}\left|\frac{f_{e\tau}}{f_{\mu\tau}}\right||Y_2^{e\tau}|.
\label{eq:ymt}
\end{equation}
At the points above the projected Mu2e limit the median deviation from this relation is $10\%$. The ratio $|f_{e\tau}/f_{\mu\tau}|$ is fixed by the neutrino mass matrix through Eq.~\eqref{eq:roots}. It stays below $3$ for normal ordering but exceeds $10$ at about $1\%$ of the inverted-ordering points. The largest conversion rates found are therefore of order $10^{-14}$ for normal and $10^{-13}$ for inverted ordering.

\paragraph{$\tau$ and Higgs decays.} The coupling $Y_2^{e\tau}$ also drives $\tau\to e\gamma$, mainly through the two-loop Barr--Zee diagrams (Fig.~\ref{fig:lfvscale}). Its rate reaches the present BaBar limit, and $2199$ points lie above the Belle~II projection of $9.0\times10^{-9}$~\cite{Banerjee:2022xuw}, up to a consistency scale of $10^{17.6}$~GeV (Table~\ref{tab:belle}). The largest rates decrease at higher scales, whereas those of $\mu\to e\gamma$ stay close to the present limit. The two decays probe different couplings, and their rates show negligible monotonic correlation in our sample (Spearman coefficient $0.001$). Six points are within reach of both MEG~II and Belle~II. By contrast, every point above the projected Mu2e limit has $\Br(\tau\to e\gamma)>2.8\times10^{-11}$, and $928$ of them are within the reach of Belle~II.

These numbers depend on the $H^\pm W^\mp\gamma$ diagrams, whose off-diagonal couplings we could not check independently (Sec.~\ref{sec:clfv}). Table~\ref{tab:belle} compares our result, $\xi=1$, with the cases without these diagrams, $\xi=0$, and with their opposite sign, $\xi=-1$. At the $2199$ points the rate for $\xi=0$ is $0.37$--$0.57$ of that for $\xi=1$. Without these diagrams $397$ points remain within the reach of Belle~II, and with the opposite sign none does. The predicted reach of Belle~II therefore depends strongly on these diagrams, whereas the results for the muon channels do not depend on $\xi$.

\begin{table*}[!t]
\centering\scriptsize
\caption{Benchmark points. Masses and $\mu$ are in GeV, and $\tau\to e\gamma$ is the largest value for $|\xi|\le1$. The smallest $\chi^2_{\rm acc}$ of the scan is $2.47$ for normal and $16.69$ for inverted ordering.}\label{tab:bpnew}
\setlength{\tabcolsep}{2.6pt}
\begin{tabular}{llrrrrrrcccccr}
\toprule
 & Selection & $m_{h_1^+}$ & $m_{h_2^+}$ & $m_H$ & $m_A$ & $\mu$ & $\tb$ & $|Y_2^{e\tau}|$ & $\mu\to e\gamma$ & $\mu\to3e$ & $\mu$Al$\,\to e$Al & $\tau\to e\gamma$ & $\chi^2_{\rm acc}$\\
\midrule
IO1 & max $\mu\to e\gamma$ & 221 & 610 & 629 & 631 & 18 & 0.339 & $1.7\times10^{-5}$ & $1.5\times10^{-13}$ & $8.2\times10^{-16}$ & $3.1\times10^{-17}$ & $3.0\times10^{-15}$ & 25.2 \\
IO2 & $10^{19}$~GeV & 140 & 333 & 156 & 153 & 17 & 0.109 & $4.7\times10^{-5}$ & $1.4\times10^{-13}$ & $8.0\times10^{-16}$ & $2.4\times10^{-17}$ & $1.6\times10^{-14}$ & 20.2 \\
IO3 & min $\chi^2$ & 400 & 482 & 511 & 511 & 30 & 0.181 & $2.8\times10^{-3}$ & $3.9\times10^{-15}$ & $2.2\times10^{-17}$ & $9.3\times10^{-19}$ & $2.6\times10^{-11}$ & 16.7 \\
IO4 & max conversion & 242 & 517 & 506 & 513 & 373 & 0.130 & $8.2\times10^{-2}$ & $2.8\times10^{-14}$ & $3.2\times10^{-14}$ & $2.7\times10^{-13}$ & $1.2\times10^{-8}$ & 20.9 \\
NO1 & max $\mu\to e\gamma$ & 339 & 634 & 638 & 638 & 29 & 0.174 & $1.3\times10^{-4}$ & $1.5\times10^{-13}$ & $8.2\times10^{-16}$ & $3.1\times10^{-17}$ & $3.4\times10^{-14}$ & 9.8 \\
NO2 & $10^{19}$~GeV & 146 & 205 & 184 & 189 & 12 & 0.122 & $6.4\times10^{-6}$ & $1.4\times10^{-13}$ & $7.8\times10^{-16}$ & $2.6\times10^{-17}$ & $3.0\times10^{-16}$ & 4.7 \\
NO3 & min $\chi^2$ & 211 & 273 & 192 & 192 & 14 & 0.121 & $9.0\times10^{-7}$ & $3.4\times10^{-14}$ & $1.8\times10^{-16}$ & $6.5\times10^{-18}$ & $9.4\times10^{-18}$ & 2.5 \\
NO4 & max conversion & 246 & 391 & 342 & 342 & 251 & 0.105 & $3.9\times10^{-2}$ & $6.3\times10^{-16}$ & $1.3\times10^{-15}$ & $1.2\times10^{-14}$ & $3.4\times10^{-9}$ & 8.3 \\
NO5 & low $\sum m_\nu$ & 111 & 185 & 163 & 163 & 11 & 0.119 & $4.1\times10^{-5}$ & $9.8\times10^{-14}$ & $5.4\times10^{-16}$ & $1.9\times10^{-17}$ & $1.2\times10^{-14}$ & 2.6 \\
NO6 & survives $\pm2\delta$ & 103 & 256 & 261 & 261 & 14 & 0.135 & $1.2\times10^{-3}$ & $6.5\times10^{-14}$ & $3.6\times10^{-16}$ & $1.3\times10^{-17}$ & $8.5\times10^{-12}$ & 9.3 \\
\bottomrule
\end{tabular}
\end{table*}

\begin{table*}[!t]
\centering\footnotesize\setlength{\tabcolsep}{4pt}
\caption{Neutrino observables, three quartics and scales of the benchmark points. The limiting choice is the boundary choice that sets $\Lambda_{\rm c}$ (dash: all choices reach $10^{19}$~GeV). The last four columns give $\log_{10}$ of a scale in GeV: for the PS prescription with default inputs, $\Lambda_{\rm c}$, and the lowest scale when one matched quartic is shifted by $\pm1\delta$ or $\pm2\delta$ (Eq.~\eqref{eq:shift}; dash: the starting point is already inconsistent).}\label{tab:bpnu}
\begin{tabular}{lrrrrrrlrrrr}
\toprule
 & $\sum m_\nu$ [eV] & $m_{\beta\beta}$ [meV] & $m_\beta$ [meV] & $\lambda_2$ & $\lambda_9$ & $\lambda_h$ & Limiting choice & PS & $\Lambda_{\rm c}$ & $\pm1\delta$ & $\pm2\delta$\\
\midrule
IO1 & 0.109 & 43.3 & 49.8 & 0.098 & 0.395 & 0.056 & tree, $y_t\times0.98$ & 14.7 & 14.5 & 13.8 & -- \\
IO2 & 0.108 & 48.6 & 49.4 & 0.033 & 0.065 & 0.105 & -- & 19 & 19 & 18.1 & 5.5 \\
IO3 & 0.102 & 30.3 & 49.1 & 0.231 & 0.043 & 0.365 & tree, $y_t\times1.02$ & 12.5 & 12.5 & 12.3 & -- \\
IO4 & 0.102 & 20.5 & 49.1 & 0.275 & $-0.106$ & 0.130 & tree, $y_t\times0.98$ & 16.1 & 15.8 & 15.0 & 4.3 \\
NO1 & 0.076 & 3.9 & 14.1 & 0.026 & 0.476 & 0.071 & tree, $g_3\times0.97$ & 14.6 & 14.3 & 13.7 & 4.3 \\
NO2 & 0.085 & 8.2 & 17.6 & 0.054 & 0.012 & 0.046 & -- & 19 & 19 & 19 & 6.0 \\
NO3 & 0.059 & 2.1 & 8.8 & 0.078 & $-0.096$ & 0.139 & tree, $y_t\times0.98$ & 18.8 & 18.2 & 17.2 & 16.2 \\
NO4 & 0.084 & 7.3 & 17.1 & 0.204 & 0.122 & 0.049 & PS, $g_3\times0.97$ & 14.1 & 14.0 & 13.6 & -- \\
NO5 & 0.061 & 2.6 & 9.0 & 0.223 & 0.142 & 0.122 & tree, $y_t\times0.98$ & 18.0 & 17.8 & 17.4 & 5.5 \\
NO6 & 0.059 & 2.7 & 8.9 & 0.051 & 0.234 & 0.167 & tree, $y_t\times0.98$ & 18.0 & 17.7 & 16.8 & 15.9 \\
\bottomrule
\end{tabular}
\end{table*}

The rate of $\tau\to\mu\gamma$ stays below $4.6\times10^{-9}$, under the Belle~II projection of $6.9\times10^{-9}$. Large values require large $\tb$, which lowers the consistency scale. The decay $h\to e\tau$ reaches the ATLAS limit of $0.20\%$ at the points with the largest $|Y_2^{e\tau}|$ and a sizeable $\cba$, whereas $\Br(h\to\mu\tau)\le7.3\times10^{-6}$ is far below the present limits.

\subsection{Benchmark parameter points}\label{sec:bp}
Table~\ref{tab:bpnew} lists ten reported parameter points and Table~\ref{tab:bpnu} their neutrino observables, scales and the three quartics that do not enter the LFV rates. The first four of each ordering follow the same criteria: the largest $\Br(\mu\to e\gamma)$ (IO1, NO1), the largest $\Br(\mu\to e\gamma)$ among the points that reach $10^{19}$~GeV (IO2, NO2), the smallest $\chi^2_{\rm acc}$ (IO3, NO3) and the largest conversion rate in aluminium (IO4, NO4). NO5 has the smallest $\chi^2_{\rm acc}$ of all points within the projected MEG~II sensitivity and also satisfies $\sum m_\nu<0.0642$~eV. NO6 has the highest consistency scale among the points within this sensitivity that survive every single shift up to $\pm2\delta$. The input parameters are given in App.~\ref{app:bm}.

All ten points survive every single shift by $\pm1\delta$, but only NO3 and NO6 every single shift by $\pm2\delta$. The other eight fail for $\lambda_1-2\delta$ (Sec.~\ref{sec:matchsens}). Where a limiting choice exists, unitarity is the first condition to fail.

The points illustrate the two mechanisms of Sec.~\ref{sec:lfvres}. IO1, IO2, NO1, NO2, NO5 and NO6 have a small $\mu$, and their rate of $\mu\to e\gamma$ comes from the singlet couplings $f$. IO4 and NO4 have a large $|Y_2^{e\tau}|$ instead. Their conversion rates exceed the projected Mu2e limit by factors of about $3200$ and $150$, although $\Br(\mu\to e\gamma)$ lies below the projected MEG~II sensitivity at both.

\begin{figure*}[!t]
\centering\includegraphics[width=0.88\textwidth]{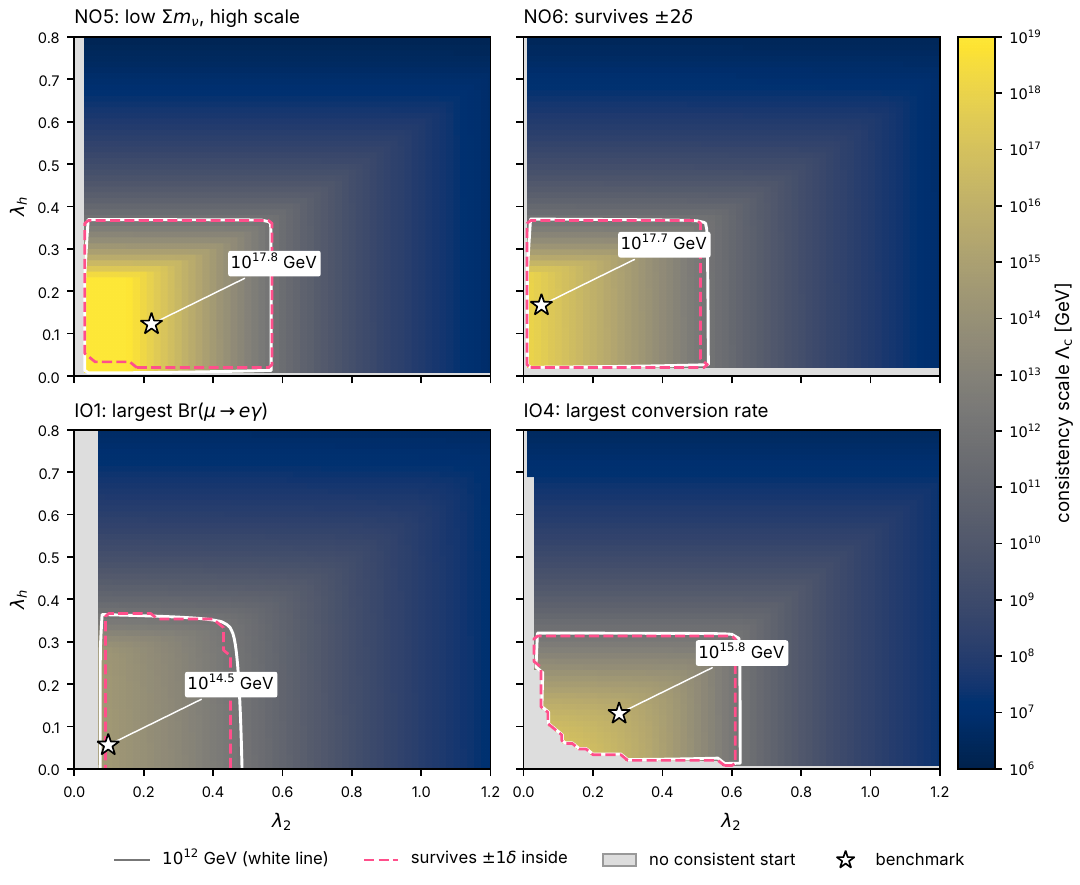}
\caption{Consistency scale in the $(\lambda_2,\lambda_h)$ plane for four benchmark points. All other parameters, and with them the LFV rates, are fixed in each panel. Inside the dashed line the point also survives each single shift by $\pm1\delta$.}\label{fig:lammap}
\end{figure*}

\subsection{High-scale behaviour at fixed LFV rates}\label{sec:fixedspec}
\paragraph{Dependence on $\lambda_2$ and $\lambda_h$.} At fixed scalar masses, mixing angles, $\tb$ and Yukawa couplings, the quartics $\lambda_2$, $\lambda_9$ and $\lambda_h$ do not enter the LFV amplitudes considered here (Sec.~\ref{sec:structure}), but they change the running. Figure~\ref{fig:lammap} shows the consistency scale in the $(\lambda_2,\lambda_h)$ plane for NO5, NO6, IO1 and IO4, with all other parameters fixed at the benchmark values. Each panel is a grid of $61\times61$ parameter points. At $856$ of the $14\,884$ points the starting point of the evolution is already inconsistent.

Within each panel the LFV rates are identical, while the consistency scale ranges from $10^{6.2}$ to $10^{19}$~GeV for NO5, from $10^{6.3}$ to $10^{18.0}$~GeV for NO6, from $10^{6.6}$ to $10^{14.6}$~GeV for IO1 and from $10^{6.5}$ to $10^{16.9}$~GeV for IO4. Table~\ref{tab:pair} gives two variants of NO5, labelled NO5a and NO5b, that differ from it only in $\lambda_2$ and $\lambda_h$. All masses, mixings, Yukawa couplings and low-energy observables are the same, and the input to HiggsTools does not contain these two couplings. At NO5a the scale stays at $10^{19}$~GeV also if all four quartics are shifted together by $\pm1\delta$.

\begin{table}[!htb]
\centering\footnotesize\setlength{\tabcolsep}{4pt}
\caption{Variants of NO5 that differ only in $\lambda_2$ and $\lambda_h$, so that the LFV rates and neutrino masses are the same. The last three columns are as in Table~\ref{tab:bpnu}, with the shifts evaluated only for $\Lambda_{\rm c}\ge10^{12}$~GeV.}\label{tab:pair}
\begin{tabular}{lrrrrr}
\toprule
 & $\lambda_2$ & $\lambda_h$ & $\Lambda_{\rm c}$ & $\pm1\delta$ & $\pm2\delta$\\
\midrule
NO5a & $0.06$ & $0.12$ & $19$ & $19$ & $5.4$\\
NO5 & $0.223$ & $0.122$ & $17.8$ & $17.4$ & $5.5$\\
NO5b & $1.2$ & $0.8$ & $6.2$ & & \\
\bottomrule
\end{tabular}
\end{table}

A scale of at least $10^{12}$~GeV requires small self-couplings, $\lambda_2\lesssim0.5$--$0.6$ and $\lambda_h\lesssim0.35$ in these four panels. Outside this region the scale falls quickly, as expected from a Landau pole at $\ln(Q_{\rm pole}/Q_0)=16\pi^2/(a\lambda)$. Fits for $\lambda_2$ or $\lambda_h$ above $0.6$ give $a=11$--$14$ and $18$--$20$, close to the coefficients $12$ and $20$ of $\lambda_2^2$ in $\beta_2$ and of $\lambda_h^2$ in $\beta_h$ (App.~\ref{app:rge}).

\begin{figure*}[!t]
\centering\includegraphics[width=\textwidth]{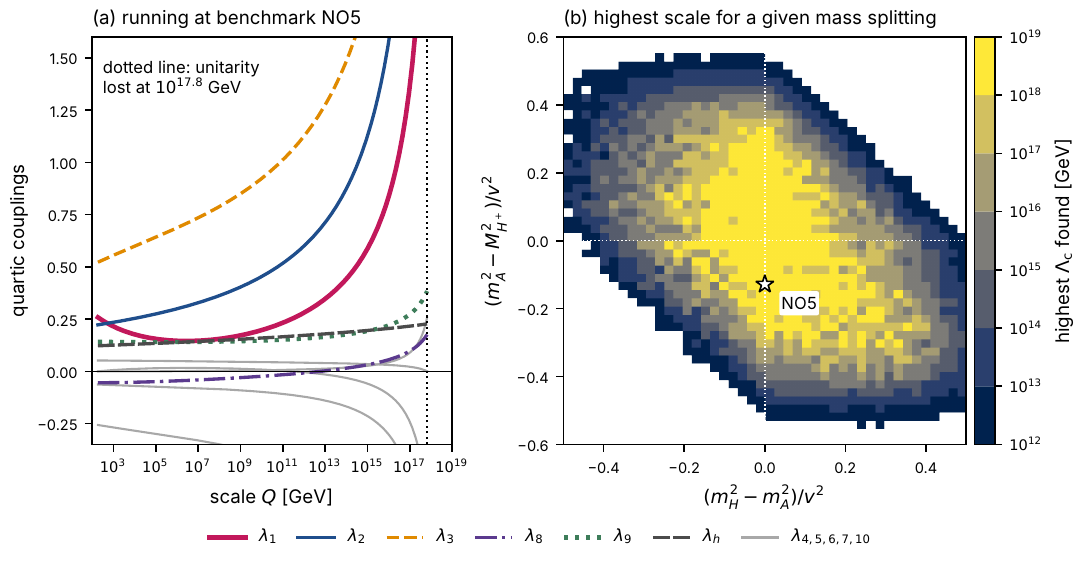}
\caption{(a) One-loop running of the quartics at NO5 for the limiting boundary choice (tree-level matching, $y_t\times0.98$). (b) Highest consistency scale found among the reported parameter points for given mass splittings, in units of $v^2$. $M_{H^+}^2$ is the doublet entry of the charged mass matrix, Eq.~\eqref{eq:charged}.}\label{fig:split}
\end{figure*}

\paragraph{Running of the quartics.} Figure~\ref{fig:split}a shows the running at NO5 for the boundary choice that sets $\Lambda_{\rm c}$. The coupling $\lambda_1$ starts at $0.26$, falls to $0.145$ near $10^{6.5}$~GeV and then rises. The potential is therefore closest to the loss of boundedness along $H_1$ at intermediate scales. At high scales $\lambda_1$, $\lambda_2$ and $\lambda_3$ grow together, and tree-level unitarity is lost at $10^{17.8}$~GeV, where they reach $2.7$, $5.4$ and $6.2$.

\paragraph{Mass splittings.} The splittings within the second doublet are set by quartics, $m_H^2-m_A^2\simeq\lambda_5v^2$ and $m_A^2-M_{H^+}^2=(\lambda_4-\lambda_5)v^2/2$, so a high consistency scale limits them. Figure~\ref{fig:split}b shows the highest scale found for each pair of splittings. The largest $|m_A^2-M_{H^+}^2|$ in the sample is $0.55\,v^2$ for $\Lambda_{\rm c}\ge10^{12}$~GeV and falls to $0.39\,v^2$ and $0.33\,v^2$ for $\Lambda_{\rm c}\ge10^{16}$ and $10^{18}$~GeV. For masses near $300$~GeV the last value corresponds to a splitting of $33$~GeV. The largest $|m_H^2-m_A^2|$ falls from $0.50\,v^2$ to $0.36\,v^2$ between $10^{12}$ and $10^{18}$~GeV. These are the largest values found in the sample, not strict bounds. At a given scale the allowed mass difference decreases as the inverse of the mass, so heavier scalars must be closer to degenerate.

\subsection{Comparison with SPheno}\label{sec:native}
We compared the LFV rates with an independent calculation in SARAH~4.15.4~\cite{Staub:2013tta}, SPheno~4.0.5~\cite{Porod:2003um,Porod:2011nf} and FlavorKit~\cite{Porod:2014xia}. The comparison uses $100$ reported parameter points: the ten benchmark points, $30$ random points within the projected MEG~II sensitivity and $60$ random points above the projected Mu2e limit but outside the reach of MEG~II. $\Br(\mu\to e\gamma)$ agrees to $4\%$ at the points within MEG~II reach and at all benchmark points. At the $60$ Mu2e points the median ratio is $1.00$. Individual ratios lie between $0.74$ and $1.5$, because the small rates there result from cancellations that depend on the scalar masses. SPheno computes these masses at one loop, whereas we use the tree-level relations.

\paragraph{Three relative signs.} The rates of $\mu\to3e$ and of conversion cannot be compared directly. The code that SARAH~4.15.4 generates for this model has three signs opposite to ours. The first is that of the photon monopole of the charged scalars relative to the dipole and to the monopole of the neutral scalars. The second is that of the $Z$ penguin relative to the photon penguin. The third is that of the one-loop Higgs penguins relative to the tree-level scalar exchange. In addition, FlavorKit uses $\alpha(m_Z)$ in the photon terms and describes each nucleus by one effective charge and form factor~\cite{Kuno:1999jp,Arganda:2007jw}. We therefore evaluated our amplitudes with the first two signs, this coupling and this nuclear description. The Higgs penguins are too small to affect the comparison.

The two calculations then agree. At the points within MEG~II reach and at nine of the benchmark points the differences are at most $4\%$ for $\mu\to3e$ and for conversion in aluminium. At the $60$ Mu2e points the median ratio of SPheno to our calculation is $1.01$ for $\mu\to3e$ and $1.00$ for conversion, and the conversion rate agrees to $5\%$ at $54$ of them. The largest differences are $16\%$ among these points and $18\%$ at NO4.

Appendix~\ref{app:conv} derives the relative sign of the photon dipole and monopole and gives the size of each term at three benchmark points. Two numerical checks support our first two signs. First, the charge-radius form factor extracted from the explicit one-loop vertex reproduces our monopoles for neutral, doublet and singlet scalars to $10^{-3}$ at two parameter points, with the same relative sign, and the loop functions are those of Refs.~\cite{Hisano:1995cp,Toma:2013zsa}. Second, we applied our loop functions to a scalar leptoquark coupled to left-handed charged leptons and up-type quarks, for which the photon and $Z$ penguins are published~\cite{Bigaran:2022flavour}. They reproduce the relative sign of the photon and $Z$ penguins, as well as that of the photon emission from the fermion and from the scalar in the loop.

The third sign was tested separately. We evaluated the vertex routine generated by SARAH with our own loop integrals at the $100$ points. For the terms that it contains, it gives the same induced couplings of $H$ as our calculation to better than $10^{-8}$, with the opposite sign. It omits the charged-scalar diagram, which is proportional to the external lepton mass. We checked this diagram in two other ways: against the derivative of the charged mass matrix with respect to the neutral background fields, and against an explicit evaluation with on-shell external leptons. With our sign the logarithms cancel the running of the texture zeros, whereas the opposite sign doubles the scale dependence. We therefore keep all three signs.

\paragraph{Effect on the results.} The sign of the Higgs penguins has no visible effect. The other two matter most where the dipole and the penguins nearly cancel. At the points within the projected MEG~II sensitivity, reversing the monopole of the charged scalars would raise the conversion rate in gold by a median factor of $146$. The rate that FlavorKit gives for aluminium without any adjustment lies above the projected Mu2e limit at all $30$ of these points, whereas in our calculation only $15$ of the $1744$ points within MEG~II reach do. Whether Mu2e can test the points within MEG~II reach therefore depends on this sign. The effect on $\Br(\mu\to3e)$ is smaller, with factors between $0.75$ and $2.3$ over the whole sample.

The points above the projected Mu2e limit are much less affected. Reversing the monopole of the charged scalars changes their rate in gold by $4$--$12\%$ for $90\%$ of them. Reversing the sign of the $Z$ penguin would increase their conversion rate in aluminium by a median of $22\%$ and by at most a factor of $2.4$, so all $3039$ would remain above the limit. Even with the signs and the nuclear input of FlavorKit, $59$ of the $60$ points compared stay above it. The nuclear input alone would multiply the rate in gold by $0.67$ at these points, but by a median factor of $4.7$ at the points within MEG~II reach, where the amplitudes cancel. For either sign all reported points remain below the SINDRUM~II limit.

\paragraph{$\tau\to e\gamma$.} This decay cannot be tested in the same way, since FlavorKit does not contain the two-loop Barr--Zee diagrams. At the points within the reach of Belle~II these diagrams give almost the whole rate, and the one-loop terms alone would give less than $0.1\%$ of it. The predictions for $\tau\to\ell\gamma$ therefore rest on the checks described in Sec.~\ref{sec:constraints}.

\subsection{Tests with limited reach}\label{sec:further}
The recast of the slepton searches does not cover charged scalars above $500$~GeV (Sec.~\ref{sec:higgs}). At $149\,464$ of the reported parameter points at least one charged scalar lies above this mass and has a leptonic branching ratio below $5\%$, so that this search does not test it. Among them are $607$ of the $1744$ points within the projected MEG~II sensitivity and $2255$ of the $3039$ points above the projected Mu2e limit. None of the $42$ points that combine the MEG~II sensitivity with a scale of $10^{19}$~GeV has such a state. The muon $g-2$ contributes $0.36$--$0.38$ to $\chi^2_{\rm acc}$ at every reported point and has no influence on the selection.

\section{Conclusion}\label{sec:concl}
For the Zee texture of Ref.~\cite{HerreroGarcia:2017xdq}, a branching ratio $\Br(\mu\to e\gamma)$ within the projected MEG~II sensitivity is compatible with perturbativity, tree-level unitarity and boundedness from below up to $10^{19}$~GeV at one loop. We find $15$ normal-ordering and $27$ inverted-ordering parameter points satisfying these conditions for all eighteen choices of matching prescription and inputs. Five normal-ordering points also satisfy $\sum m_\nu<0.0642$~eV. Inverted ordering requires $\sum m_\nu\gtrsim0.098$~eV and is in tension with the DESI and CMB bound in $\Lambda$CDM. It is also disfavoured by the present oscillation data. The scan optimises the quartics at fixed spectrum, so these counts depend on the sampling and optimisation procedure.

The sensitivity to matching is largest for $\lambda_1$. A negative shift lowers its minimum at intermediate scales, where the top Yukawa contribution can destabilise the potential. Under every individual $\pm1\delta$ shift, $41$ of the $42$ points retain $\Lambda_{\rm c}>10^{17.6}$~GeV and seven still reach $10^{19}$~GeV. Lowering $\lambda_1$ by twice its one-loop matching correction brings all $42$ below $10^{12}$~GeV. In the top-Yukawa approximation, including two-loop running at fixed one-loop matching never lowers the scale in our sample. A quantitative estimate of the matching uncertainty would require the two-loop threshold corrections.

The charged-scalar amplitude proportional to $(f^\dagger f)_{e\mu}$ accounts for $\Br(\mu\to e\gamma)$ to within $2\%$ throughout the MEG~II region. A dipole estimate would put all $1744$ points in this region within reach of Mu2e. In the full calculation destructive interference with the non-dipole photon amplitude reduces the overlap to $15$ points. This cancellation depends on the relative sign derived in App.~\ref{app:conv}, which agrees with published results but differs from that in the code generated by SARAH for this model (Sec.~\ref{sec:native}). The largest conversion rates arise instead from neutral-scalar loops at large $|Y_2^{e\tau}|$, particularly for inverted ordering. The same coupling enhances $\tau\to e\gamma$, although the predicted Belle~II reach depends strongly on the two-loop $H^\pm W^\mp\gamma$ diagrams, whose off-diagonal entries have not been checked independently (Table~\ref{tab:belle}).

These conclusions apply to texture zeros imposed at the matching scale, which the running does not preserve. We test the electroweak vacuum at tree level at the input scale only. The refits of Sec.~\ref{sec:matchsens} probe the sensitivity to rescalings of the leading neutrino-mass terms. Rescalings of up to $10\%$ change the rates of $\mu\to e\gamma$ and conversion at the points within experimental reach by less than a factor of two, and $\log_{10}\Lambda_{\rm c}$ by at most $0.003$. The refits leave open the effect of higher-order contributions with a different flavour structure.

The variants NO5a and NO5b of the benchmark point NO5 illustrate the ambiguity in inferring $\Lambda_{\rm c}$ from LFV. They have identical scalar masses, mixings and Yukawa couplings. Changing only $(\lambda_2,\lambda_h)$ from $(0.06,0.12)$ to $(1.2,0.8)$ lowers $\Lambda_{\rm c}$ from at least $10^{19}$~GeV to $10^{6.2}$~GeV while leaving all LFV rates unchanged at the order considered. Even a measurement of the scalar spectrum in addition to the LFV rates would leave these two quartics undetermined.

\begin{dataavailability}The table of the reported parameter points and the results of the comparison with SPheno are publicly available on Zenodo~\cite{Alida:2026zenodo}. The code used in this work is publicly available on GitHub at \url{https://github.com/aalida0/zee-rg-scan} and archived on Zenodo~\cite{Alida:2026code}.\end{dataavailability}

\begin{acknowledgements}The work of A.~Alida is funded by the National Center for Scientific and Technical Research (CNRST) under the PhD-Associate Scholarship (PASS). We acknowledge the use of Claude (Anthropic) for grammar and language editing. The authors are responsible for all scientific content.\end{acknowledgements}

\appendix
\section{One-loop \texorpdfstring{$\beta$}{beta} functions of the quartics in the top-Yukawa approximation}\label{app:rge}
The equations below are used in the optimisation of the scan (Sec.~\ref{sec:stagec}) and in the tests of Sec.~\ref{sec:higherorders}. The reported consistency scales use the complete one-loop system of Sec.~\ref{sec:rge}, obtained from the same general formulae~\cite{Machacek:1983tz,Machacek:1983fi,Machacek:1984zw}.
With $t=\ln Q$, $Q$ the renormalisation scale, $16\pi^2\,d\lambda_i/dt=\beta_i$, real couplings, the potential of Eq.~\eqref{eq:V}, $g_1$ the hypercharge coupling (no GUT normalisation) and the top quark coupled to $H_1$ with $y_t$ and to $H_2$ with $\rho_t$ in the Higgs basis,
\begin{align}
\beta_{1}&=12\lambda_1^2 +4\lambda_3^2 +4\lambda_3\lambda_4 +2\lambda_4^2 +2\lambda_5^2 +24\lambda_6^2\nonumber\\
&\quad +2\lambda_8^2 +12y_t^2\lambda_1 +12y_t\rho_t\lambda_6 -3g_1^2\lambda_1 -9g_2^2\lambda_1\nonumber\\
&\quad -12y_t^4 +\tfrac{3}{4}g_1^4 +\tfrac{3}{2}g_1^2g_2^2 +\tfrac{9}{4}g_2^4\\
\beta_{2}&=12\lambda_2^2 +4\lambda_3^2 +4\lambda_3\lambda_4 +2\lambda_4^2 +2\lambda_5^2 +24\lambda_7^2\nonumber\\
&\quad +2\lambda_9^2 +12y_t\rho_t\lambda_7 +12\rho_t^2\lambda_2 -3g_1^2\lambda_2 -9g_2^2\lambda_2\nonumber\\
&\quad -12\rho_t^4 +\tfrac{3}{4}g_1^4 +\tfrac{3}{2}g_1^2g_2^2 +\tfrac{9}{4}g_2^4\\
\beta_{3}&=6\lambda_1\lambda_3 +2\lambda_1\lambda_4 +6\lambda_2\lambda_3 +2\lambda_2\lambda_4 +4\lambda_3^2 +2\lambda_4^2\nonumber\\
&\quad +2\lambda_5^2 +4\lambda_6^2 +16\lambda_6\lambda_7 +4\lambda_7^2 +2\lambda_8\lambda_9\nonumber\\
&\quad +6y_t^2\lambda_3 +6y_t\rho_t\lambda_6 +6y_t\rho_t\lambda_7 +6\rho_t^2\lambda_3\nonumber\\
&\quad -3g_1^2\lambda_3 -9g_2^2\lambda_3 -12y_t^2\rho_t^2 +\tfrac{3}{4}g_1^4\nonumber\\
&\quad -\tfrac{3}{2}g_1^2g_2^2 +\tfrac{9}{4}g_2^4\\
\beta_{4}&=2\lambda_1\lambda_4 +2\lambda_2\lambda_4 +8\lambda_3\lambda_4 +4\lambda_4^2 +8\lambda_5^2 +10\lambda_6^2\nonumber\\
&\quad +4\lambda_6\lambda_7 +10\lambda_7^2 +2\lambda_{10}^2 +6y_t^2\lambda_4 +6y_t\rho_t\lambda_6\nonumber\\
&\quad +6y_t\rho_t\lambda_7 +6\rho_t^2\lambda_4 -3g_1^2\lambda_4 -9g_2^2\lambda_4\nonumber\\
&\quad -12y_t^2\rho_t^2 +3g_1^2g_2^2\\
\beta_{5}&=2\lambda_1\lambda_5 +2\lambda_2\lambda_5 +8\lambda_3\lambda_5 +12\lambda_4\lambda_5 +10\lambda_6^2\nonumber\\
&\quad +4\lambda_6\lambda_7 +10\lambda_7^2 +2\lambda_{10}^2 +6y_t^2\lambda_5 +6y_t\rho_t\lambda_6\nonumber\\
&\quad +6y_t\rho_t\lambda_7 +6\rho_t^2\lambda_5 -3g_1^2\lambda_5 -9g_2^2\lambda_5\nonumber\\
&\quad -12y_t^2\rho_t^2\\
\beta_{6}&=12\lambda_1\lambda_6 +6\lambda_3\lambda_6 +6\lambda_3\lambda_7 +8\lambda_4\lambda_6 +4\lambda_4\lambda_7\nonumber\\
&\quad +10\lambda_5\lambda_6 +2\lambda_5\lambda_7 +2\lambda_8\lambda_{10} +9y_t^2\lambda_6 +3y_t\rho_t\lambda_1\nonumber\\
&\quad +3y_t\rho_t\lambda_3 +3y_t\rho_t\lambda_4 +3y_t\rho_t\lambda_5 +3\rho_t^2\lambda_6\nonumber\\
&\quad -3g_1^2\lambda_6 -9g_2^2\lambda_6 -12y_t^3\rho_t\\
\beta_{7}&=12\lambda_2\lambda_7 +6\lambda_3\lambda_6 +6\lambda_3\lambda_7 +4\lambda_4\lambda_6 +8\lambda_4\lambda_7\nonumber\\
&\quad +2\lambda_5\lambda_6 +10\lambda_5\lambda_7 +2\lambda_9\lambda_{10} +3y_t^2\lambda_7 +3y_t\rho_t\lambda_2\nonumber\\
&\quad +3y_t\rho_t\lambda_3 +3y_t\rho_t\lambda_4 +3y_t\rho_t\lambda_5 +9\rho_t^2\lambda_7\nonumber\\
&\quad -3g_1^2\lambda_7 -9g_2^2\lambda_7 -12y_t\rho_t^3\\
\beta_{8}&=6\lambda_1\lambda_8 +4\lambda_3\lambda_9 +2\lambda_4\lambda_9 +12\lambda_6\lambda_{10} +4\lambda_8^2\nonumber\\
&\quad +8\lambda_8\lambda_h +4\lambda_{10}^2 +6y_t^2\lambda_8 +6y_t\rho_t\lambda_{10} -\tfrac{15}{2}g_1^2\lambda_8\nonumber\\
&\quad -\tfrac{9}{2}g_2^2\lambda_8 +3g_1^4\\
\beta_{9}&=6\lambda_2\lambda_9 +4\lambda_3\lambda_8 +2\lambda_4\lambda_8 +12\lambda_7\lambda_{10} +4\lambda_9^2\nonumber\\
&\quad +8\lambda_9\lambda_h +4\lambda_{10}^2 +6y_t\rho_t\lambda_{10} +6\rho_t^2\lambda_9 -\tfrac{15}{2}g_1^2\lambda_9\nonumber\\
&\quad -\tfrac{9}{2}g_2^2\lambda_9 +3g_1^4\\
\beta_{10}&=2\lambda_3\lambda_{10} +4\lambda_4\lambda_{10} +6\lambda_5\lambda_{10} +6\lambda_6\lambda_8 +6\lambda_7\lambda_9\nonumber\\
&\quad +4\lambda_8\lambda_{10} +4\lambda_9\lambda_{10} +8\lambda_{10}\lambda_h +3y_t^2\lambda_{10} +3y_t\rho_t\lambda_8\nonumber\\
&\quad +3y_t\rho_t\lambda_9 +3\rho_t^2\lambda_{10} -\tfrac{15}{2}g_1^2\lambda_{10} -\tfrac{9}{2}g_2^2\lambda_{10}\\
\beta_{h}&=2\lambda_8^2 +2\lambda_9^2 +4\lambda_{10}^2 +20\lambda_h^2 -12g_1^2\lambda_h +6g_1^4
\end{align}
The expressions printed here retain the top-quark Yukawa couplings $y_t$ and $\rho_t$ and set all other Yukawa couplings to zero. We compared them with the one-loop results of PyR@TE~3~\cite{Sartore:2020gou}, generated directly for a model with the Standard-Model gauge group, the two Higgs doublets and the charged singlet $h^+$ with the potential of Eq.~\eqref{eq:V}, and with only the third-generation quark doublet and $t_R$ as fermions. The comparison covers the eleven quartics, $y_t$, $\rho_t=r\,y_t$ and the three gauge couplings at $200$ random points (plus the limit $\rho_t\to0$); for the gauge couplings the one-loop contribution of the remaining Standard-Model fermions is added analytically. The largest relative difference is $6\times10^{-13}$, with the denominator floored at $10^{-3}$. This does not test the bottom-quark, charged-lepton and $f$ contributions of the full Yukawa system.

\section{Input parameters of the benchmark points}\label{app:bm}
Table~\ref{tab:bminputs} gives the $25$ parameters of Table~\ref{tab:pars} for the benchmark points of Table~\ref{tab:bpnew}. $M_{H^+}^2$ and $M_{33}^2$ are the diagonal entries of the charged mass matrix, Eq.~\eqref{eq:charged}, and the physical masses follow from them, $u$ and the quartics. $Y_2$ is the generic-basis matrix in the charged-lepton mass basis, in the index convention of Sec.~\ref{sec:model}, and not the Higgs-basis coupling $D$.

The other inputs are $m_e=0.51099895$~MeV, $m_\mu=0.1056583755$~GeV, $m_\tau=1.77693$~GeV~\cite{ParticleDataGroup:2026}, $v=246.21967$~GeV, $G_F=1.1663785\times10^{-5}$~GeV$^{-2}$, $\alpha=1/137.035999$ and $m_h=125.13$~GeV. For the Higgs branching ratios we use $\Gamma_h^{\rm SM}=4.07$~MeV, the SM width at $m_h=125$~GeV~\cite{LHCHiggsCrossSectionWorkingGroup:2013rie}.

\paragraph{Cancellations in the neutrino mass matrix.} The two terms in the bracket of Eq.~\eqref{eq:mnu} nearly cancel. At nine of the ten benchmark points the largest entry of $M_\nu$ is $240$ to $1230$ times smaller than the largest entry of either term, and at NO4 it is $8$ times smaller. The reason is that $\mathrm{Re}\,Y_2^{\tau\tau}$ lies close to $\sqrt2\,s_\beta m_\tau/v$, within $2.1\%$ at NO4 and within $0.3\%$ at the others, which suppresses the $\tau\tau$ entry of $D$.

The neutrino observables at fixed couplings are therefore sensitive to the inputs. For this reason the table gives $\mathrm{Re}\,Y_2^{\tau\tau}$ and $\tb$ with nine significant digits and all other parameters with seven. The printed values reproduce $\Delta m^2_{21}$ to about $10^{-4}$. A different $\tau$ mass changes the result much more. With $m_\tau=1.77686$~GeV and otherwise unchanged parameters, IO1 would have $\sin^2\theta_{12}=0.21$ instead of $0.30$, and $\Delta m^2_{21}$ of IO4 would double. The couplings must then be determined again from Eq.~\eqref{eq:mnu}.

\begin{table*}[!t]
\centering\scriptsize\setlength{\tabcolsep}{3pt}
\caption{Input parameters of the benchmark points of Table~\ref{tab:bpnew}, in the variables of Table~\ref{tab:pars}: lepton Yukawa couplings, scalar inputs that fix the tree-level spectrum, and the six quartics that can vary at fixed spectrum.}\label{tab:bminputs}
\begin{tabular}{lrrrr}
\toprule
 & IO1 & IO2 & IO3 & IO4 \\
\midrule
$f_{e\tau}$ & $0.009124199$ & $0.01227588$ & $0.007355628$ & $0.002759452$ \\
$f_{\mu\tau}$ & $0.003478$ & $0.005745565$ & $0.002286527$ & $0.0002037576$ \\
$Y_2^{e\tau}$ & $1.734203\times10^{-5}$ & $4.742041\times10^{-5}$ & $0.002807907$ & $0.08156854$ \\
$\mathrm{Re}\,Y_2^{\tau\tau}$ & $0.00328102907$ & $0.00110471936$ & $0.0018182824$ & $0.00131985674$ \\
$\mathrm{Im}\,Y_2^{\tau\tau}$ & $-1.859589\times10^{-6}$ & $-2.479918\times10^{-8}$ & $-4.553385\times10^{-6}$ & $-9.310488\times10^{-7}$ \\
$\mathrm{Re}\,Y_2^{\tau\mu}$ & $-3.88131\times10^{-6}$ & $-1.251653\times10^{-6}$ & $5.158704\times10^{-6}$ & $2.764188\times10^{-8}$ \\
$\mathrm{Im}\,Y_2^{\tau\mu}$ & $3.935935\times10^{-6}$ & $3.333737\times10^{-7}$ & $3.586451\times10^{-6}$ & $-1.085042\times10^{-6}$ \\
$\mathrm{Re}\,Y_2^{\tau e}$ & $2.304132\times10^{-6}$ & $1.486964\times10^{-6}$ & $-3.243379\times10^{-6}$ & $2.770587\times10^{-7}$ \\
$\mathrm{Im}\,Y_2^{\tau e}$ & $-4.645128\times10^{-6}$ & $-5.789479\times10^{-7}$ & $-9.516321\times10^{-7}$ & $2.084594\times10^{-7}$ \\
$\mathrm{Re}\,Y_2^{\mu\tau}$ & $5.930364\times10^{-5}$ & $2.873614\times10^{-5}$ & $-6.957457\times10^{-5}$ & $-0.005390734$ \\
$\mathrm{Im}\,Y_2^{\mu\tau}$ & $0.0001013872$ & $-8.407941\times10^{-6}$ & $7.370448\times10^{-5}$ & $-4.302677\times10^{-5}$ \\
\midrule
$\tb$ & $0.339015652$ & $0.108879433$ & $0.180533029$ & $0.130361941$ \\
$M_{H^+}$ [GeV] & $609.6943$ & $140.0351$ & $481.5351$ & $494.7698$ \\
$M_{33}$ [GeV] & $221.2362$ & $333.2762$ & $400.229$ & $285.1244$ \\
$u$ & $0.02272261$ & $0.0619069$ & $0.02677771$ & $0.4599687$ \\
$\lambda_3$ & $-0.1037962$ & $0.3604336$ & $-0.1659757$ & $-0.01379121$ \\
$\lambda_4$ & $0.8289989$ & $0.1422176$ & $0.9719442$ & $0.4985604$ \\
$\lambda_5$ & $-0.02892469$ & $0.01183103$ & $-3.118816\times10^{-5}$ & $-0.1199761$ \\
$\lambda_6$ & $-0.07726047$ & $4.722097\times10^{-6}$ & $-4.929752\times10^{-6}$ & $-1.529587\times10^{-5}$ \\
\midrule
$\lambda_2$ & $0.09781241$ & $0.03279492$ & $0.2306449$ & $0.2753644$ \\
$\lambda_7$ & $0.07944283$ & $-0.04899088$ & $0.01793754$ & $-0.04168496$ \\
$\lambda_8$ & $0.06305561$ & $0.2036052$ & $0.1423195$ & $0.5223514$ \\
$\lambda_9$ & $0.3951816$ & $0.06545751$ & $0.04270972$ & $-0.1062204$ \\
$\lambda_{10}$ & $0.07137315$ & $0.006734161$ & $0.008704253$ & $-0.08925221$ \\
$\lambda_h$ & $0.05597568$ & $0.1049565$ & $0.3653694$ & $0.1304563$ \\
\bottomrule
\end{tabular}
\vspace{1em}

\begin{tabular}{lrrrrrr}
\toprule
 & NO1 & NO2 & NO3 & NO4 & NO5 & NO6 \\
\midrule
$f_{e\tau}$ & $0.006382055$ & $0.004073955$ & $0.001729257$ & $5.317192\times10^{-6}$ & $0.002356191$ & $0.001647992$ \\
$f_{\mu\tau}$ & $0.01172016$ & $0.00644488$ & $0.01317528$ & $2.508045\times10^{-5}$ & $0.002760823$ & $0.002779455$ \\
$Y_2^{e\tau}$ & $0.0001324362$ & $-6.422334\times10^{-6}$ & $-9.022097\times10^{-7}$ & $0.0389896$ & $4.080304\times10^{-5}$ & $-0.001182266$ \\
$\mathrm{Re}\,Y_2^{\tau\tau}$ & $0.00174384499$ & $0.00122894957$ & $0.00122200455$ & $0.00104663306$ & $0.00120534998$ & $0.00136071408$ \\
$\mathrm{Im}\,Y_2^{\tau\tau}$ & $2.765539\times10^{-6}$ & $6.111039\times10^{-7}$ & $1.478835\times10^{-6}$ & $8.294004\times10^{-5}$ & $-5.167753\times10^{-7}$ & $1.858832\times10^{-6}$ \\
$\mathrm{Re}\,Y_2^{\tau\mu}$ & $-2.159742\times10^{-6}$ & $-3.869076\times10^{-9}$ & $-6.551586\times10^{-7}$ & $-4.743342\times10^{-6}$ & $6.879245\times10^{-8}$ & $-2.756744\times10^{-6}$ \\
$\mathrm{Im}\,Y_2^{\tau\mu}$ & $4.201179\times10^{-7}$ & $1.755376\times10^{-6}$ & $-7.822602\times10^{-7}$ & $5.365834\times10^{-5}$ & $2.059003\times10^{-6}$ & $4.302328\times10^{-7}$ \\
$\mathrm{Re}\,Y_2^{\tau e}$ & $4.252269\times10^{-7}$ & $-9.670476\times10^{-8}$ & $4.832565\times10^{-7}$ & $-2.313966\times10^{-5}$ & $3.536281\times10^{-8}$ & $3.757295\times10^{-7}$ \\
$\mathrm{Im}\,Y_2^{\tau e}$ & $4.417777\times10^{-7}$ & $-6.608564\times10^{-7}$ & $4.438622\times10^{-7}$ & $-6.519113\times10^{-5}$ & $-2.75465\times10^{-7}$ & $-2.560361\times10^{-7}$ \\
$\mathrm{Re}\,Y_2^{\mu\tau}$ & $-1.20643\times10^{-5}$ & $-9.356134\times10^{-6}$ & $1.615655\times10^{-5}$ & $-8.737299\times10^{-6}$ & $2.369618\times10^{-5}$ & $8.55462\times10^{-6}$ \\
$\mathrm{Im}\,Y_2^{\mu\tau}$ & $2.686997\times10^{-5}$ & $2.103425\times10^{-5}$ & $8.38996\times10^{-6}$ & $-0.001100376$ & $3.002385\times10^{-5}$ & $3.703343\times10^{-5}$ \\
\midrule
$\tb$ & $0.173673919$ & $0.12152914$ & $0.12091573$ & $0.105357127$ & $0.118880408$ & $0.134562768$ \\
$M_{H^+}$ [GeV] & $634.342$ & $146.9712$ & $211.9063$ & $302.6391$ & $184.9456$ & $255.3477$ \\
$M_{33}$ [GeV] & $339.622$ & $204.3302$ & $272.4545$ & $348.8333$ & $111.8849$ & $103.7952$ \\
$u$ & $0.02353652$ & $0.06788503$ & $0.04170076$ & $0.4146033$ & $0.08951467$ & $0.09003759$ \\
$\lambda_3$ & $0.4137666$ & $-0.004123401$ & $0.5511916$ & $-0.1721978$ & $0.522203$ & $0.475497$ \\
$\lambda_4$ & $0.1555581$ & $0.4355962$ & $-0.2637752$ & $0.8443906$ & $-0.2565081$ & $0.08782147$ \\
$\lambda_5$ & $0.001795004$ & $-0.03132355$ & $-4.636326\times10^{-5}$ & $-4.382606\times10^{-5}$ & $-1.848872\times10^{-5}$ & $-1.443186\times10^{-5}$ \\
$\lambda_6$ & $2.448696\times10^{-5}$ & $2.722542\times10^{-6}$ & $-0.01455519$ & $4.748336\times10^{-5}$ & $0.0001978019$ & $-0.01788657$ \\
\midrule
$\lambda_2$ & $0.0255727$ & $0.05383864$ & $0.07804309$ & $0.2041624$ & $0.222542$ & $0.05145254$ \\
$\lambda_7$ & $0.05795173$ & $-0.03077718$ & $-0.03985373$ & $-0.02874026$ & $-0.0629421$ & $0.03918487$ \\
$\lambda_8$ & $0.4710029$ & $0.4537044$ & $0.3396246$ & $0.292363$ & $-0.05456684$ & $-0.08741701$ \\
$\lambda_9$ & $0.4755388$ & $0.01227441$ & $-0.09566284$ & $0.1217848$ & $0.141829$ & $0.2338376$ \\
$\lambda_{10}$ & $-0.01359287$ & $0.02047288$ & $-0.0970578$ & $0.05168541$ & $0.05218612$ & $-0.0073748$ \\
$\lambda_h$ & $0.07081183$ & $0.04600272$ & $0.1387495$ & $0.04942098$ & $0.1223899$ & $0.1669603$ \\
\bottomrule
\end{tabular}
\end{table*}

\section{Relative signs in the conversion amplitude}\label{app:conv}
The rate of $\mu$--$e$ conversion depends on the relative sign of the photon dipole and the photon monopole. This appendix derives it and gives the size of all terms at three benchmark points.

\paragraph{Amplitude.} For an off-shell photon with $q=p_\mu-p_e$ the one-loop vertex is
\begin{equation}
\begin{split}T={}&e\,\epsilon^*_\alpha\,\bar u_e\Big[m_\mu\,i\sigma^{\alpha\beta}q_\beta(A_LP_L+A_RP_R)\\&+q^2\gamma^\alpha(a_LP_L+a_RP_R)\Big]u_\mu,\end{split}
\label{eq:vertex}
\end{equation}
up to a term proportional to $q^\alpha$, which does not contribute because the electric current of the nucleus is conserved. The dipole part is that of Sec.~\ref{sec:clfv}. The overall sign corresponds to the coupling $eQ_f\bar f\gamma^\alpha fA_\alpha$, for which $\Delta a_\ell=m_\ell^2\,\mathrm{Re}(A_L+A_R)$. In the monopole term the factor $q^2$ cancels the photon propagator. With the $Z$ penguin, written as $(g/c_W)z_XZ_\alpha\,\bar e\gamma^\alpha P_X\mu$, this gives the contact interaction
\begin{equation}
\begin{gathered}\mathcal L=\sum_{X,f}V_X^f\,(\bar e\gamma^\alpha P_X\mu)(\bar f\gamma_\alpha f),\\ V_X^f=e^2Q_fa_X-4\sqrt2\,G_Fz_X\big(\tfrac12T_3^f-s_W^2Q_f\big),\end{gathered}
\end{equation}
where $X=L,R$ is the chirality of the electron and only the vector current of the quarks is kept.

\paragraph{Born limit.} Consider a muon at rest, a massless electron and a static nuclear charge, so that $q^0=0$ and $q^2=-m_\mu^2$. The nucleus selects $\alpha=0$. With $i\sigma^{0\beta}q_\beta=\slashed q\gamma^0$ for $q^0=0$, $\bar u_e\slashed p_e=0$ and $\gamma^0u_\mu=u_\mu$,
\begin{equation}
\begin{split}m_\mu\,\bar u_e\,i\sigma^{0\beta}q_\beta P_R\,u_\mu&=m_\mu^2\,\bar u_eP_Ru_\mu,\\ q^2\,\bar u_e\gamma^0P_Lu_\mu&=-m_\mu^2\,\bar u_eP_Ru_\mu.\end{split}
\end{equation}
The amplitude for a left-handed electron is therefore proportional to $A_R-a_L$, and that for a right-handed electron to $A_L-a_R$. The two terms interfere destructively if $A_R$ and $a_L$ have the same sign.

\paragraph{Charged scalars.} The photon couples to the scalar in the loop, with a massless neutrino. Both form factors follow from the same diagram with the denominator $(x+y)m_{h_k^+}^2-xy\,q^2$, where $x$ and $y$ are the Feynman parameters of the scalar lines. For the singlet couplings and heavy scalars,
\begin{equation}
\begin{split}A_R&=-\frac{(4f^\dagger f)_{e\mu}K_f}{16\pi^2}\int\!dx\,dy\,\frac{x(1-x-y)}{x+y}\\&=-\frac{(4f^\dagger f)_{e\mu}K_f}{16\pi^2}\,\frac1{12},\\ a_L&=-\frac{(4f^\dagger f)_{e\mu}K_f}{16\pi^2}\int\!dx\,dy\,\frac{xy}{x+y}\\&=-\frac{(4f^\dagger f)_{e\mu}K_f}{16\pi^2}\,\frac1{18},\end{split}
\label{eq:cancel}
\end{equation}
with $x,y\ge0$ and $x+y\le1$, and $K_f$ as in Sec.~\ref{sec:clfv}. For the doublet couplings, $A_L$ and $a_R$ contain $(D^\dagger D)_{e\mu}K_D$ instead, with the same factors. The two terms have the same sign, so the monopole cancels two thirds of the dipole in the Born limit, where the amplitude is proportional to $\tfrac1{12}-\tfrac1{18}=\tfrac1{36}$.

\paragraph{Neutral scalars.} Here the photon couples to the lepton in the loop. For $m_\nS\gg m_k$ the monopole is
\begin{equation}
a_L=-\frac{1}{16\pi^2}\sum_{\nS,k}\frac{\Lambda^\nS_{ek}\Lambda^{\nS*}_{\mu k}}{3m_\nS^2}\Big(\ln\frac{m_\nS^2}{m_k^2}-\frac43\Big),
\end{equation}
whereas the corresponding external-flip term of the dipole is $+\tfrac16\Lambda^\nS_{ek}\Lambda^{\nS*}_{\mu k}/(16\pi^2m_\nS^2)$. The signs are opposite, so the terms add up, and the monopole dominates because of the logarithm.

\paragraph{Overlap integrals.} In the nucleus the lepton wave functions are distorted, and we use the overlap integrals $\mathcal D$, $V^{(p,n)}$ and $S^{(p,n)}$ of Ref.~\cite{Kitano:2002mt}, in units of $m_\mu^{5/2}$. The conversion rate is $2G_F^2m_\mu^5(|T_L|^2+|T_R|^2)/\omega_{\rm capt}$, with
\begin{equation}
\begin{split}T_L={}&\frac{e\,A_R\mathcal D}{4\sqrt2\,G_F}-\frac{\sqrt2}{G_F}\Big[(2V_L^u+V_L^d)V^{(p)}\\&+(V_L^u+2V_L^d)V^{(n)}+S_L\big(S^{(p)}+S^{(n)}\big)\Big]\end{split}
\label{eq:TL}
\end{equation}
and $T_R$ with $L\leftrightarrow R$. Here $S_X$ is the coefficient of the scalar density from the Higgs penguins (Sec.~\ref{sec:clfv}). For light nuclei $\mathcal D\simeq8eV^{(p)}$, and the photon terms of Eq.~\eqref{eq:TL} reduce to $\sqrt2e^2V^{(p)}(A_R-a_L)/G_F$, as in the Born limit. For the integrals of aluminium $\mathcal D/(8eV^{(p)})=0.93$.

\begin{table}[!t]
\centering\footnotesize\setlength{\tabcolsep}{3pt}
\caption{Terms of the conversion amplitude in aluminium, in units of $10^{-10}$, for the electron chirality that dominates the rate. The monopoles are those of the photon.}\label{tab:amp}
\begin{tabular}{lrrr}
\toprule
 & IO1 ($T_L$) & NO5 ($T_L$) & IO4 ($T_R$)\\
\midrule
Dipole & $-2.28$ & $-1.84$ & $-0.99$\\
Neutral monopole & $-3.0\times10^{-6}$ & $-6.3\times10^{-7}$ & $-64.9$\\
Charged monopole & $1.63$ & $1.32$ & $-1.46$\\
$Z$ penguin & $0.004$ & $0.016$ & $8.18$\\
Higgs penguins & $-1.9\times10^{-5}$ & $1.5\times10^{-5}$ & $-3.6\times10^{-5}$\\\midrule
Rate & $3.1\times10^{-17}$ & $1.9\times10^{-17}$ & $2.7\times10^{-13}$\\
\bottomrule
\end{tabular}
\end{table}

\paragraph{Size of the terms.} Table~\ref{tab:amp} gives the real parts of the terms; the imaginary parts are below $1\%$ of the largest term. IO1 and NO5 lie within the projected MEG~II sensitivity. At both the monopole of the charged scalars cancels $72\%$ of the dipole, and all other terms are small. With the opposite sign of the monopole the rate of IO1 would be larger by a factor of $38$. At IO4 the monopole of the neutral scalars dominates, and the relative sign of the dipole and the charged-scalar monopole matters little.

\bibliographystyle{unsrtnat_doi}
{\small\bibliography{refs}}

\begin{thebibliography}{105}
\providecommand{\natexlab}[1]{#1}
\providecommand{\url}[1]{\texttt{#1}}
\expandafter\ifx\csname urlstyle\endcsname\relax
  \providecommand{\doi}[1]{doi: #1}\else
  \providecommand{\doi}{doi: \begingroup \urlstyle{rm}\Url}\fi

\bibitem[{ATLAS Collaboration}(2012)]{ATLAS:2012yve}
{ATLAS Collaboration}.
\newblock Observation of a new particle in the search for the {Standard Model}
  {Higgs} boson with the {ATLAS} detector at the {LHC}.
\newblock \emph{Phys. Lett. B}, 716:\penalty0 1, 2012.
\newblock \doi{10.1016/j.physletb.2012.08.020}.
\newblock \eprint{1207.7214}.

\bibitem[{CMS Collaboration}(2012)]{CMS:2012qbp}
{CMS Collaboration}.
\newblock Observation of a new boson at a mass of 125 {GeV} with the {CMS}
  experiment at the {LHC}.
\newblock \emph{Phys. Lett. B}, 716:\penalty0 30, 2012.
\newblock \doi{10.1016/j.physletb.2012.08.021}.
\newblock \eprint{1207.7235}.

\bibitem[Zee(1980)]{Zee:1980ai}
A.~Zee.
\newblock A theory of lepton number violation, neutrino {Majorana} mass, and
  oscillation.
\newblock \emph{Phys. Lett. B}, 93:\penalty0 389, 1980.
\newblock \doi{10.1016/0370-2693(80)90349-4}.
\newblock [Erratum: Phys. Lett. B 95, 461 (1980)].

\bibitem[Wolfenstein(1980)]{Wolfenstein:1980sf}
L.~Wolfenstein.
\newblock A theoretical pattern for neutrino oscillations.
\newblock \emph{Nucl. Phys. B}, 175:\penalty0 93, 1980.
\newblock \doi{10.1016/0550-3213(80)90004-8}.

\bibitem[He(2004)]{He:2003ih}
X.-G. He.
\newblock Is the {Zee} model neutrino mass matrix ruled out?
\newblock \emph{Eur. Phys. J. C}, 34:\penalty0 371, 2004.
\newblock \doi{10.1140/epjc/s2004-01669-8}.
\newblock \eprint{hep-ph/0307172}.

\bibitem[Herrero-Garc{\'\i}a et~al.(2017)Herrero-Garc{\'\i}a, Ohlsson, Riad,
  and Wir{\'e}n]{HerreroGarcia:2017xdq}
J.~Herrero-Garc{\'\i}a, T.~Ohlsson, S.~Riad, and J.~Wir{\'e}n.
\newblock Full parameter scan of the {Zee} model: exploring {Higgs} lepton
  flavor violation.
\newblock \emph{JHEP}, 04:\penalty0 130, 2017.
\newblock \doi{10.1007/JHEP04(2017)130}.
\newblock \eprint{1701.05345}.

\bibitem[Cai et~al.(2017)Cai, Herrero-Garc{\'\i}a, Schmidt, Vicente, and
  Volkas]{Cai:2017jrq}
Y.~Cai, J.~Herrero-Garc{\'\i}a, M.~A. Schmidt, A.~Vicente, and R.~R. Volkas.
\newblock From the trees to the forest: a review of radiative neutrino mass
  models.
\newblock \emph{Front. Phys.}, 5:\penalty0 63, 2017.
\newblock \doi{10.3389/fphy.2017.00063}.
\newblock \eprint{1706.08524}.

\bibitem[{MEG II Collaboration}(2025)]{MEGII:2025gzr}
{MEG II Collaboration}.
\newblock New limit on the $\mu^+\to e^+\gamma$ decay with the {MEG II}
  experiment.
\newblock \emph{Eur. Phys. J. C}, 85:\penalty0 1177, 2025.
\newblock \doi{10.1140/epjc/s10052-025-14906-3}.
\newblock \eprint{2504.15711}.
\newblock [Erratum: Eur. Phys. J. C 85, 1317 (2025)].

\bibitem[{MEG II Collaboration}(2024)]{MEGII:2023performance}
{MEG II Collaboration}.
\newblock Operation and performance of the {MEG II} detector.
\newblock \emph{Eur. Phys. J. C}, 84:\penalty0 190, 2024.
\newblock \doi{10.1140/epjc/s10052-024-12415-3}.
\newblock \eprint{2310.11902}.

\bibitem[Blondel et~al.(2013)]{Mu3e:2013proposal}
A.~Blondel et~al.
\newblock Research proposal for an experiment to search for the decay {$\mu\to
  eee$}, 2013.
\newblock \eprint{1301.6113}.

\bibitem[Cattaneo and Sch{\"o}ning(2019)]{Cattaneo:2019meg}
P.~W. Cattaneo and A.~Sch{\"o}ning.
\newblock {MEG II} and {Mu3e} status and plan.
\newblock \emph{EPJ Web Conf.}, 212:\penalty0 01004, 2019.
\newblock \doi{10.1051/epjconf/201921201004}.

\bibitem[Arndt et~al.(2021)]{Mu3e:2020gyw}
K.~Arndt et~al.
\newblock Technical design of the phase {I} {Mu3e} experiment.
\newblock \emph{Nucl. Instrum. Meth. A}, 1014:\penalty0 165679, 2021.
\newblock \doi{10.1016/j.nima.2021.165679}.
\newblock \eprint{2009.11690}.

\bibitem[Girotti(2026)]{Girotti:2026mu2e}
P.~Girotti.
\newblock Status of the {Mu2e} experiment at {Fermilab}, 2026.
\newblock \eprint{2612.04125}.
\newblock On behalf of the {Mu2e} collaboration.

\bibitem[Lee et~al.(2022)Lee, Middleton, and Seiya]{Mu2e:2022ggl}
M.~J. Lee, S.~Middleton, and Y.~Seiya.
\newblock Experimental searches for muon to electron conversion in a nucleus:
  {COMET}, {DeeMe}, and {Mu2e}, 2022.
\newblock \doi{10.2172/1861312}.
\newblock \eprint{2203.07089}.
\newblock Snowmass 21 contributed paper.

\bibitem[Krikler(2015)]{COMET:2015}
B.~E. Krikler.
\newblock An overview of the {COMET} experiment and its recent progress, 2015.
\newblock \eprint{1512.08564}.
\newblock On behalf of the {COMET} collaboration.

\bibitem[Uno et~al.(2021)]{Uno:2021lal}
K.~Uno et~al.
\newblock Search for lepton-flavor-violating tau-lepton decays to $\ell\gamma$
  at {Belle}.
\newblock \emph{JHEP}, 10:\penalty0 019, 2021.
\newblock \doi{10.1007/JHEP10(2021)019}.
\newblock \eprint{2103.12994}.

\bibitem[{BaBar Collaboration}(2010)]{BaBar:2009hkt}
{BaBar Collaboration}.
\newblock Searches for lepton flavor violation in the decays $\tau^\pm\to
  e^\pm\gamma$ and $\tau^\pm\to\mu^\pm\gamma$.
\newblock \emph{Phys. Rev. Lett.}, 104:\penalty0 021802, 2010.
\newblock \doi{10.1103/PhysRevLett.104.021802}.
\newblock \eprint{0908.2381}.

\bibitem[{Belle II Collaboration}(2024)]{BelleII:2024tau3mu}
{Belle II Collaboration}.
\newblock Search for lepton-flavor-violating $\tau^-\to\mu^-\mu^+\mu^-$ decays
  at {Belle II}.
\newblock \emph{JHEP}, 09:\penalty0 062, 2024.
\newblock \doi{10.1007/JHEP09(2024)062}.
\newblock \eprint{2405.07386}.

\bibitem[{CMS Collaboration}(2021)]{CMS:2021rsq}
{CMS Collaboration}.
\newblock Search for lepton-flavor violating decays of the {Higgs} boson in the
  $\mu\tau$ and $e\tau$ final states in proton-proton collisions at
  $\sqrt{s}=13$~{TeV}.
\newblock \emph{Phys. Rev. D}, 104:\penalty0 032013, 2021.
\newblock \doi{10.1103/PhysRevD.104.032013}.
\newblock \eprint{2105.03007}.

\bibitem[{ATLAS Collaboration}(2023)]{ATLAS:2023mvd}
{ATLAS Collaboration}.
\newblock Searches for lepton-flavour-violating decays of the {Higgs} boson
  into $e\tau$ and $\mu\tau$ in $\sqrt{s}=13$ {TeV} $pp$ collisions with the
  {ATLAS} detector.
\newblock \emph{JHEP}, 07:\penalty0 166, 2023.
\newblock \doi{10.1007/JHEP07(2023)166}.
\newblock \eprint{2302.05225}.

\bibitem[Calibbi and Signorelli(2018)]{Calibbi:2017uvl}
L.~Calibbi and G.~Signorelli.
\newblock Charged lepton flavour violation: An experimental and theoretical
  introduction.
\newblock \emph{Riv. Nuovo Cim.}, 41:\penalty0 71, 2018.
\newblock \doi{10.1393/ncr/i2018-10144-0}.
\newblock \eprint{1709.00294}.

\bibitem[Davidson et~al.(2022)Davidson, Echenard, et~al.]{Snowmass:2022clfv}
S.~Davidson, B.~Echenard, et~al.
\newblock Charged lepton flavor violation, 2022.
\newblock \eprint{2209.00142}.
\newblock Report of Topical Group {RF5}, Snowmass 2021.

\bibitem[{de Blas} et~al.(2025)]{EPPSU:2025}
J.~{de Blas} et~al.
\newblock \emph{Physics Briefing Book: Input for the 2026 update of the
  {European Strategy} for Particle Physics}, volume~8 of \emph{CERN Yellow
  Reports: Monographs}.
\newblock CERN, 2025.
\newblock \doi{10.23731/CYRM-2025-008}.
\newblock \eprint{2511.03883}.

\bibitem[He and Majee(2012)]{He:2011hs}
X.-G. He and S.~K. Majee.
\newblock Implications of recent data on neutrino mixing and lepton flavour
  violating decays for the {Zee} model.
\newblock \emph{JHEP}, 03:\penalty0 023, 2012.
\newblock \doi{10.1007/JHEP03(2012)023}.
\newblock \eprint{1111.2293}.

\bibitem[Babu and Julio(2014)]{Babu:2013pma}
K.~S. Babu and J.~Julio.
\newblock Predictive model of radiative neutrino masses.
\newblock \emph{Phys. Rev. D}, 89:\penalty0 053004, 2014.
\newblock \doi{10.1103/PhysRevD.89.053004}.
\newblock \eprint{1310.0303}.

\bibitem[Machado et~al.(2017)Machado, Monta{\~n}o, Pasquini, and
  Pleitez]{Machado:2017flo}
A.~C.~B. Machado, J.~Monta{\~n}o, P.~Pasquini, and V.~Pleitez.
\newblock Analytical solution for the {Zee} mechanism, 2017.
\newblock \eprint{1707.06977}.

\bibitem[Chen(2025)]{Chen:2025yuk}
C.-H. Chen.
\newblock Structure of leptonic {Yukawa} couplings in the {Zee} model, 2025.
\newblock \eprint{2508.18757}.

\bibitem[Herrero-Garc{\'\i}a et~al.(2026)Herrero-Garc{\'\i}a, Marciano, Racker,
  and Vatsyayan]{HerreroGarcia:2025ci}
J.~Herrero-Garc{\'\i}a, S.~Marciano, J.~Racker, and D.~Vatsyayan.
\newblock Generalised {Casas--Ibarra} parametrisation for {Majorana} neutrino
  masses.
\newblock \emph{Phys. Rev. D}, 113:\penalty0 035035, 2026.
\newblock \doi{10.1103/d38p-m3sj}.
\newblock \eprint{2510.18962}.

\bibitem[Barman et~al.(2022)Barman, Dcruz, and Thapa]{Barman:2021xeq}
R.~K. Barman, R.~Dcruz, and A.~Thapa.
\newblock Neutrino masses and magnetic moments of electron and muon in the
  {Zee} model.
\newblock \emph{JHEP}, 03:\penalty0 183, 2022.
\newblock \doi{10.1007/JHEP03(2022)183}.
\newblock \eprint{2112.04523}.

\bibitem[Chowdhury et~al.(2022)Chowdhury, Heeck, Thapa, and
  Saad]{Chowdhury:2022moc}
T.~A. Chowdhury, J.~Heeck, A.~Thapa, and S.~Saad.
\newblock {$W$} boson mass shift and muon magnetic moment in the {Zee} model.
\newblock \emph{Phys. Rev. D}, 106:\penalty0 035004, 2022.
\newblock \doi{10.1103/PhysRevD.106.035004}.
\newblock \eprint{2204.08390}.

\bibitem[Primulando et~al.(2023)Primulando, Julio, and
  Uttayarat]{Primulando:2022vig}
R.~Primulando, J.~Julio, and P.~Uttayarat.
\newblock Minimal {Zee} model for lepton $g-2$ and {$W$}-mass shifts.
\newblock \emph{Phys. Rev. D}, 107:\penalty0 055034, 2023.
\newblock \doi{10.1103/PhysRevD.107.055034}.
\newblock \eprint{2211.16021}.

\bibitem[Heeck and Thapa(2023)]{Heeck:2023soj}
J.~Heeck and A.~Thapa.
\newblock Zee-model predictions for lepton flavor violation.
\newblock \emph{Phys. Lett. B}, 841:\penalty0 137910, 2023.
\newblock \doi{10.1016/j.physletb.2023.137910}.
\newblock \eprint{2303.13383}.

\bibitem[Aliberti et~al.(2025)]{Aliberti:2025beg}
R.~Aliberti et~al.
\newblock The anomalous magnetic moment of the muon in the {S}tandard {M}odel:
  an update.
\newblock \emph{Phys. Rept.}, 1143:\penalty0 1, 2025.
\newblock \doi{10.1016/j.physrep.2025.08.002}.
\newblock \eprint{2505.21476}.

\bibitem[{CMS Collaboration}(2026)]{CMS:2024nhn}
{CMS Collaboration}.
\newblock High-precision measurement of the {$W$} boson mass with the {CMS}
  experiment.
\newblock \emph{Nature}, 652:\penalty0 321, 2026.
\newblock \doi{10.1038/s41586-026-10168-5}.
\newblock \eprint{2412.13872}.

\bibitem[Kanemura et~al.(2001)Kanemura, Kasai, Lin, Okada, Tseng, and
  Yuan]{Kanemura:2000bq}
S.~Kanemura, T.~Kasai, G.-L. Lin, Y.~Okada, J.-J. Tseng, and C.-P. Yuan.
\newblock Phenomenology of {Higgs} bosons in the {Zee} model.
\newblock \emph{Phys. Rev. D}, 64:\penalty0 053007, 2001.
\newblock \doi{10.1103/PhysRevD.64.053007}.
\newblock \eprint{hep-ph/0011357}.

\bibitem[Chao et~al.(2013)Chao, Zhang, and Zhang]{Chao:2012xt}
W.~Chao, J.-H. Zhang, and Y.~Zhang.
\newblock Vacuum stability and {Higgs} diphoton decay rate in the {Zee-Babu}
  model.
\newblock \emph{JHEP}, 06:\penalty0 039, 2013.
\newblock \doi{10.1007/JHEP06(2013)039}.
\newblock \eprint{1212.6272}.

\bibitem[Schmidt and Vandeleur(2026)]{Schmidt:2025run}
M.~A. Schmidt and J.~Vandeleur.
\newblock Running of neutrino mass parameters in the {Zee} model.
\newblock \emph{JHEP}, 06:\penalty0 006, 2026.
\newblock \doi{10.1007/JHEP06(2026)006}.
\newblock \eprint{2512.17235}.

\bibitem[Esteban et~al.(2026{\natexlab{a}})Esteban, Gonz{\'a}lez-Garc{\'\i}a,
  Maltoni, Mart{\'\i}nez-Soler, Pinheiro, and Schwetz]{Esteban:2026nufit7}
I.~Esteban, M.~C. Gonz{\'a}lez-Garc{\'\i}a, M.~Maltoni, I.~Mart{\'\i}nez-Soler,
  J.~P. Pinheiro, and T.~Schwetz.
\newblock {NuFit} 7.0: global analysis of three-flavor neutrino oscillations:
  robustness or fragility of the mass ordering determination,
  2026{\natexlab{a}}.
\newblock \eprint{2612.27390}.

\bibitem[Esteban et~al.(2026{\natexlab{b}})Esteban, Gonz{\'a}lez-Garc{\'\i}a,
  Maltoni, Mart{\'\i}nez-Soler, Pinheiro, and Schwetz]{NuFIT70}
I.~Esteban, M.~C. Gonz{\'a}lez-Garc{\'\i}a, M.~Maltoni, I.~Mart{\'\i}nez-Soler,
  J.~P. Pinheiro, and T.~Schwetz.
\newblock {NuFIT 7.0} (2026), three-flavour global analysis of neutrino
  oscillation data.
\newblock \url{http://www.nu-fit.org}, 2026{\natexlab{b}}.

\bibitem[{DESI Collaboration}(2025)]{DESI:2024vi}
{DESI Collaboration}.
\newblock {DESI} 2024 {VI}: Cosmological constraints from the measurements of
  baryon acoustic oscillations.
\newblock \emph{JCAP}, 02:\penalty0 021, 2025.
\newblock \doi{10.1088/1475-7516/2025/02/021}.
\newblock \eprint{2404.03002}.

\bibitem[Elbers et~al.(2025)]{Elbers:2025vlz}
W.~Elbers et~al.
\newblock Constraints on neutrino physics from {DESI} {DR2} {BAO} and {DR1}
  full shape.
\newblock \emph{Phys. Rev. D}, 112:\penalty0 083513, 2025.
\newblock \doi{10.1103/w9pk-xsk7}.
\newblock \eprint{2503.14744}.

\bibitem[Abdul~Karim et~al.(2025)]{DESI:2025zgx}
M.~Abdul~Karim et~al.
\newblock {DESI} {DR2} results {II}: Measurements of baryon acoustic
  oscillations and cosmological constraints.
\newblock \emph{Phys. Rev. D}, 112:\penalty0 083515, 2025.
\newblock \doi{10.1103/tr6y-kpc6}.
\newblock \eprint{2503.14738}.

\bibitem[Takahashi et~al.(2026)]{ParticleDataGroup:2026}
F.~Takahashi et~al.
\newblock {Review of Particle Physics}.
\newblock \emph{Int. J. Mod. Phys. A}, 41:\penalty0 2630011, 2026.
\newblock \doi{10.1142/S0217751X26300115}.

\bibitem[{Belle II Collaboration}(2026)]{BelleII:2026tmg}
{Belle II Collaboration}.
\newblock {Search for the lepton-flavor-violating decay $\tau^{\pm} \to
  \mu^{\pm} \gamma$ at Belle II}, 2026.
\newblock \eprint{2608.23009}.
\newblock $\mathrm{Br}<9.5\times10^{-8}$ at 90\% CL, 428 fb$^{-1}$.

\bibitem[{Belle~II Collaboration}(2025)]{BelleII:2025tau3l}
{Belle~II Collaboration}.
\newblock Search for the lepton-flavor-violating $\tau^-\to
  e^\mp\ell^\pm\ell^-$ decays at {Belle~II}.
\newblock \emph{JHEP}, 12:\penalty0 169, 2025.
\newblock \doi{10.1007/JHEP12(2025)169}.
\newblock \eprint{2507.18236}.

\bibitem[Bellgardt et~al.(1988)]{SINDRUM:1987nra}
U.~Bellgardt et~al.
\newblock Search for the decay $\mu^+\to e^+e^+e^-$.
\newblock \emph{Nucl. Phys. B}, 299:\penalty0 1--6, 1988.
\newblock \doi{10.1016/0550-3213(88)90462-2}.

\bibitem[Bertl et~al.(2006)]{SINDRUMII:2006dvw}
W.~Bertl et~al.
\newblock A search for $\mu$--$e$ conversion in muonic gold.
\newblock \emph{Eur. Phys. J. C}, 47:\penalty0 337--346, 2006.
\newblock \doi{10.1140/epjc/s2006-02582-x}.

\bibitem[Roussy et~al.(2023)]{Roussy:2022cmp}
T.~S. Roussy et~al.
\newblock {An improved bound on the electron's electric dipole moment}.
\newblock \emph{Science}, 381\penalty0 (6653):\penalty0 46, 2023.
\newblock \doi{10.1126/science.adg4084}.
\newblock \eprint{2212.11841}.

\bibitem[Fan et~al.(2023)Fan, Myers, Sukra, and Gabrielse]{Fan:2022eto}
X.~Fan, T.~G. Myers, B.~A.~D. Sukra, and G.~Gabrielse.
\newblock Measurement of the electron magnetic moment.
\newblock \emph{Phys. Rev. Lett.}, 130:\penalty0 071801, 2023.
\newblock \doi{10.1103/PhysRevLett.130.071801}.
\newblock \eprint{2209.13084}.

\bibitem[Parker et~al.(2018)Parker, Yu, Zhong, Estey, and
  M{\"u}ller]{Parker:2018vye}
R.~H. Parker, C.~Yu, W.~Zhong, B.~Estey, and H.~M{\"u}ller.
\newblock Measurement of the fine-structure constant as a test of the {Standard
  Model}.
\newblock \emph{Science}, 360:\penalty0 191, 2018.
\newblock \doi{10.1126/science.aap7706}.
\newblock \eprint{1812.04130}.

\bibitem[Morel et~al.(2020)Morel, Yao, Clad{\'e}, and
  Guellati-Kh{\'e}lifa]{Morel:2020dww}
L.~Morel, Z.~Yao, P.~Clad{\'e}, and S.~Guellati-Kh{\'e}lifa.
\newblock Determination of the fine-structure constant with an accuracy of 81
  parts per trillion.
\newblock \emph{Nature}, 588:\penalty0 61, 2020.
\newblock \doi{10.1038/s41586-020-2964-7}.

\bibitem[Aguillard et~al.(2025)]{Muong-2:2025xyk}
D.~P. Aguillard et~al.
\newblock Measurement of the positive muon anomalous magnetic moment to
  127~ppb.
\newblock \emph{Phys. Rev. Lett.}, 135:\penalty0 101802, 2025.
\newblock \doi{10.1103/7clf-sm2v}.
\newblock \eprint{2506.03069}.

\bibitem[Aghanim et~al.(2020)]{Planck:2018vyg}
N.~Aghanim et~al.
\newblock {Planck} 2018 results. {VI}. {Cosmological} parameters.
\newblock \emph{Astron. Astrophys.}, 641:\penalty0 A6, 2020.
\newblock \doi{10.1051/0004-6361/201833910}.
\newblock \eprint{1807.06209}.
\newblock [Erratum: Astron. Astrophys. 652, C4 (2021)].

\bibitem[{KATRIN Collaboration}(2025)]{KATRIN:2024cdt}
{KATRIN Collaboration}.
\newblock Direct neutrino-mass measurement based on 259 days of {KATRIN} data.
\newblock \emph{Science}, 388:\penalty0 180, 2025.
\newblock \doi{10.1126/science.adq9592}.
\newblock \eprint{2406.13516}.

\bibitem[Banerjee et~al.(2026)]{HFLAV:2024ctg}
S.~Banerjee et~al.
\newblock Averages of $b$-hadron, $c$-hadron, and $\tau$-lepton properties as
  of 2023.
\newblock \emph{Phys. Rev. D}, 113:\penalty0 012008, 2026.
\newblock \doi{10.1103/x87q-tld5}.
\newblock \eprint{2411.18639}.

\bibitem[Misiak et~al.(2026)Misiak, Asatrian, Brune, Czaja, Czakon, Fael,
  Greub, Huber, Lange, Moos, Niggetiedt, Rehman, Sch{\"o}nwald, and
  Steinhauser]{Misiak:2026xsg}
M.~Misiak, H.~M. Asatrian, K.~Brune, M.~Czaja, M.~Czakon, M.~Fael, C.~Greub,
  T.~Huber, F.~Lange, L.~T. Moos, M.~Niggetiedt, A.~Rehman, K.~Sch{\"o}nwald,
  and M.~Steinhauser.
\newblock {The inclusive $\bar B \to X_s \gamma$ decay rate with higher
  precision}, 2026.
\newblock \eprint{2608.29863}.

\bibitem[{KamLAND-Zen Collaboration}(2025)]{KamLANDZen:2024}
{KamLAND-Zen Collaboration}.
\newblock Search for {Majorana} neutrinos with the complete {KamLAND-Zen}
  dataset.
\newblock \emph{Phys. Rev. Lett.}, 135:\penalty0 262501, 2025.
\newblock \doi{10.1103/jkf6-48j8}.
\newblock \eprint{2406.11438}.

\bibitem[Omura et~al.(2016)Omura, Senaha, and Tobe]{Omura:2015nja}
Y.~Omura, E.~Senaha, and K.~Tobe.
\newblock {$\tau$- and $\mu$-physics in a general two {Higgs} doublet model
  with $\mu-\tau$ flavor violation}.
\newblock \emph{Phys. Rev. D}, 94:\penalty0 055019, 2016.
\newblock \doi{10.1103/PhysRevD.94.055019}.
\newblock \eprint{1511.08880}.

\bibitem[Ilisie(2015)]{Ilisie:2015tra}
V.~Ilisie.
\newblock {New Barr-{Zee} contributions to $(g-2)_\mu$ in two-{Higgs}-doublet
  models}.
\newblock \emph{JHEP}, 04:\penalty0 077, 2015.
\newblock \doi{10.1007/JHEP04(2015)077}.
\newblock \eprint{1502.04199}.

\bibitem[Athron et~al.(2022)Athron, Balazs, Cherchiglia, Jacob, St{\"o}ckinger,
  St{\"o}ckinger-Kim, and Voigt]{Athron:2021gm2calc2}
P.~Athron, C.~Balazs, A.~Cherchiglia, D.~H.~J. Jacob, D.~St{\"o}ckinger,
  H.~St{\"o}ckinger-Kim, and A.~Voigt.
\newblock {Two-loop prediction of the anomalous magnetic moment of the muon in
  the Two-{Higgs} Doublet Model with GM2Calc 2}.
\newblock \emph{Eur. Phys. J. C}, 82:\penalty0 229, 2022.
\newblock \doi{10.1140/epjc/s10052-022-10148-9}.
\newblock \eprint{2110.13238}.

\bibitem[Kuno and Okada(2001)]{Kuno:1999jp}
Y.~Kuno and Y.~Okada.
\newblock Muon decay and physics beyond the standard model.
\newblock \emph{Rev. Mod. Phys.}, 73:\penalty0 151, 2001.
\newblock \doi{10.1103/RevModPhys.73.151}.
\newblock \eprint{hep-ph/9909265}.

\bibitem[Kitano et~al.(2002)Kitano, Koike, and Okada]{Kitano:2002mt}
R.~Kitano, M.~Koike, and Y.~Okada.
\newblock Detailed calculation of lepton flavor violating muon electron
  conversion rate for various nuclei.
\newblock \emph{Phys. Rev. D}, 66:\penalty0 096002, 2002.
\newblock \doi{10.1103/PhysRevD.66.096002}.
\newblock \eprint{hep-ph/0203110}.
\newblock [Erratum: Phys. Rev. D 76, 059902 (2007)].

\bibitem[Crivellin et~al.(2014)Crivellin, Hoferichter, and
  Procura]{Crivellin:2014cta}
A.~Crivellin, M.~Hoferichter, and M.~Procura.
\newblock Improved predictions for $\mu\to e$ conversion in nuclei and
  {Higgs}-induced lepton flavor violation.
\newblock \emph{Phys. Rev. D}, 89:\penalty0 093024, 2014.
\newblock \doi{10.1103/PhysRevD.89.093024}.
\newblock \eprint{1404.7134}.

\bibitem[Brod et~al.(2013)Brod, Haisch, and Zupan]{Brod:2013cka}
J.~Brod, U.~Haisch, and J.~Zupan.
\newblock Constraints on {CP}-violating {Higgs} couplings to the third
  generation.
\newblock \emph{JHEP}, 11:\penalty0 180, 2013.
\newblock \doi{10.1007/JHEP11(2013)180}.
\newblock \eprint{1310.1385}.

\bibitem[Grimus et~al.(2008{\natexlab{a}})Grimus, Lavoura, Ogreid, and
  Osland]{Grimus:2007if}
W.~Grimus, L.~Lavoura, O.~M. Ogreid, and P.~Osland.
\newblock {A precision constraint on multi-{Higgs}-doublet models}.
\newblock \emph{J. Phys. G}, 35:\penalty0 075001, 2008{\natexlab{a}}.
\newblock \doi{10.1088/0954-3899/35/7/075001}.
\newblock \eprint{0711.4022}.

\bibitem[Grimus et~al.(2008{\natexlab{b}})Grimus, Lavoura, Ogreid, and
  Osland]{Grimus:2008nb}
W.~Grimus, L.~Lavoura, O.~M. Ogreid, and P.~Osland.
\newblock {The oblique parameters in multi-{Higgs}-doublet models}.
\newblock \emph{Nucl. Phys. B}, 801:\penalty0 81--96, 2008{\natexlab{b}}.
\newblock \doi{10.1016/j.nuclphysb.2008.04.019}.
\newblock \eprint{0802.4353}.

\bibitem[Djouadi(2008{\natexlab{a}})]{Djouadi:2005gj}
A.~Djouadi.
\newblock {The Anatomy of electro-weak symmetry breaking. Tome I: The {Higgs}
  boson in the standard model}.
\newblock \emph{Phys. Rept.}, 457:\penalty0 1--216, 2008{\natexlab{a}}.
\newblock \doi{10.1016/j.physrep.2007.10.004}.
\newblock \eprint{hep-ph/0503172}.

\bibitem[Djouadi(2008{\natexlab{b}})]{Djouadi:2005gi}
A.~Djouadi.
\newblock {Anatomy of electroweak symmetry breaking. {II}. The {Higgs} bosons
  in the minimal supersymmetric model}.
\newblock \emph{Phys. Rept.}, 459:\penalty0 1--241, 2008{\natexlab{b}}.
\newblock \doi{10.1016/j.physrep.2007.10.005}.
\newblock \eprint{hep-ph/0503173}.

\bibitem[Ciuchini et~al.(1998)Ciuchini, Degrassi, Gambino, and
  Giudice]{Ciuchini:1997xe}
M.~Ciuchini, G.~Degrassi, P.~Gambino, and G.~F. Giudice.
\newblock {Next-to-leading QCD corrections to $B \to X_s \gamma$: {S}tandard
  {M}odel and two-{Higgs}-doublet model}.
\newblock \emph{Nucl. Phys. B}, 527:\penalty0 21--43, 1998.
\newblock \doi{10.1016/S0550-3213(98)00244-2}.
\newblock \eprint{hep-ph/9710335}.

\bibitem[Abbott et~al.(1980)Abbott, Sikivie, and Wise]{Abbott:1979dt}
L.~F. Abbott, P.~Sikivie, and M.~B. Wise.
\newblock {Constraints on charged-{Higgs}-boson couplings}.
\newblock \emph{Phys. Rev. D}, 21:\penalty0 1393, 1980.
\newblock \doi{10.1103/PhysRevD.21.1393}.

\bibitem[Urban et~al.(1998)Urban, Krauss, Jentschura, and Soff]{Urban:1997gw}
J.~Urban, F.~Krauss, U.~Jentschura, and G.~Soff.
\newblock {Next-to-leading order QCD corrections for the B0 anti-B0 mixing with
  an extended {Higgs} sector}.
\newblock \emph{Nucl. Phys. B}, 523:\penalty0 40, 1998.
\newblock \doi{10.1016/S0550-3213(98)00043-1}.
\newblock \eprint{hep-ph/9710245}.

\bibitem[Cheng et~al.(2014)Cheng, Yang, and Yuan]{Cheng:2014ova}
X.-D. Cheng, Y.-D. Yang, and X.-B. Yuan.
\newblock Phenomenological discriminations of the {Yukawa} interactions in
  two-{Higgs} doublet models with $z_2$ symmetry.
\newblock \emph{Eur. Phys. J. C}, 74:\penalty0 3081, 2014.
\newblock \doi{10.1140/epjc/s10052-014-3081-2}.
\newblock \eprint{1401.6657}.

\bibitem[Di~Luzio et~al.(2019)Di~Luzio, Kirk, Lenz, and Rauh]{DiLuzio:2019jyq}
L.~Di~Luzio, M.~Kirk, A.~Lenz, and T.~Rauh.
\newblock {$\Delta M_s$ theory precision confronts flavour anomalies}.
\newblock \emph{JHEP}, 12:\penalty0 009, 2019.
\newblock \doi{10.1007/JHEP12(2019)009}.
\newblock \eprint{1909.11087}.

\bibitem[{Flavour Lattice Averaging Group (FLAG)}(2026)]{FLAG:2024oxs}
{Flavour Lattice Averaging Group (FLAG)}.
\newblock {FLAG Review 2024}.
\newblock \emph{Phys. Rev. D}, 113:\penalty0 014508, 2026.
\newblock \doi{10.1103/nfzp-p5dn}.
\newblock \eprint{2411.04268}.

\bibitem[Bahl et~al.(2023)Bahl, Biek{\"o}tter, Heinemeyer, Li, Paasch,
  Weiglein, and Wittbrodt]{Bahl:2022igd}
H.~Bahl, T.~Biek{\"o}tter, S.~Heinemeyer, C.~Li, S.~Paasch, G.~Weiglein, and
  J.~Wittbrodt.
\newblock {HiggsTools}: {BSM} scalar phenomenology with new versions of
  {HiggsBounds} and {HiggsSignals}.
\newblock \emph{Comput. Phys. Commun.}, 291:\penalty0 108803, 2023.
\newblock \doi{10.1016/j.cpc.2023.108803}.
\newblock \eprint{2210.09332}.

\bibitem[Bechtle et~al.(2021)Bechtle, Heinemeyer, Klingl, Stefaniak, Weiglein,
  and Wittbrodt]{Bechtle:2020uwn}
P.~Bechtle, S.~Heinemeyer, T.~Klingl, T.~Stefaniak, G.~Weiglein, and
  J.~Wittbrodt.
\newblock {HiggsSignals}-2: Probing new physics with precision {Higgs}
  measurements in the {LHC} 13 {TeV} era.
\newblock \emph{Eur. Phys. J. C}, 81:\penalty0 145, 2021.
\newblock \doi{10.1140/epjc/s10052-021-08942-y}.
\newblock \eprint{2012.09197}.

\bibitem[Bechtle et~al.(2020)Bechtle, Dercks, Heinemeyer, Klingl, Stefaniak,
  Weiglein, and Wittbrodt]{Bechtle:2020pkv}
P.~Bechtle, D.~Dercks, S.~Heinemeyer, T.~Klingl, T.~Stefaniak, G.~Weiglein, and
  J.~Wittbrodt.
\newblock {HiggsBounds}-5: Testing {Higgs} sectors in the {LHC} 13 {TeV} era.
\newblock \emph{Eur. Phys. J. C}, 80:\penalty0 1211, 2020.
\newblock \doi{10.1140/epjc/s10052-020-08557-9}.
\newblock \eprint{2006.06007}.

\bibitem[Alcaide and Mileo(2020)]{Alcaide:2019kdq}
J.~Alcaide and N.~I. Mileo.
\newblock {LHC} sensitivity to singly-charged scalars decaying into electrons
  and muons.
\newblock \emph{Phys. Rev. D}, 102:\penalty0 075030, 2020.
\newblock \doi{10.1103/PhysRevD.102.075030}.
\newblock \eprint{1906.08685}.

\bibitem[Babu et~al.(2020)Babu, Dev, Jana, and Thapa]{Babu:2019mfe}
K.~S. Babu, P.~S.~B. Dev, S.~Jana, and A.~Thapa.
\newblock Non-standard interactions in radiative neutrino mass models.
\newblock \emph{JHEP}, 03:\penalty0 006, 2020.
\newblock \doi{10.1007/JHEP03(2020)006}.
\newblock \eprint{1907.09498}.

\bibitem[Das et~al.(2025)Das, Howe, Shuve, Tucker-Smith, and Yager]{Das:2025dy}
S.~Das, W.~Howe, B.~Shuve, D.~Tucker-Smith, and R.~Yager.
\newblock Closing in on singly charged scalars.
\newblock \emph{Phys. Rev. D}, 112:\penalty0 055003, 2025.
\newblock \doi{10.1103/g885-wpr6}.
\newblock \eprint{2506.05258}.

\bibitem[Fuks et~al.(2014)Fuks, Klasen, Lamprea, and Rothering]{Fuks:2013lya}
B.~Fuks, M.~Klasen, D.~R. Lamprea, and M.~Rothering.
\newblock Revisiting slepton pair production at the {Large Hadron Collider}.
\newblock \emph{JHEP}, 01:\penalty0 168, 2014.
\newblock \doi{10.1007/JHEP01(2014)168}.
\newblock \eprint{1310.2621}.

\bibitem[{ATLAS Collaboration}(2020)]{ATLAS:2019lff}
{ATLAS Collaboration}.
\newblock Search for electroweak production of charginos and sleptons decaying
  into final states with two leptons and missing transverse momentum in
  $\sqrt{s}=13$ {TeV} $pp$ collisions using the {ATLAS} detector.
\newblock \emph{Eur. Phys. J. C}, 80:\penalty0 123, 2020.
\newblock \doi{10.1140/epjc/s10052-019-7594-6}.
\newblock \eprint{1908.08215}.

\bibitem[Machacek and Vaughn(1983)]{Machacek:1983tz}
M.~E. Machacek and M.~T. Vaughn.
\newblock Two-loop renormalization group equations in a general quantum field
  theory. 1. {Wave} function renormalization.
\newblock \emph{Nucl. Phys. B}, 222:\penalty0 83, 1983.
\newblock \doi{10.1016/0550-3213(83)90610-7}.

\bibitem[Machacek and Vaughn(1984)]{Machacek:1983fi}
M.~E. Machacek and M.~T. Vaughn.
\newblock Two-loop renormalization group equations in a general quantum field
  theory. 2. {Yukawa} couplings.
\newblock \emph{Nucl. Phys. B}, 236:\penalty0 221, 1984.
\newblock \doi{10.1016/0550-3213(84)90533-9}.

\bibitem[Machacek and Vaughn(1985)]{Machacek:1984zw}
M.~E. Machacek and M.~T. Vaughn.
\newblock Two-loop renormalization group equations in a general quantum field
  theory. 3. scalar quartic couplings.
\newblock \emph{Nucl. Phys. B}, 249:\penalty0 70, 1985.
\newblock \doi{10.1016/0550-3213(85)90040-9}.

\bibitem[Sartore and Schienbein(2021)]{Sartore:2020gou}
L.~Sartore and I.~Schienbein.
\newblock {PyR@TE 3}.
\newblock \emph{Comput. Phys. Commun.}, 261:\penalty0 107819, 2021.
\newblock \doi{10.1016/j.cpc.2020.107819}.
\newblock \eprint{2007.12700}.

\bibitem[Maniatis et~al.(2006)Maniatis, von Manteuffel, Nachtmann, and
  Nagel]{Maniatis:2006fs}
M.~Maniatis, A.~von Manteuffel, O.~Nachtmann, and F.~Nagel.
\newblock Stability and symmetry breaking in the general two-{Higgs}-doublet
  model.
\newblock \emph{Eur. Phys. J. C}, 48:\penalty0 805, 2006.
\newblock \doi{10.1140/epjc/s10052-006-0016-6}.
\newblock \eprint{hep-ph/0605184}.

\bibitem[Ivanov(2007)]{Ivanov:2006yq}
I.~P. Ivanov.
\newblock Minkowski space structure of the {Higgs} potential in {2HDM}.
\newblock \emph{Phys. Rev. D}, 75:\penalty0 035001, 2007.
\newblock \doi{10.1103/PhysRevD.75.035001}.
\newblock \eprint{hep-ph/0609018}.
\newblock [Erratum: Phys. Rev. D 76, 039902 (2007)].

\bibitem[Ginzburg and Ivanov(2005)]{Ginzburg:2005dt}
I.~F. Ginzburg and I.~P. Ivanov.
\newblock Tree-level unitarity constraints in the most general {2HDM}.
\newblock \emph{Phys. Rev. D}, 72:\penalty0 115010, 2005.
\newblock \doi{10.1103/PhysRevD.72.115010}.
\newblock \eprint{hep-ph/0508020}.

\bibitem[Barroso and Ferreira(2005)]{Barroso:2005hc}
A.~Barroso and P.~M. Ferreira.
\newblock Charge breaking bounds in the {Zee} model.
\newblock \emph{Phys. Rev. D}, 72:\penalty0 075010, 2005.
\newblock \doi{10.1103/PhysRevD.72.075010}.
\newblock \eprint{hep-ph/0507128}.

\bibitem[Buttazzo et~al.(2013)Buttazzo, Degrassi, Giardino, Giudice, Sala,
  Salvio, and Strumia]{Buttazzo:2013uya}
D.~Buttazzo, G.~Degrassi, P.~P. Giardino, G.~F. Giudice, F.~Sala, A.~Salvio,
  and A.~Strumia.
\newblock {Investigating the near-criticality of the {Higgs} boson}.
\newblock \emph{JHEP}, 12:\penalty0 089, 2013.
\newblock \doi{10.1007/JHEP12(2013)089}.
\newblock \eprint{1307.3536}.

\bibitem[Martin(2004)]{Martin:2003qz}
S.~P. Martin.
\newblock Two-loop scalar self-energies in a general renormalizable theory at
  leading order in gauge couplings.
\newblock \emph{Phys. Rev. D}, 70:\penalty0 016005, 2004.
\newblock \doi{10.1103/PhysRevD.70.016005}.
\newblock \eprint{hep-ph/0312092}.

\bibitem[Storn and Price(1997)]{Storn:1997uea}
R.~Storn and K.~Price.
\newblock Differential evolution -- a simple and efficient heuristic for global
  optimization over continuous spaces.
\newblock \emph{J. Global Optim.}, 11:\penalty0 341, 1997.
\newblock \doi{10.1023/A:1008202821328}.

\bibitem[Banerjee et~al.(2022)Banerjee, Cirigliano, Dam,
  et~al.]{Banerjee:2022xuw}
S.~Banerjee, V.~Cirigliano, M.~Dam, et~al.
\newblock Snowmass 2021 white paper: Charged lepton flavor violation in the tau
  sector, 2022.
\newblock \eprint{2203.14919}.

\bibitem[Staub(2014)]{Staub:2013tta}
F.~Staub.
\newblock {SARAH} 4: A tool for (not only {SUSY}) model builders.
\newblock \emph{Comput. Phys. Commun.}, 185:\penalty0 1773, 2014.
\newblock \doi{10.1016/j.cpc.2014.02.018}.
\newblock \eprint{1309.7223}.

\bibitem[Porod(2003)]{Porod:2003um}
W.~Porod.
\newblock {SPheno}, a program for calculating supersymmetric spectra, {SUSY}
  particle decays and {SUSY} particle production at e+ e- colliders.
\newblock \emph{Comput. Phys. Commun.}, 153:\penalty0 275, 2003.
\newblock \doi{10.1016/S0010-4655(03)00222-4}.
\newblock \eprint{hep-ph/0301101}.

\bibitem[Porod and Staub(2012)]{Porod:2011nf}
W.~Porod and F.~Staub.
\newblock {SPheno} 3.1: Extensions including flavour, {CP}-phases and models
  beyond the {MSSM}.
\newblock \emph{Comput. Phys. Commun.}, 183:\penalty0 2458, 2012.
\newblock \doi{10.1016/j.cpc.2012.05.021}.
\newblock \eprint{1104.1573}.

\bibitem[Porod et~al.(2014)Porod, Staub, and Vicente]{Porod:2014xia}
W.~Porod, F.~Staub, and A.~Vicente.
\newblock A flavor kit for {BSM} models.
\newblock \emph{Eur. Phys. J. C}, 74:\penalty0 2992, 2014.
\newblock \doi{10.1140/epjc/s10052-014-2992-2}.
\newblock \eprint{1405.1434}.

\bibitem[Arganda et~al.(2007)Arganda, Herrero, and Teixeira]{Arganda:2007jw}
E.~Arganda, M.~J. Herrero, and A.~M. Teixeira.
\newblock $\mu-e$ conversion in nuclei within the {CMSSM} seesaw: universality
  versus non-universality.
\newblock \emph{JHEP}, 10:\penalty0 104, 2007.
\newblock \doi{10.1088/1126-6708/2007/10/104}.
\newblock \eprint{0707.2955}.

\bibitem[Hisano et~al.(1996)Hisano, Moroi, Tobe, and Yamaguchi]{Hisano:1995cp}
J.~Hisano, T.~Moroi, K.~Tobe, and M.~Yamaguchi.
\newblock Lepton flavor violation via right-handed neutrino {Yukawa} couplings
  in the supersymmetric standard model.
\newblock \emph{Phys. Rev. D}, 53:\penalty0 2442, 1996.
\newblock \doi{10.1103/PhysRevD.53.2442}.
\newblock \eprint{hep-ph/9510309}.

\bibitem[Toma and Vicente(2014)]{Toma:2013zsa}
T.~Toma and A.~Vicente.
\newblock Lepton flavor violation in the scotogenic model.
\newblock \emph{JHEP}, 01:\penalty0 160, 2014.
\newblock \doi{10.1007/JHEP01(2014)160}.
\newblock \eprint{1312.2840}.

\bibitem[Bigaran et~al.(2023)Bigaran, Felkl, Hagedorn, and
  Schmidt]{Bigaran:2022flavour}
I.~Bigaran, T.~Felkl, C.~Hagedorn, and M.~A. Schmidt.
\newblock Flavor anomalies meet flavor symmetry.
\newblock \emph{Phys. Rev. D}, 108:\penalty0 075014, 2023.
\newblock \doi{10.1103/PhysRevD.108.075014}.
\newblock \eprint{2207.06197}.

\bibitem[Alida and Gouighri(2026{\natexlab{a}})]{Alida:2026zenodo}
A.~Alida and M.~Gouighri.
\newblock Data for ``{C}harged-lepton flavour violation and high-scale
  consistency in the {Zee} model''.
\newblock Zenodo dataset, 2026{\natexlab{a}}.
\newblock \doi{10.5281/zenodo.25808502}.

\bibitem[Alida and Gouighri(2026{\natexlab{b}})]{Alida:2026code}
A.~Alida and M.~Gouighri.
\newblock zee-rg-scan: code for ``{C}harged-lepton flavour violation and
  high-scale consistency in the {Zee} model''.
\newblock Zenodo, version 1.0, 2026{\natexlab{b}}.
\newblock \doi{10.5281/zenodo.25807794}.

\bibitem[{LHC Higgs Cross Section Working
  Group}(2013)]{LHCHiggsCrossSectionWorkingGroup:2013rie}
{LHC Higgs Cross Section Working Group}.
\newblock Handbook of {LHC} {Higgs} cross sections: 3. {Higgs} properties,
  2013.
\newblock \doi{10.5170/CERN-2013-004}.
\newblock \eprint{1307.1347}.

\end{thebibliography}
\end{document}